\documentclass[11pt]{article}

\usepackage[letterpaper,margin=1in]{geometry}
\usepackage[T1]{fontenc}
\usepackage{lmodern,aliascnt}
\usepackage{amsmath,amssymb,amsthm}
\usepackage{microtype}
\usepackage{enumitem}
\usepackage{xcolor}
\usepackage{tikz}
\usetikzlibrary{arrows.meta,calc,decorations.pathreplacing,positioning}
\usepackage{booktabs}
\usepackage{needspace,adjustbox}
\usepackage{hyperref}
\definecolor{citationteal}{RGB}{57,112,116}
\hypersetup{colorlinks=true,citecolor=citationteal,linkcolor=black,urlcolor=citationteal,hypertexnames=false}
\setlist[itemize]{leftmargin=2em,itemsep=2pt,topsep=4pt}
\setlist[enumerate]{leftmargin=2.2em,itemsep=2pt,topsep=4pt}

\newtheorem{theorem}{Theorem}[section]

\newaliascnt{lemma}{theorem}
\newtheorem{lemma}[lemma]{Lemma}
\aliascntresetthe{lemma}
\newaliascnt{proposition}{theorem}
\newtheorem{proposition}[proposition]{Proposition}
\aliascntresetthe{proposition}
\newaliascnt{corollary}{theorem}
\newtheorem{corollary}[corollary]{Corollary}
\aliascntresetthe{corollary}
\newaliascnt{claim}{theorem}
\newtheorem{claim}[claim]{Claim}
\aliascntresetthe{claim}
\newaliascnt{observation}{theorem}
\newtheorem{observation}[observation]{Observation}
\aliascntresetthe{observation}
\theoremstyle{definition}
\newaliascnt{definition}{theorem}
\newtheorem{definition}[definition]{Definition}
\aliascntresetthe{definition}
\newaliascnt{remark}{theorem}
\newtheorem{remark}[remark]{Remark}
\aliascntresetthe{remark}

\newcommand{\cR}{\mathcal R}

\newcommand{\cS}{\mathcal S}
\newcommand{\R}{\mathbb R}
\newcommand{\Oh}{\mathcal O}
\newcommand{\car}{\operatorname{car}}
\newcommand{\conv}{\operatorname{conv}}

\newcommand{\setof}{\operatorname{set}}
\newcommand{\dimof}{\operatorname{dim}}
\definecolor{heavyblue}{RGB}{38,92,154}
\definecolor{resred}{RGB}{176,48,60}
\definecolor{markorange}{RGB}{225,132,35}
\definecolor{cellgreen}{RGB}{73,138,92}
\definecolor{purple}{RGB}{106,76,147}

\newcommand{\Q}{\mathbb Q}
\hypersetup{
  pdftitle={Covering Things with Disjoint Things: From Segments to Planar Patches},
  pdfauthor={},
  pdfsubject={}
}

\date{}

\providecommand{\cpdsdfull}{\textsc{Covering Points with Discrete Disjoint Segments}}
\providecommand{\cpdsdshort}{\textsc{CPDDS}}
\providecommand{\yes}{\textsc{yes}}

\ifdefined\ifpatchchanges\else
  \expandafter\newif\csname ifpatchchanges\endcsname
  \patchchangestrue
   \patchchangesfalse
\fi
\providecommand{\patchrevision}[1]{%
  \begingroup
  \ifpatchchanges\color{blue}\else\color{black}\fi
  #1%
  \endgroup
}
\title{Covering Things with Disjoint Things:\\[2mm]\large From Segments to Planar Patches} 

\author{
  Madhumita Kundu\\[1mm]
  \small Ben-Gurion University, Israel
  \and
  Soumi Nandi\\[1mm]
  \small The Institute of Mathematical Sciences,\\
  \small HBNI, India
}

\begin{document}

\pagenumbering{roman}
\maketitle
\begin{abstract}
Given a finite point set \(P\) and an integer \(k\), can we cover \(P\) with at most \(k\) pairwise disjoint geometric objects? A planar patch is a closed, bounded subset of a plane that contains the line segment between any two of its points. We study this question for covering with line segments and for covering with compact convex planar patches. In the discrete setting, the covering objects are selected from a given family. In the continuous setting, they may be chosen freely. Without the disjointness requirement, covering with freely chosen segments or planar patches is known to be fixed-parameter tractable in \(k\) in every fixed dimension.

For line segments, the complexity depends on how the segments are chosen. When the candidate segments are supplied as part of the input, the problem is \(\mathrm{W}[1]\)-hard parameterized by \(k\), even in the plane. For freely chosen segments in \(\mathbb{R}^d\), we give an algorithm running in \(2^{\mathcal{O}(k\log(k+2))}|I|^{\mathcal{O}(1)}\) time for any \(d\), where \(|I|\) is the binary encoding length of the input. The algorithm identifies lines that must support segments in a solution, performs a bounded search for additional supporting lines, and uses a local repair procedure that preserves coverage and pairwise disjointness.

For freely chosen compact convex planar patches, we show that the problem is \(\mathrm{W}[1]\)-hard parameterized by \(k\) already in \(\mathbb{R}^3\). The hardness persists when every patch is required to be two-dimensional, even when each patch must be a convex polygon with at most thirteen vertices.
\end{abstract}

\clearpage\tableofcontents

\newpage
 \pagenumbering{arabic}
\section{Introduction}

In \emph{Covering Things with Things}, Langerman and Morin~\cite{LM2005}
develop a framework for ordinary covering, in which the selected
objects may intersect. Their approach uses small subsets of the input
to identify covering objects. In several geometric settings this gives
fixed-parameter algorithms, whose running time is a function of the
cover budget $k$ times a polynomial in the input length. For example,
two distinct input points determine a line. In ordinary covering, that
line can replace a segment containing those points because it retains
every point covered by the segment.

We study what changes when the at most $k$ selected objects must be
pairwise disjoint. They may share no point, including a common endpoint
or a point outside the input. The replacement above can then invalidate
a cover. The full line may meet another selected object at a point
beyond the original segment, even though it still covers every input
point the segment covered.

For segments, the answer depends on how the available objects are
specified. If the input supplies a family of segments, deciding
whether at most $k$ of them form a pairwise disjoint cover is
$\mathrm{W}[1]$-hard in $k$, even in the plane. If the segments can
be chosen freely, we give an algorithm running in
$2^{\Oh(k\log(k+2))}|I|^{\Oh(1)}$ time, where $|I|$ is the binary
length of the input. This bound holds in every ambient dimension,
including when the dimension is part of the input.

The distinction between the discrete and continuous models
is not the only factor affecting the complexity of disjoint
covering. Even in the continuous model, the affine dimension
of the covering objects plays an important role.
A planar patch is a closed and bounded subset of a plane that
contains the entire segment joining any two of its points.
Deciding whether at most $k$ pairwise disjoint planar patches cover
the input is $\mathrm{W}[1]$-hard in $k$ already in $\R^3$, where
our algorithm for freely chosen segments still applies. The hardness
persists when each patch is required to be a two-dimensional convex
polygon with at most thirteen vertices.

\subsection{Models and results}

The input consists of a finite set $P$ of points with rational
coordinates and an integer $k\geq 0$. We ask whether at most $k$
objects from a specified class cover every point of $P$ and are
pairwise disjoint. The objects include their boundaries, so even
a shared endpoint of two segments violates disjointness. A segment
may consist of a single point, which we call a \emph{singleton}.
A planar patch has \emph{affine dimension two} if it contains three
points that do not lie on a common line. A nonempty patch of smaller
affine dimension is a segment or a singleton and is called
\emph{degenerate}.

We consider two ways of specifying the available objects. In the
\emph{discrete} model, the input includes a finite family of candidates
and every selected object must belong to that family. In the
\emph{continuous} model, objects may be chosen anywhere in the space
as long as they belong to the specified geometric class.

\paragraph{Segments from a supplied family.}
Selecting at most $k$ pairwise disjoint segments from a given family
to cover $P$ is $\mathrm{W}[1]$-hard in $k$, already in the plane
(Section~\ref{sec:discrete-segments}). The supplied family fixes the
endpoints available to the solution. Even if shortening a segment
would preserve the input points it covers, the resulting segment
may be absent from the family. The reduction uses these restrictions
to encode choices and uses disjointness to enforce consistency among
them.

\paragraph{Freely chosen segments.}
When segments can be chosen freely, we give an algorithm for
\textsc{Disjoint Segment Point Cover} in $\R^d$ with running time
\[
    2^{\Oh(k\log(k+2))}|I|^{\Oh(1)}.
\]
The bound holds even when $d$ is part of the input
(Theorem~\ref{thm:higher-dimensional-segments}). Shortening now leaves
a valid segment, and the algorithm also uses carefully chosen
extensions to restore coverage during the search. These operations
depend on the order of points along a line and on where two lines
meet. Both features are available in any ambient dimension.

\paragraph{Freely chosen planar patches.}
Allowing objects to span planes changes the complexity even in
$\R^3$, where the segment algorithm still applies.
\textsc{Disjoint Planar-Patch Point Cover} is $\mathrm{W}[1]$-hard
in $k$ both when degenerate patches are allowed and when every
patch must have affine dimension two (Theorem~\ref{patch-thm:main}).
The hardness persists when each selected object must be a
two-dimensional convex polygon with at most thirteen vertices
(Corollary~\ref{prop:thirteen-vertices}). The polygon vertices
may be chosen freely. The corresponding question for freely
chosen triangles remains open.

\patchrevision{The Exponential Time Hypothesis (ETH) is the
conjecture that 3-SAT on $N$ variables cannot be solved in
$2^{o(N)}$ time, up to a polynomial factor in the input length.
Assuming ETH, none of the three patch and polygon variants
above admits an algorithm with running time
$f(k)|I|^{o(\sqrt{k})}$ for any computable function $f$.}
\begin{table}[htbp]
\centering
\small
\begin{tabular}{llll}
\hline
Objects & Model & Ambient space & Complexity \\
\hline
Segments & Discrete & $\R^2$ & $\mathrm{W}[1]$-hard \\
Segments & Continuous & $\R^d$ &
$2^{\Oh(k\log(k+2))}|I|^{\Oh(1)}$ \\
Planar patches & Continuous & $\R^3$ &
$\mathrm{W}[1]$-hard \\
Convex polygons & Continuous & $\R^3$ &
$\mathrm{W}[1]$-hard \\
\hline
\end{tabular}
\caption{Summary of our results. The polygon hardness
holds even when each polygon has at most thirteen
vertices. The algorithm for freely chosen segments
allows the ambient dimension $d$ to be part of the input.}
\label{tab:main-results}
\end{table}

\subsection{Relation to previous work}\label{sec:related-work}

The \emph{relative interior} of a segment with distinct endpoints
consists of the points strictly between them. For a singleton, it
consists of the point itself. Grelier~\cite{Grelier2022} studied
covering points in the plane with \emph{non-crossing} segments,
which have pairwise disjoint relative interiors. His formulation
allows any segment whose endpoints are input points.
Grelier proved NP-hardness and gave an algorithm with running time
$\Oh(2^{k^2}k^{7k}+n^4\log n)$, where $n$ is the number of input
points. The two contact conventions give the same minimum number
of segments. To see why, assign each input point to the segment
whose relative interior contains it, if there is one. Otherwise,
assign it to any segment containing it. We discard segments with
no assigned points and shorten each remaining segment to the span
of its assigned points. A point shared by
two shortened segments would have to be an assigned endpoint of at
least one original segment. The assignment rule would give that
point to the other segment if it were in its relative interior.
If it were an endpoint of both, the shortening would retain it
on only the segment to which it was assigned.
Lemma~\ref{lem:contact-normalization} gives the formal argument.
Our algorithm improves the dependence on $k$ and applies even when
the dimension is part of the input. Garijo, M\'arquez and
Silveira~\cite{GMS2026} also prove NP-hardness for disjoint
segment cover and for covering with \emph{guillotine cuts}, in
which each cut splits a current region into two.

Covering with disjoint objects is also related to covering with
conflicts. Banik et al.~\cite{BPRS20} study geometric covering
from a finite family with restrictions on which candidates may be
selected together. Jacob, Majumdar and Raman~\cite{JMR21} study
set cover with a \emph{conflict graph}, in which an edge marks two
sets that cannot both be selected. In our discrete model this
graph joins two candidates exactly when their segments intersect.
In the continuous model,
the intersections depend on where the solution places its objects.
Ashok et al.~\cite{AKMS15} study exact covering, where each input
point must belong to exactly one selected set, and unique covering,
which asks for a prescribed number of input points to belong to
exactly one selected set. Our disjointness condition concerns every
point in the space, including those outside the input.

\subsection{Proof overview}

\paragraph{Encoding Grid Tiling with supplied segments.}
In \textsc{Grid Tiling}, each cell of a square grid comes with
a list of allowed pairs of integers. The task is to choose one
pair per cell so that vertically neighboring cells agree on the
first coordinate and horizontally neighboring cells agree on the
second. We place a square at each grid cell and put input
points on its four sides. The available segments and the
budget force the choices inside a square to leave exactly one
point uncovered on each side, with all four exposed points
representing the same allowed pair. At each grid adjacency, a
single supplied segment must then cover the two exposed points
on the facing sides. We supply a segment joining those points
precisely when the corresponding coordinates agree. The pair
recorded by each square therefore gives one entry of a tiling.

\paragraph{Finding and repairing a cover by freely chosen segments.}
We call a line \emph{heavy} if it contains more than $k$ input
points. Any cover of size at most $k$ must use a segment with
distinct endpoints on that line, since every segment that is
not on the line covers at most one of its points. Once we
identify the heavy lines, there are at most $k^2$ points outside
them in a yes-instance: each selected segment on a line that
is not heavy covers at most $k$ points. We start the search with
the heavy lines and consider adding more supporting lines,
where a supporting line is the line containing a segment with
distinct endpoints.

At any stage, intersections with the other known lines divide
each heavy line into open intervals, which we call \emph{cells}.
We mark the points outside the heavy lines, the input points
at intersections on the heavy lines and the points in heavy-line
cells with at most $k$ input points. Suppose a cover of size at
most $k$ uses a segment on an unknown line. If that segment
contains two marked points, they identify its line. The algorithm
can try all lines found from such pairs without knowing the cover.

If each segment on an unknown line contains at most one marked
point, we can remove those segments and keep each marked point they
covered as a singleton. Any input point that still needs coverage
then lies in a heavy-line cell containing more than $k$ points.
Before the removal, some segment covered at least two of the
points in that cell. This segment lies on the heavy line, so it
has been retained. We merge the segments and singletons that
meet the cell and extend the resulting segment to cover the
remaining points there. This adds coverage only within the cell,
where no other known line can meet it.

To test a fixed family of known lines, we can use input points at
line intersections and the first and last input points in each
open cell as segment endpoints, together with singleton candidates.
There are $\Oh(k^3)$ marked points and $\Oh(k^3)$ candidate segments
at any search node. Each step along a branch consistent with a
solution discovers one of its supporting lines, so a branch of
length at most $k$ suffices. These bounds give the stated running
time.

\paragraph{Forcing choices with freely chosen planar patches.}
For the patch reduction we use \textsc{Grid Tiling with Inequality}.
Here the relevant coordinate is required to be nondecreasing down
a column or along a row. We add auxiliary input points called
\emph{guards} that force the cover to use patches on prescribed
planes. In each grid cell we use three configurations of points
called \emph{selectors}. For each possible choice, a selector admits a canonical
cover by its forced patches that leaves exactly one
candidate point uncovered. Conversely, when the forced
patches satisfy the required anchor and control conditions,
at least one candidate point remains uncovered. The index
of the candidate associated with these conditions records
the selector's choice. The three choices in a
cell are a first coordinate, a second coordinate and an index
meant to represent the pair of coordinates.

We place the three exposed points and one additional point of the
cell so that all four lie in a common plane exactly when the third
index represents the chosen pair and that pair is allowed in the
cell. A single extra patch covering the four points can therefore
certify the choice. To enforce the inequalities between cells, we
use the line where two prescribed planes meet. The intersections of
their patches with that line must be disjoint, and their positions
force the corresponding choices to occur in the required order.
Chains of these comparisons connect neighboring cells.

The freedom to place patches requires us to account for covers on
arbitrary planes. We group the points of each selector together
and treat each additional cell point as a group of its own. We
choose rational coordinates that preserve the intended comparisons
and limit how many of these groups an unintended plane can meet.
After reserving one patch per prescribed
plane, the budget allows only as many extra patches as there are
cells. An extra patch on a plane representing an allowed pair can
cover points from four groups in a cell. Every other extra patch
can cover points from at most three groups. The counting argument
also accounts for extra patches that cover points controlling a
selector's choice or that use a prescribed plane a second time.
It forces one patch certifying an allowed pair in every cell, so
a cover within the budget yields a tiling.

\patchrevision{%
On a $\kappa\times\kappa$ grid with coordinate values in
$\{0,\ldots,n-1\}$, the reduction produces an instance of encoding
length polynomial in $n$ and $\kappa$ and budget
$k=\Theta(\kappa^2)$. Thus an $f(k)|I|^{o(\sqrt{k})}$-time covering
algorithm would yield a $g(\kappa)n^{o(\kappa)}$-time algorithm for
\textsc{Grid Tiling with Inequality},
which would contradict ETH~\cite{FeldmannMarx2018}.
\par}

For the polygon result, each patch certifying a pair is already
a parallelogram. The cover constructed from a tiling uses selector
patches generated by up to three fixed points, with a cluster of
guards near each, and by points on at most two lines. Enclose each
cluster in a small triangle and keep the two extreme points on
each line. Taking the convex hull of these points gives at most
$3\cdot 3+4=13$ vertices. The original separation between patches
allows this enlargement while keeping the resulting polygons
pairwise disjoint.

\paragraph{Organization.}
Section~\ref{sec:disjoint-covering-preliminaries} collects the
geometric definitions. Section~\ref{sec:discrete-segments} proves
hardness for supplied segments and Section~\ref{sec:models}
establishes the shrinking properties used for freely chosen objects.
Section~\ref{sec:segments} presents the segment algorithm.
Sections~\ref{sec:planar-patches} and~\ref{sec:bounded-polygons}
give the hardness results for patches and bounded-vertex polygons.
Section~\ref{sec:open-problems} concludes with open questions.
Appendix~\ref{sec:framework} gives the example showing how the
choice of canonical representatives can destroy disjointness.
\section{Preliminaries}
\label{sec:disjoint-covering-preliminaries}

\patchrevision{%
We use the geometric conventions below when shortening segments in
Section~\ref{sec:segments} and constructing planar patches in
Section~\ref{sec:planar-patches}.
For a positive integer $m$, write $[m]=\{1,\ldots,m\}$.
\par}

\paragraph{\patchrevision{Segments, convexity and compactness.}}
\patchrevision{%
For $x,y\in\R^d$, the closed segment joining them is
\[
    [x,y]=\{(1-t)x+ty\mid 0\le t\le 1\}.
\]
If $x=y$, the segment is the singleton $\{x\}$. We call a
segment \emph{nondegenerate} when its endpoints are distinct.
A set $C\subseteq\R^d$ is
\emph{convex} if $[x,y]\subseteq C$ for every $x,y\in C$.
A subset of $\R^d$ is \emph{compact} exactly when it is closed
and bounded. It is closed if it contains the limits in $\R^d$
of all its convergent sequences, and bounded if it lies in a
ball of finite radius. Every closed segment is compact.
\par}

\paragraph{\patchrevision{Convex and affine hulls.}}
\patchrevision{%
The \emph{convex hull} $\conv(S)$ of a set $S\subseteq\R^d$ is
the smallest convex set containing $S$. 
An \emph{affine subspace} is a translate of a linear subspace,
which we call its \emph{direction space}.
For nonempty $S$, its \emph{affine hull} $\operatorname{aff}(S)$
is the smallest affine subspace containing $S$. The
\emph{affine dimension} of $S$ is the dimension of its direction space.
\par}

\paragraph{\patchrevision{Relative interior.}}
\patchrevision{%
A point $a$ belongs to the \emph{relative interior} of a nonempty
set $C$ if $a\in C$ and for some $\varepsilon>0$ every point of
$\operatorname{aff}(C)$ at Euclidean distance less than
$\varepsilon$ from $a$ also belongs to $C$.
For a nondegenerate segment, this consists of the points strictly
between its endpoints. For a singleton, it is the singleton
itself. For a two-dimensional planar patch, it consists of the
points about which the patch contains an open disk in its affine
hull. The segment and disk cases are used in
Lemma~\ref{lem:contact-normalization} and
Lemma~\ref{patch-lem:guard}, respectively.
\par}

\paragraph{\patchrevision{Coordinates in a plane.}}
\patchrevision{%
Let $H$ be an affine plane in $\R^3$ and fix $a\in H$.
A vector $e$ is parallel to $H$ if $a+te\in H$ for all
$t\in\R$. This condition is independent of the choice of $a$.
If $H$ has equation $n\cdot x=b$ with $n\ne 0$, the condition is
equivalent to $n\cdot e=0$. Given two linearly independent
vectors $e_1,e_2$ parallel to $H$, each point of $H$ can be written
uniquely as $a+u e_1+v e_2$. We call $(u,v)$ its coordinates in
the plane with origin $a$ and basis $e_1,e_2$.
\par}

\paragraph{\patchrevision{Antipodal pairs.}}
\patchrevision{%
Two points on a circle or ellipse centered at $a$ are
\emph{antipodal} if their midpoint is $a$. In coordinates in
$H$ with origin $a$, the points with coordinates $(u,v)$ and
$(-u,-v)$ form an antipodal pair on the image of the unit circle
whenever $u^2+v^2=1$. We use pairs with midpoint $a$ to place
guards around $a$ in Lemma~\ref{patch-lem:guard}.
\par}

\paragraph{\patchrevision{Matrix trace.}}
\patchrevision{%
The \emph{trace} $\operatorname{tr}E$ of a square matrix $E$
is the sum of its diagonal entries. In particular, if
$E=(e_{ij})$ is a $2\times 2$ matrix, then
$\operatorname{tr}E=e_{11}+e_{22}$. We use this notation in
Section~\ref{patch-sec:assembly}.
\par}

\section{\texorpdfstring{\patchrevision{Shrinking objects and preserving disjointness}}{Shrinking objects and preserving disjointness}}\label{sec:models}
\patchrevision{%
Suppose a selected compact convex object $G$ covers at least
one point of $P$. Replacing $G$ by $\conv(P\cap G)$ keeps every
input point it covers and preserves disjointness, since the hull
is contained in $G$. In the continuous model, this replacement
is admissible whenever the resulting convex hull belongs to the
specified class of covering objects. In the discrete model,
however, the resulting object need not belong to the supplied
family. We may also discard any selected object that covers no input
point. For freely chosen segments and planar patches that may be
degenerate, this gives a cover by convex hulls of disjoint subsets of
$P$. In the planar-patch reduction, soundness allows these smaller
hulls, while completeness supplies patches of affine dimension two
(Section~\ref{sec:planar-patches}).
\par}

\patchrevision{%
Enlarging a selected object can introduce an intersection outside
$P$. For instance, two disjoint segments can lie on intersecting
lines. Appendix~\ref{sec:framework} gives a five-element example in
which restricting the allowed choices to the canonical ranges of an
ordinary covering framework~\cite{LM2005} changes the disjoint
covering answer.
\par}

\patchrevision{%
For freely chosen segments, shortening also resolves contacts between
endpoints and other segments. The following lemma connects strict
disjointness with the relative-interior convention used in the
comparison with Grelier~\cite{Grelier2022}.
\par}

\begin{lemma}\label{lem:contact-normalization}
Let $P$ be a finite set of points in $\mathbb{R}^d$. The minimum
number of closed segments needed to cover $P$ is the same whether
we require the segments to be pairwise disjoint or require only
their relative interiors to be pairwise disjoint. In both cases
a segment may consist of a single point.
\end{lemma}

\begin{proof}
Every family of pairwise-disjoint segments also has pairwise-disjoint
relative interiors. It therefore suffices to show that any cover
of $P$ by segments with pairwise-disjoint relative interiors can
be converted into a cover by pairwise-disjoint segments without
increasing their number.

Fix a cover whose segments have pairwise-disjoint relative interiors.
Assign each point $p\in P$ to exactly one segment as follows. If $p$
lies in the relative interior of a covering segment, assign $p$ to
that segment. There is at most one such segment by assumption.
Otherwise, assign $p$ to any covering segment that contains it.
This rule also applies to a singleton segment, since its relative
interior is the singleton itself.

For each segment $S$, let $P_S$ be the set of points assigned to it.
Discard $S$ if $P_S$ is empty. Otherwise, replace $S$ by
$\operatorname{conv}(P_S)$. Since $P_S$ is finite and lies on $S$,
its convex hull is the closed segment joining its two extreme points,
or a singleton if only one point was assigned to $S$. In particular,
an endpoint of $S$ can belong to $\operatorname{conv}(P_S)$ only if
that endpoint was assigned to $S$. The new segments still cover $P$,
since each contains all the points assigned to it.

Suppose that the new segments obtained from two distinct segments
$S$ and $T$ share a point $x$. Each new segment is contained in its
original segment, so $x\in S\cap T$. Since the relative interiors of
$S$ and $T$ are disjoint, $x$ lies outside the relative interior of
at least one of them, say $S$. Thus $x$ is an endpoint of $S$.
As $x$ belongs to $\operatorname{conv}(P_S)$, it was assigned to $S$.
If $x$ lay in the relative interior of $T$, the assignment rule
would have assigned it to $T$. Hence $x$ is also an endpoint of $T$.
Its presence in $\operatorname{conv}(P_T)$ would then require it to
have been assigned to $T$ as well. This contradicts the fact that
each input point was assigned exactly once.

Thus the new segments are pairwise disjoint. We kept at most one
segment for each original segment, which proves the equality of
the two minima.
\end{proof}

\patchrevision{%
Section~\ref{sec:segments} uses these conventions to search for the
lines carrying the selected segments. Its local repair argument
identifies when a segment can be enlarged along such a line while
keeping the cover disjoint.
\par}

\section{W[1]-hardness for \cpdsdfull}\label{sec:discrete-segments}

\patchrevision{We prove that \cpdsdfull{} (\cpdsdshort) is \(\mathrm{W}[1]\)-hard parameterized by the solution size \(k\), via a parameterized reduction from \textsc{Grid Tiling}.} It is known that \textsc{Grid Tiling} is
$\mathrm{W}[1]$-hard parameterized by $k$
\cite[Theorem~14.28]{CFK+15}.

\begin{center}\fbox{\begin{minipage}{0.91\linewidth}
\patchrevision{\textbf{\cpdsdfull} (\cpdsdshort)}\smallskip

\textbf{Input:} A set $P$ of $n$ points, a set $\mathcal{S}$ of $m$ line segments in the plane $\mathbb{R}^2$,
    and an integer $k\ge 0$.\\
    \textbf{Parameter:} $k$.\\
	\textbf{Question:} Does there exist a set of at most $k$ pairwise disjoint segments in $\mathcal{S}$ that covers all
    points in $P$?
\end{minipage}}\end{center}


\begin{center}\fbox{\begin{minipage}{0.91\linewidth}
\textbf{Grid Tiling}\smallskip

\textbf{Input:} \patchrevision{Positive integers $k$ and $n$ and a collection of $k^2$ nonempty sets
$S_{i,j}\subseteq\{0,\ldots,n-1\}^2$ for $1\le i,j\le k$.}\\
    \textbf{Parameter:} $k$.\\
	\textbf{Question:} \patchrevision{Can we choose a pair $s_{i,j}\in S_{i,j}$ for each $1\le i,j\le k$ such that}
\begin{itemize}
    \item \patchrevision{if $i<k$, $s_{i,j}=(a,b)$ and $s_{i+1,j}=(a',b')$, then $a=a'$ and}
    \item \patchrevision{if $j<k$, $s_{i,j}=(a,b)$ and $s_{i,j+1}=(a',b')$, then $b=b'$?}
\end{itemize} 
\end{minipage}}\end{center}



\medskip

Let $(k,n,\{S_{i,j}\}_{1\le i,j\le k})$ be an instance of \textsc{Grid Tiling}, where
each $S_{i,j}$ is nonempty. We imagine
$S_{i,j}$ to be in row $i$ and column $j$ of a matrix. Then the constraints ensure that the first coordinate of the solution is the same in each column and the second coordinate is the same in each row.
\patchrevision{Since the constraints of \textsc{Grid Tiling}
involve only coordinate equalities, we may renumber the
occurring values of each coordinate independently by
consecutive integers starting at zero, using the same
renumbering in every cell. Thus we may assume without loss
of generality that $n$ is at most the total number of
pairs listed in the sets $S_{i,j}$.}

\paragraph*{\underline{\large Global Layout:}}
\begin{figure}
    \centering
    \includegraphics[width=0.3\textwidth]{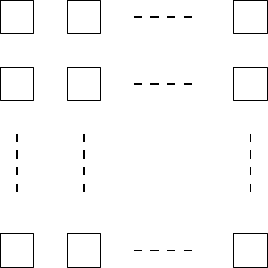}
     \caption{Global layout of $k^2$ square gadgets}
    \label{sq_gad}
\end{figure}
For each $1\le i,j\le k$, we construct an axis-parallel square $SQ_{i,j}$
of side length \patchrevision{$2n^2+4$} corresponding to the set $S_{i,j}$.
We imagine the squares are arranged in a $k\times k$ matrix so that (see Figure~\ref{sq_gad}):

\begin{itemize}
\item \patchrevision{Square $SQ_{i,j}$ is in the $i$th row and $j$th column of the matrix, with rows ordered from top to bottom and columns from left to right.}
\item Squares in the same row share the same horizontal supporting lines.
\item Squares in the same column share the same vertical supporting lines.
\item \patchrevision{Consecutive rows and consecutive columns are separated by gaps of width two. The top-left corner of $SQ_{1,1}$ is at the origin.}
\end{itemize}

\medskip

\noindent
\paragraph*{\underline{\large Square gadget:}}


For each square $SQ_{i,j}$ with $1 \le i,j \le k$, we place red and blue
points on each of its four sides as follows.

\medskip

\begin{figure}[h]
    \centering
    \includegraphics[width=0.5\linewidth]{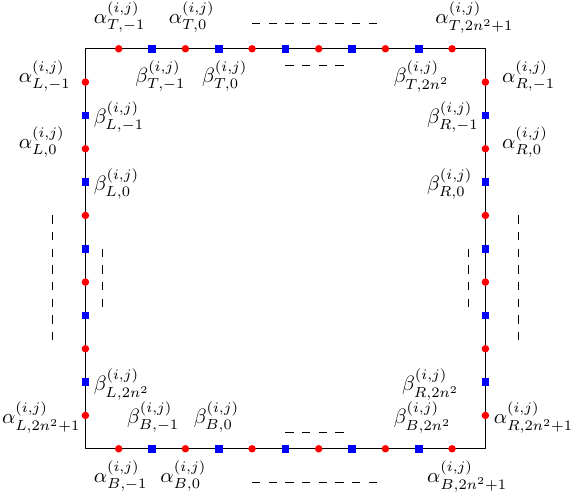}
    \caption{\protect\patchrevision{Red and blue points in the square gadget $SQ_{i,j}$.}}
    \label{redbluepts}
\end{figure}

\noindent
\textbf{Red points:}
\patchrevision{On each side of $SQ_{i,j}$ we place $2n^2+3$ red points $\alpha^{(i,j)}_{*,t}$, where $*\in\{T,B,L,R\}$ indicates the side and $t\in\{-1,0,1,\dots,2n^2+1\}$. The index increases from top to bottom on vertical sides and from left to right on horizontal sides. Consecutive red points are one unit apart, and the first and last red points are each one unit from the nearer corner. See Figure~\ref{redbluepts}.}

\noindent
\textbf{Blue points:}
\patchrevision{On each side of $SQ_{i,j}$ we place $2n^2+2$ blue points $\beta^{(i,j)}_{*,t}$ at the midpoints of the consecutive red points $\alpha^{(i,j)}_{*,t}$ and $\alpha^{(i,j)}_{*,t+1}$, where $t\in\{-1,0,\dots,2n^2\}$. See Figure~\ref{redbluepts}.}

So our point set $P$ consists of these red and blue points. Next we construct line segments covering these points.
\medskip

\begin{figure}[h]
    \centering
    \includegraphics[width=0.5\linewidth]{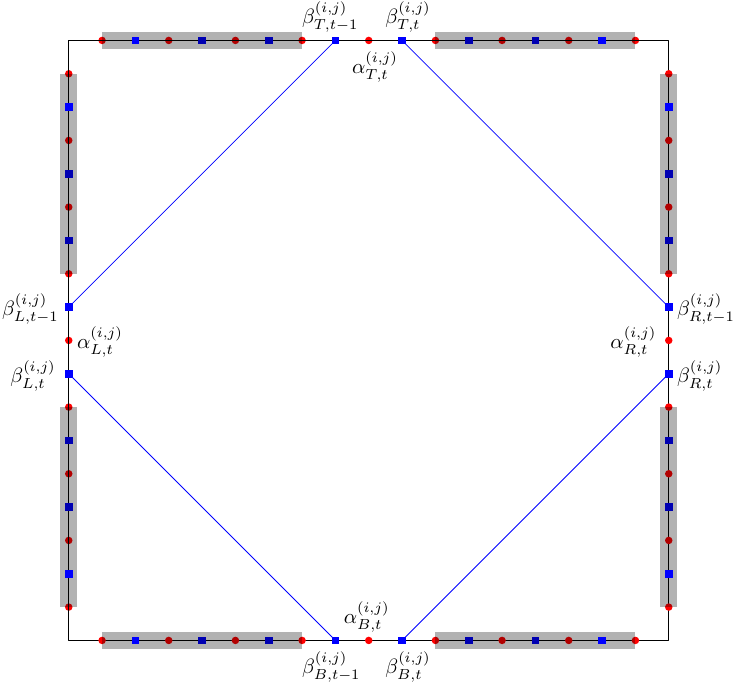}
    \caption{Blocking and complementing segments corresponding to $(a,b)\in S_{i,j}$, where \protect\patchrevision{$t=2(na+b)+1$}}
    \label{complocking}
\end{figure}

\textbf{Axis-parallel segments:} 
\patchrevision{%
For each $(a,b)\in S_{i,j}$ and each side $*\in\{T,B,L,R\}$, add the two segments
\[
    \big[\alpha^{(i,j)}_{*,-1},\;\alpha^{(i,j)}_{*,t-1}\big]
    \qquad\text{and}\qquad
    \big[\alpha^{(i,j)}_{*,t+1},\;\alpha^{(i,j)}_{*,2n^2+1}\big],
    \qquad t=2(na+b)+1.
\]
We call these the prefix and suffix of index $t$ on side $*$, respectively. The possible indices are the odd integers from $1$ to $2n^2-1$. The prefix has length $t\ge 1$ and the suffix has length $2n^2-t\ge 1$, so both segments are nondegenerate. See Figure~\ref{complocking}.%
}

Observe that for a fixed $(a,b)\in S_{i,j}$ and a fixed side $*\in\{T,B,L,R\}$, the pair of disjoint segments $\big[\alpha^{(i,j)}_{*,-1},\; \alpha^{(i,j)}_{*,t-1}\big]$ and $\big[\alpha^{(i,j)}_{*,t+1},\;\patchrevision{\alpha^{(i,j)}_{*,2n^2+1}}\big]$, where \patchrevision{$t=2(na+b)+1$}, cover all points on that side except the red point $\alpha^{(i,j)}_{*,t}$ and $2$ blue points, namely, $\beta^{(i,j)}_{*,t-1}$ and $\beta^{(i,j)}_{*,t}$.
Next we add some more segments joining blue and red points on different sides of $SQ_{i,j}$.

\patchrevision{Fix any $(a,b)\in S_{i,j}$ and let $t=2(na+b)+1$. We add four segments inside $SQ_{i,j}$ with blue endpoints on its boundary (see Figure~\ref{complocking}).}

\begin{itemize}
\item join $\beta^{(i,j)}_{T,t-1}$ with $\beta^{(i,j)}_{L,t-1}$,
\item join $\beta^{(i,j)}_{L,t}$ with $\beta^{(i,j)}_{B,t-1}$,
\item join $\beta^{(i,j)}_{B,t}$ with $\beta^{(i,j)}_{R,t}$,
\item join $\beta^{(i,j)}_{R,t-1}$ with $\beta^{(i,j)}_{T,t}$.
\end{itemize}








\medskip
\noindent
\patchrevision{These four blue segments are the \emph{blocking segments} for $(a,b)$ in $SQ_{i,j}$. They are pairwise disjoint because each joins two consecutive endpoints in the cyclic order of their eight endpoints around the square. The eight \emph{complementing segments} for $(a,b)$ are the prefix and suffix of index $t$ on each side (see Figure~\ref{complocking}). The complementing segments are pairwise disjoint and avoid the endpoints of the blocking segments, which are the only points where those segments meet the boundary of the square. Together, the twelve segments cover every point in $SQ_{i,j}$ except the four red points}
\[
 \alpha^{(i,j)}_{T,t}, \quad
 \alpha^{(i,j)}_{B,t}, \quad
 \alpha^{(i,j)}_{L,t}, \quad
 \alpha^{(i,j)}_{R,t},\text{ where } \patchrevision{t=2(na+b)+1} \text{ and } (a,b)\in S_{i,j}.
\]
These four red points are called the \emph{ports} of the choice $(a,b)\in S_{i,j}$ (see Figure~\ref{complocking}). $\alpha^{(i,j)}_{L,t}$ and $\alpha^{(i,j)}_{R,t}$ are called the \emph{vertical ports} of the choice $(a,b)\in S_{i,j}$ and $\alpha^{(i,j)}_{T,t}$ and $\alpha^{(i,j)}_{B,t}$ are called the \emph{horizontal ports} of the choice $(a,b)\in S_{i,j}$. Next we add inter-square segments, namely \emph{bridging segments},
joining these ports. We call a bridging segment horizontal or
vertical according to whether it joins two consecutive squares
in a row or in a column, respectively.

\medskip

\noindent
\textbf{Horizontal compatibility:}

Suppose $1\leq i\leq k$, $1<j\leq k$ and
\(
(a,b) \in S_{i,j}, \;
(a',b) \in S_{i,j-1}
\)
and \patchrevision{$t=2(na+b)+1$ and $t'=2(na'+b)+1$}.
We add a horizontal bridging segment joining $\alpha^{(i,j-1)}_{R,t'}$ (on right of $SQ_{i,j-1}$) with  $\alpha_{L,t}^{(i,j)}$ (on left of $SQ_{i,j}$).
\begin{figure}[h]
    \centering
    \includegraphics[width=0.5\linewidth]{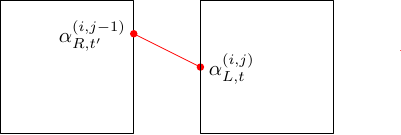}
    \caption{Horizontal bridging segment joining vertical ports of two consecutive squares}
    \label{hbridge}
\end{figure}
In other words, existence of a horizontal bridging segment between two vertical ports of two consecutive squares in a row corresponds to the same second coordinate of the pairs chosen from the respective sets. See Figure~\ref{hbridge} for reference.
\medskip

\noindent
\textbf{Vertical compatibility:}

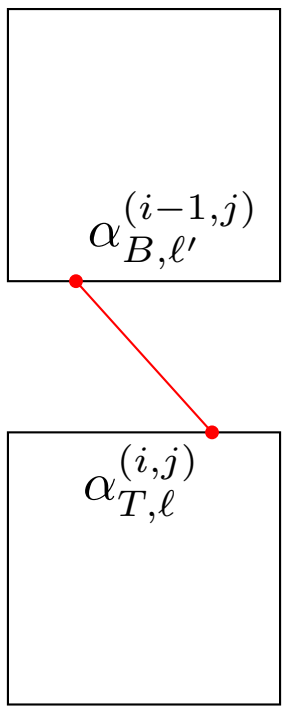
\begin{figure}
    \centering
    \begin{tikzpicture}[font=\small]
        \draw (0,2.8) rectangle (1.8,4.6);
        \draw (0,0) rectangle (1.8,1.8);
        \draw[red] (0.45,2.8) -- (1.35,1.8);
        \fill[red] (0.45,2.8) circle (1.3pt);
        \fill[red] (1.35,1.8) circle (1.3pt);
        \node[above right,inner sep=2pt] at (0.45,2.8) {\patchrevision{$\alpha_{B,\ell'}^{(i-1,j)}$}};
        \node[below left,inner sep=2pt] at (1.35,1.8) {\patchrevision{$\alpha_{T,\ell}^{(i,j)}$}};
    \end{tikzpicture}
    \caption{\protect\patchrevision{Vertical bridging segment joining horizontal ports of two consecutive squares.}}
    \label{vbridge}
\end{figure}
Suppose $1<i\leq k$, $1\leq j\leq k$ and
\(
(a,b) \in S_{i,j}, \;
(a,b') \in S_{i-1,j}
\)
and \patchrevision{$\ell=2(na+b)+1$ and $\ell'=2(na+b')+1$}.
We add a vertical bridging segment joining $\alpha_{B,\ell'}^{(i-1,j)}$ (on bottom side of $SQ_{i-1,j}$) with $\alpha_{T,\ell}^{(i,j)}$ (on top side of $SQ_{i,j}$).

In other words, existence of a vertical bridging segment between two horizontal ports of two consecutive squares in a column corresponds to the same first coordinate of the pairs chosen from the respective sets. See Figure~\ref{vbridge} for reference.

\noindent
\textbf{Boundary treatment:}
\patchrevision{For each $(a,b)\in S_{i,j}$, set $t=2(na+b)+1$. On every side $*$ of $SQ_{i,j}$ that lies on the boundary of the grid's enclosing rectangle, add a unit segment starting at the port $\alpha_{*,t}^{(i,j)}$ and directed outward perpendicular to the side. Thus we add an upward segment on $T$ when $i=1$, a downward segment on $B$ when $i=k$, a leftward segment on $L$ when $j=1$ and a rightward segment on $R$ when $j=k$. We call these \emph{extreme segments}.}

\medskip

Let $\mathcal{S}$ be the set of all segments defined above.
\patchrevision{The construction has $O(k^2n^2)$ points and $O(k^2n^4)$ segments, since an adjacency contributes at most one bridge per pair of choices in its two squares. All coordinates are integers or half-integers of magnitude $O(kn^2)$, so the construction takes polynomial time.}
\paragraph*{\underline{\large Parameter:}}
The total number of pairwise disjoint segments allowed in the solution is
\[
k' = 12k^2 + 2k(k+1).
\]

\medskip
\begin{theorem}
\patchrevision{\cpdsdshort{} is $\mathrm{W}[1]$-hard parameterized by the solution size $k$.}
\end{theorem}

\subsection{Correctness of the reduction}

\begin{lemma}
    \patchrevision{The \textsc{Grid Tiling} instance $(k,n,\{S_{i,j}\}_{1\le i,j\le k})$ is a \yes{} instance if and only if the constructed \cpdsdshort{} instance $(P,\mathcal{S},k')$ is a \yes{} instance.}
\end{lemma}
\begin{proof}
\textbf{\underline{\large Completeness:}}
Assume the \textsc{Grid Tiling} instance is a \yes~instance.
Then for all $(i,j)\in [k]\times[k]$, there exist
\[
s_{i,j}=(a_{i,j},b_{i,j})\in S_{i,j}
\]
such that

\begin{itemize}
\item \patchrevision{$b_{i,j}=b_{i,j+1}$ for $1\le i\le k$ and $1\le j<k$ and}
\item \patchrevision{$a_{i,j}=a_{i+1,j}$ for $1\le i<k$ and $1\le j\le k$.}
\end{itemize}

For each square $SQ_{i,j}$, select the four blocking segments
and eight complementing segments corresponding to
$s_{i,j}=(a_{i,j},b_{i,j})$.
As established in the construction, these twelve segments
are pairwise disjoint and cover every point in $SQ_{i,j}$
except the four red ports corresponding to $s_{i,j}$.
\patchrevision{For each grid adjacency, select the bridge joining the two exposed ports on the facing sides. This bridge exists because the tiling satisfies the corresponding equality. For each side on the grid boundary, select the extreme segment at its exposed port.}

\patchrevision{Each bridge lies in the open rectangular gap between its facing sides apart from its endpoints. These gaps are pairwise disjoint. The extreme segments lie outside the enclosing rectangle apart from their endpoints, and segments from distinct outer sides are disjoint because they extend perpendicularly from points in the relative interiors of those sides. Every selected bridge or extreme segment meets the squares only at its exposed ports, and each port is used once. Thus all selected segments are pairwise disjoint and cover every point in $P$. We select $12k^2$ segments inside the squares, $2k(k-1)$ bridges and $4k$ extreme segments, for a total of $k'$.
}


\noindent
\patchrevision{\textbf{\underline{\large Soundness:}}}
Suppose that at most $k'=12k^2+2k(k+1)$ pairwise disjoint
segments from $\mathcal S$ cover $P$.

Fix a side $*$ of a square $SQ_{i,j}$. The extreme red points
$\alpha^{(i,j)}_{*,-1}$ and \patchrevision{$\alpha^{(i,j)}_{*,2n^2+1}$} force a
prefix and a suffix, respectively. All prefixes on this side share
the first extreme point and all suffixes share the last, so the
cover contains exactly one of each. Let $t$ be the index of the
chosen prefix and let $s$ be the index of the chosen suffix.
Disjointness gives $t-1<s+1$. \patchrevision{Both $t$ and $s$ are odd,
so $t-s$ is an even integer smaller than two. Hence $t\le s$.}
The chosen side segments therefore leave the
red points with indices $t,\ldots,s$ and the blue points with
indices $t-1,\ldots,s$ uncovered on this side. In particular, at
least one red point and at least two blue points remain.

Each square thus requires eight side segments and at least four
blocking segments. Indeed, the four sides leave at least eight
\patchrevision{%
blue points uncovered and only blocking segments can cover them,
two per segment. Each grid adjacency also requires at least one
bridge, since only bridges at that adjacency can cover the remaining
red points on its two facing sides. Likewise, each outer side
requires at least one extreme segment. These lower bounds sum to%
}
\[
    8k^2+4k^2+2k(k-1)+4k=k'.
\]
Hence exactly four blocking segments are used in each square,
exactly one bridge is used for each adjacency and exactly one
extreme segment is used for each outer side.

\patchrevision{%
Fix a square $SQ_{i,j}$. Its four sides each leave at least two
blue points exposed, and its four selected blocking segments can
cover at most eight blue points in total. Hence each side leaves
exactly two blue points exposed, and both endpoints of every
selected blocking segment are exposed.
Let $t_*$ and $s_*$ be the indices of the selected prefix and
suffix on side $*$, respectively. The exposed blue points on
this side have indices $t_*-1,\ldots,s_*$. Since there are exactly
two such points, we have $s_*=t_*$, and their indices are
$t_*-1$ and $t_*$. Since $t_*$ is odd, the smaller exposed blue index $t_*-1$ is
even and the larger exposed blue index $t_*$ is odd. Thus either
exposed blue index $r$ determines the common index of the prefix
and suffix on that side. If $r$ is even, then $t_*=r+1$. If $r$
is odd, then $t_*=r$.
Now consider the top-left corner of $SQ_{i,j}$. The exposed blue
point $\beta^{(i,j)}_{T,t_T-1}$ must be covered by a blocking
segment. The only blocking segment incident to this point joins
it to $\beta^{(i,j)}_{L,t_T-1}$. Hence the latter point is also
exposed. The lower index $t_T-1$ is even, so the common index of the
prefix and suffix on the left side is $t_L=t_T$.
At each of the other three corners, a blocking segment of index
$u$ has an endpoint with blue index in $\{u-1,u\}$ on each of the
two incident sides. Since both endpoints of a selected blocking
segment are exposed, the index of either endpoint forces the
common prefix and suffix index on its side to be $u$. Thus all
four sides use the same index. The encoding $t=2(na+b)+1$
assigns distinct indices to distinct allowed pairs, so this
common index determines a unique pair
$(a_{i,j},b_{i,j})\in S_{i,j}$.
\par}

The segments inside $SQ_{i,j}$ leave exactly the four red ports
of this pair uncovered. The unique bridge for each grid adjacency
must cover both facing ports. By the bridge construction, a bridge
along a row gives $b_{i,j}=b_{i,j+1}$ and a bridge along a column
gives $a_{i,j}=a_{i+1,j}$. Thus the recovered pairs form a tiling.
\end{proof}

\patchrevision{%
The construction introduces $\Oh(k^2n^2)$ points and
$\Oh(k^2n^4)$ candidate segments. Since $n$ is polynomially
bounded in the encoding length of the \textsc{Grid Tiling}
instance, the construction takes polynomial time.
Moreover, the solution budget of the constructed instance
is $k'=14k^2+2k=\Theta(k^2)$.
Thus the construction gives a parameterized reduction.
\par}
\section{\texorpdfstring{\patchrevision{Covering with freely chosen disjoint segments}}{Covering with freely chosen disjoint segments}}
\label{sec:segments}

\patchrevision{%
We now choose the covering segments freely. By
Lemma~\ref{lem:contact-normalization}, we may impose strict
disjointness without changing the minimum number of segments
under the relative-interior convention. We describe the algorithm
in the plane, then extend it to arbitrary Euclidean dimension
in Section~\ref{subsec:higher-dimensional-segments}.
\par}

\patchrevision{%
The main idea is to search for a bounded set of lines that
can serve as carriers of the segments in a solution.
At each stage, we either find a solution whose nondegenerate
segments are carried by the current lines or identify a
bounded set of possible new carriers. The key observation
is that, if no solution can be supported by the current
lines, then some segment in a solution contains two points
from a bounded set of marked input points and its carrier
does not belong to the current set of lines.
These two points determine a new carrier.
\par}

\subsection{\texorpdfstring{\patchrevision{The segment-cover problem}}{The segment-cover problem}}

\noindent\fbox{%
\begin{minipage}{0.94\textwidth}
\textbf{Disjoint Segment Point Cover (\textsc{DSPC})}

\smallskip
\textbf{Input:} A finite set $P\subseteq\R^2$ of
points and a nonnegative integer $k$.

\textbf{Question:} Can $P$ be covered by at most $k$
pairwise-disjoint closed line segments?
\end{minipage}}

\medskip

\begin{figure}[ht]
\centering
\begin{adjustbox}{max width=\linewidth}
\begin{tikzpicture}[scale=0.9]
  \begin{scope}[xshift=-4.7cm]
    \draw[heavyblue,very thick] (-1.8,0)--(-0.2,0);
    \draw[cellgreen,very thick] (0.4,0.8)--(1.8,1.7);
    \foreach \p in {(-1.5,0),(-0.6,0)} \fill \p circle (1.8pt);
    \foreach \t in {0.2,0.8}
      \fill ($(0.4,0.8)!\t!(1.8,1.7)$) circle (1.8pt);
    \node at (-0.8,-0.65) {allowed: disjoint closed segments};
  \end{scope}
  \begin{scope}
    \draw[heavyblue,very thick] (-1.6,-0.7)--(1.6,0.7);
    \draw[resred,very thick] (-1.6,0.7)--(1.6,-0.7);
    \fill (0,0) circle (2pt);
    \node at (0,-1.15) {forbidden: crossing};
  \end{scope}
  \begin{scope}[xshift=4.7cm]
    \draw[heavyblue,very thick] (-1.7,0)--(0,0);
    \draw[resred,very thick] (0,0)--(1.7,0.8);
    \fill (0,0) circle (2pt);
    \node at (0.4,-0.65) {forbidden: shared endpoint};
  \end{scope}
\end{tikzpicture}
\end{adjustbox}
\caption[Disjointness of closed segments]{Only the
pair on the left is disjoint. The middle pair has a common interior
point and the pair on the right has a common endpoint.}
\label{fig:disjointness-convention}
\end{figure}
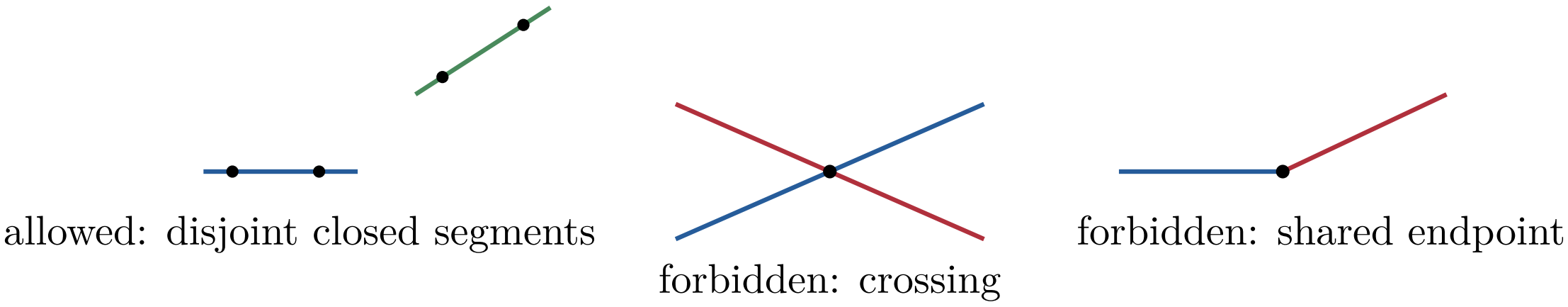

\patchrevision{%
A singleton is a \emph{degenerate segment}. For a nondegenerate
segment $s$, its \emph{carrier} $\car(s)$ is the line through its
endpoints. Figure~\ref{fig:disjointness-convention} illustrates
the disjointness condition.

Write $n=|P|$. In the Turing model the input coordinates are
rational and encoded in binary. The algorithm also applies in
the exact real-RAM model.
\par}

\patchrevision{%
The convex-hull operation from Section~\ref{sec:models} gives
a useful normalization. Each selected segment can be shortened
to the span of the input points it covers.
\par}

\begin{lemma}\label{lem:reduced-normal-form}
If an instance of \textsc{DSPC} has a solution with at most $k$
segments, then it has such a solution in which every selected
segment $s$ covers at least one input point and satisfies
\[
s=\operatorname{conv}(P\cap s).
\]
In particular, both endpoints of every nondegenerate selected
segment belong to $P$.
\end{lemma}

\begin{proof}
Fix a solution with at most $k$ segments. For each selected segment
$s$, let $Q_s=P\cap s$ be the set of input points it covers.
If $Q_s$ is empty, discard $s$. If $Q_s=\{p\}$, replace $s$ by the
singleton $\{p\}$. If $Q_s$ contains at least two points, order them
along $s$ starting from either endpoint. Replace $s$ by the closed
segment joining the first and last points in this order.

In each nonempty case the replacement is $\operatorname{conv}(Q_s)$.
It contains every point of $Q_s$ and is contained in $s$, so it
covers exactly the same input points as $s$. Since the original
segments were pairwise disjoint, their replacements are pairwise
disjoint as well. We have thus obtained the required cover using
at most $k$ segments.
\end{proof}

\begin{remark}
By Lemma~\ref{lem:reduced-normal-form}, it suffices to consider the
singleton $\{p\}$ for each $p\in P$ and the closed segment $[p,q]$
for each pair of distinct points $p,q\in P$. We call these
\emph{candidate segments} because each is a possible member of a
cover. There are $n+\binom{n}{2}=\Oh(n^2)$ candidates. Testing
whether any subfamily of at most $k$ of them is pairwise disjoint
and covers $P$ gives an $n^{\Oh(k)}$-time algorithm.
\end{remark}

\subsection{\texorpdfstring{\patchrevision{Outline of the algorithm}}{Outline of the algorithm}}

\patchrevision{%
The $n^{\Oh(k)}$ enumeration above searches directly over segments.
Our algorithm searches over carrier lines first. A heavy line
contains more than $k$ points of $P$. Every cover of size at most
$k$ uses a nondegenerate segment on each heavy line. The points
outside the heavy lines form the residual set, which has size
at most $k^2$ in a yes-instance.

A search node starts with a current family of lines containing
the heavy lines. Intersections with the other current lines
divide each line into open cells. Two facts make this description
sufficient for the search.
\begin{enumerate}
    \item If there is a cover using only the current carriers,
    we can find one among a bounded family of candidate segments.
    To define their endpoints we use input points at line
    intersections and the two extreme input points of each
    nonempty open cell.
    \item If the candidate test fails, every solution has a segment
    on a missing carrier that contains two marked input points.
    Otherwise we could delete the segments on missing carriers,
    retain their marked points as singletons and restore coverage
    in open cells of the heavy lines.
\end{enumerate}
We branch on the lines determined by pairs of marked points.
Along a branch consistent with a fixed solution, every search
step discovers one of its missing carriers. The search therefore
needs depth at most $k$.
\par}

\subsection{Heavy lines and the bounded residual set}

We now identify lines that must occur as carriers in every solution.
Recall that $P$ is the input point set and that we may select at most
$k$ segments. If $k=0$, the empty family covers $P$ precisely when
$P=\varnothing$. We therefore assume $k\geq 1$ throughout the
remainder of the proof.

A line $H$ is called \emph{heavy} if it contains more than $k$ input
points, that is, if $|P\cap H|>k$. Let $\mathsf{HvyLines}$ denote
the set of all heavy lines.

\begin{lemma}\label{lem:heavy-forcing}
In every cover of $P$ by at most $k$ pairwise-disjoint segments,
each heavy line is the carrier of at least one nondegenerate segment
of the cover. Consequently, if such a cover exists, then
$|\mathsf{HvyLines}|\leq k$.
\end{lemma}

\begin{proof}
Fix a heavy line $H$. A nondegenerate segment whose carrier is
different from $H$ meets $H$ in at most one point, since two
distinct lines have at most one point in common. A degenerate
segment also covers at most one point of $H$, since it consists
of a single point. Thus, if no selected nondegenerate segment had
carrier $H$, the $k$ segments together could cover at most $k$
points of $P\cap H$. This contradicts $|P\cap H|>k$.

Hence every heavy line must carry a selected nondegenerate segment.
Since a nondegenerate segment has a unique carrier, distinct heavy
lines require distinct selected segments. There are at most $k$
selected segments, so $|\mathsf{HvyLines}|\leq k$.
\end{proof}

We call an input point \emph{residual} if it lies on no heavy line.
The set of all such points is the \emph{residual set}, denoted by
\[
    \mathsf{ResPts}:=P\setminus\bigcup_{H\in\mathsf{HvyLines}}H.
\]
The next lemma bounds the number of residual points that $k$ segments
can cover.

\begin{lemma}\label{lem:residual-bound}
If $P$ can be covered by at most $k$ pairwise-disjoint segments,
then $|\mathsf{ResPts}|\leq k^2$.
\end{lemma}

\begin{proof}
Fix such a cover and consider one of its segments $s$. If $s$ is
nondegenerate and its carrier is heavy, then $s$ contains no
residual point, by the definition of $\mathsf{ResPts}$. If its carrier is not
heavy, the entire carrier contains at most $k$ input points, so
$s$ covers at most $k$ residual points. Finally, if $s$ is
degenerate, it covers at most one residual point, and $1\leq k$.
Thus each selected segment covers at most $k$ points of $\mathsf{ResPts}$.
Since at most $k$ segments cover all of $\mathsf{ResPts}$, we obtain
$|\mathsf{ResPts}|\leq k^2$.
\end{proof}

Lemmas~\ref{lem:heavy-forcing} and~\ref{lem:residual-bound} give
two rejection rules. If there are more than $k$ heavy lines or more
than $k^2$ residual points, the \textsc{DSPC} instance has no solution.
For the remainder of the proof, we may therefore assume
\begin{equation}\label{eq:basic-bounds}
    |\mathsf{HvyLines}|\leq k
    \qquad\text{and}\qquad
    |\mathsf{ResPts}|\leq k^2.
\end{equation}

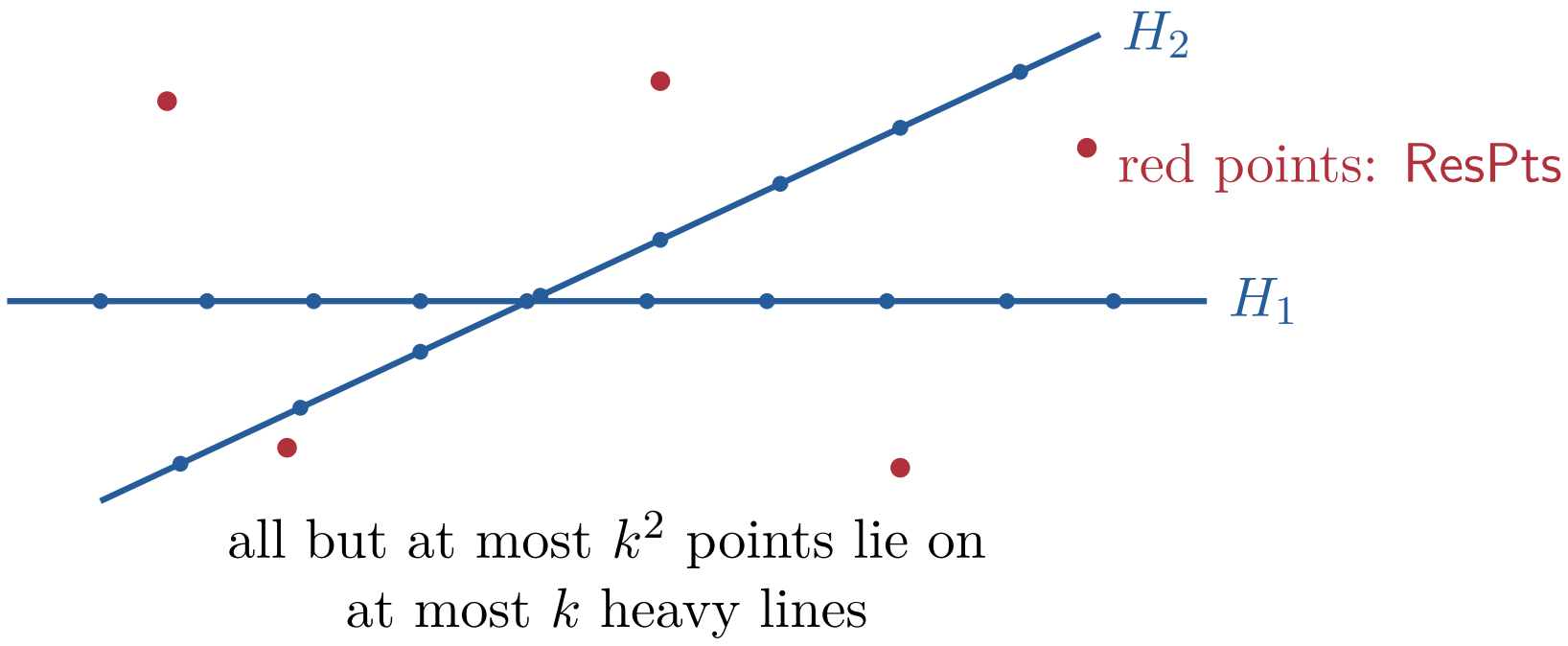
\begin{figure}[ht]
\centering
\begin{adjustbox}{max width=\linewidth}
\begin{tikzpicture}[scale=0.92]
  \draw[heavyblue,very thick] (-4.5,0)--(4.5,0) node[right] {$H_1$};
  \draw[heavyblue,very thick] (-3.8,-1.5)--(3.7,2.0)
    node[right] {$H_2$};
  \foreach \x in {-3.8,-3.0,-2.2,-1.4,-0.6,0.3,1.2,2.1,3.0,3.8}
    \fill[heavyblue] (\x,0) circle (1.7pt);
  \foreach \t in {0.08,0.20,0.32,0.44,0.56,0.68,0.80,0.92}
    \fill[heavyblue] ($(-3.8,-1.5)!\t!(3.7,2.0)$) circle (1.7pt);
  \foreach \p in {(-3.3,1.5),(-2.4,-1.1),(0.4,1.65),
                  (2.2,-1.25),(3.6,1.15)}
    \fill[resred] \p circle (2.1pt);
  \node[resred,fill=white,inner sep=1pt] at (5.5,1)
    {red points: $\mathsf{ResPts}$};
  \node[align=center,fill=white,inner sep=2pt] at (0,-2.05)
    {all but at most $k^2$ points lie on\\at most $k$ heavy lines};
\end{tikzpicture}
\end{adjustbox}
\caption[Heavy lines and residual points]{The blue
points lie on the heavy lines $H_1$ and $H_2$. The red points lie
on neither heavy line and form the residual set $\mathsf{ResPts}$.}
\label{fig:heavy-residual}
\end{figure}

Figure~\ref{fig:heavy-residual} illustrates what these bounds leave
to consider. Outside the heavy lines there are at most $k^2$ input
points. On a single heavy line, however, the number of input points
can be arbitrarily large even for fixed $k$. Once we choose a
direction along that line, its input points occur in a linear order.
A segment carried by a different line can cover at most one point
in this order, namely the point where the two lines meet, if that
point belongs to both $P$ and the segment.
\patchrevision{We next identify a bounded set of input points whose
pairs will determine the additional lines tried by the search.}

\subsection{Marked points and possible next carriers}

\patchrevision{%
At a search node, $\mathsf{CurLines}$ denotes the current family
of lines. It is initialized to $\mathsf{HvyLines}$ and grows by
one line in each branch. For every $L\in\mathsf{CurLines}$, define
\[
   \mathsf{IntPts}(L,\mathsf{CurLines})
   =\{x\in L \mid x\in L'
     \text{ for some } L'\in\mathsf{CurLines}\setminus\{L\}\}.
\]
These intersections need not be in $P$. The components of
$L\setminus\mathsf{IntPts}(L,\mathsf{CurLines})$ are the
\emph{open cells} of $L$. Each is an open interval or ray, or
all of $L$ when there are no intersections. A cell is
\emph{small} if it contains at most $k$ points of $P$ and
\emph{large} otherwise.

We use the following rules to define the marked input set
$\mathsf{MrkdPts}(\mathsf{CurLines})$.
\begin{enumerate}
    \item\label{rule:mark-residual} Mark every point in $\mathsf{ResPts}$.
    \item\label{rule:mark-intersection} For each heavy line $H$, mark
    the points of $P\cap \mathsf{IntPts}(H,\mathsf{CurLines})$.
    \item\label{rule:mark-small-cell} For each heavy line $H$, mark all
    input points in its small open cells.
\end{enumerate}
\par}

\begin{remark}
Suppose $p\in P$ lies at the intersection of two heavy lines.
Both lines belong to $\mathsf{CurLines}$ at every search node.
Hence Rule~\ref{rule:mark-intersection} marks $p$ at every node,
and $p$ is a boundary point on both lines.
\end{remark}

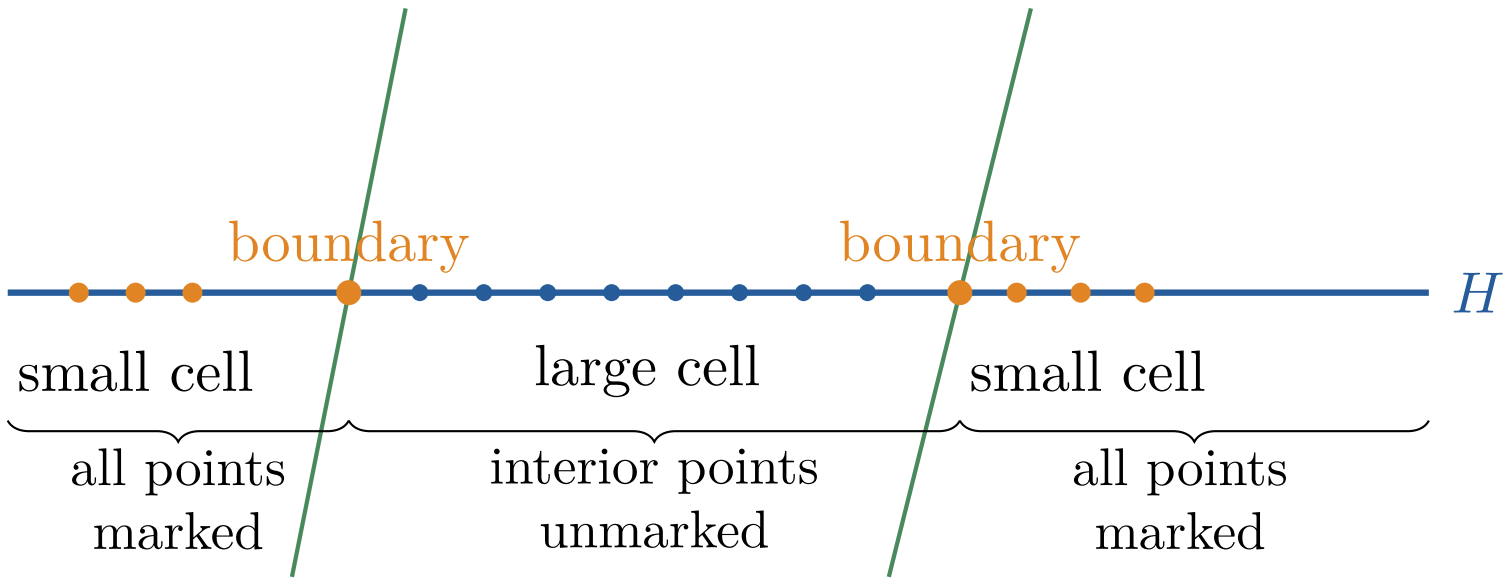
\begin{figure}[ht]
\centering
\begin{adjustbox}{max width=\linewidth}
\begin{tikzpicture}[scale=0.94]
  \draw[heavyblue,very thick] (-5,0)--(5,0) node[right] {$H$};
  \draw[cellgreen,thick] (-3,-2)--(-2.2,2);
  \draw[cellgreen,thick] (1.2,-2)--(2.2,2);
  \fill[markorange] (-2.6,0) circle (2.5pt);
  \fill[markorange] (1.7,0) circle (2.5pt);
  \node[markorange,above] at (-2.6,0) {boundary};
  \node[markorange,above] at (1.7,0) {boundary};
  \foreach \x in {-4.5,-4.1,-3.7}
    \fill[markorange] (\x,0) circle (2pt);
  \foreach \x in {-2.1,-1.65,-1.2,-0.75,-0.3,0.15,0.6,1.05}
    \fill[heavyblue] (\x,0) circle (1.7pt);
  \foreach \x in {2.1,2.55,3.0}
    \fill[markorange] (\x,0) circle (2pt);
  \node at (-4.1,-0.55) {small cell};
  \node at (-0.5,-0.55) {large cell};
  \node at (2.6,-0.55) {small cell};
  \draw[decorate,decoration={brace,mirror,amplitude=4pt}]
    (-5,-0.9)--(-2.6,-0.9);
  \draw[decorate,decoration={brace,mirror,amplitude=4pt}]
    (-2.6,-0.9)--(1.7,-0.9);
  \draw[decorate,decoration={brace,mirror,amplitude=4pt}]
    (1.7,-0.9)--(5,-0.9);
  \node[font=\small,align=center] at (-3.8,-1.45)
    {all points\\marked};
  \node[font=\small,align=center] at (-0.45,-1.45)
    {interior points\\unmarked};
  \node[font=\small,align=center] at (3.25,-1.45)
    {all points\\marked};
\end{tikzpicture}
\end{adjustbox}
\caption[Marked points on a heavy line]{Marked points
on a heavy line $H$ for $k=3$. Two other lines of $\mathsf{CurLines}$
divide $H$ into three open cells. In this example both intersections
are input points, so both are marked by Rule~\ref{rule:mark-intersection}.
Each outer cell contains three input points, all marked by
Rule~\ref{rule:mark-small-cell}. The middle cell contains eight
input points, all unmarked.}
\label{fig:marked-cells}
\end{figure}

\patchrevision{%
Each rule identifies points for which the local repair argument
has no guarantee. Only points on the heavy lines can be recovered
by extending segments on those lines. Within a heavy line,
intersections with other current lines may cause conflicts.
Inside a large open cell, a cover of at most $k$ segments must
use a segment covering at least two cell points, which forces
its carrier to be the heavy line. A small cell offers no such
guarantee. Figure~\ref{fig:marked-cells} illustrates the marking
rules.
\par}

\begin{observation}\label{obs:no-marked-large-cell}
If $C$ is a large open $\mathsf{CurLines}$-cell of a heavy line $H$, then
\[
    \mathsf{MrkdPts}(\mathsf{CurLines})\cap C=\varnothing.
\]
\end{observation}

\begin{proof}
Let $p\in P\cap C$. Since $p\in H$, it is not residual. Moreover,
$H$ is the only line of $\mathsf{CurLines}$ through $p$. Indeed, if another
line of $\mathsf{CurLines}$ passed through $p$, then $p$ would belong to
$\mathsf{IntPts}(H,\mathsf{CurLines})$ and would have been removed when forming the open
cells. In particular, $p$ lies on no other heavy line, since every
heavy line belongs to $\mathsf{CurLines}$. Thus $p$ is neither a marked
intersection nor a point of a small cell on any heavy line.
None of Rules~\ref{rule:mark-residual}--\ref{rule:mark-small-cell} marks $p$.
\end{proof}

It follows that an input point is unmarked exactly when it lies in
a large open cell of a heavy line. A large cell may contain
arbitrarily many input points. The next lemma bounds the number
that we do mark using only $k$ and the number of lines in $\mathsf{CurLines}$.

\begin{lemma}\label{lem:marked-bound}
Let $a=|\mathsf{CurLines}|$. Then the number of marked points satisfies
\[
    |\mathsf{MrkdPts}(\mathsf{CurLines})|\leq 3k^2(a+1).
\]
\end{lemma}

\begin{proof}
Recall that there are at most $k$ heavy lines and
at most $k^2$ residual points. If $a=0$, there are no heavy lines,
so only Rule~\ref{rule:mark-residual} applies. In this case
$\mathsf{MrkdPts}(\mathsf{CurLines})=\mathsf{ResPts}$ and the bound follows.

Suppose $a\geq 1$. Rule~\ref{rule:mark-residual} marks at most $k^2$ points.
For Rule~\ref{rule:mark-intersection}, fix a heavy line $H$. Each of the other
$a-1$ lines in $\mathsf{CurLines}$ meets $H$ in at most one point. Thus $H$
contributes at most $a-1$ marked intersection points in
$\mathsf{IntPts}(H,\mathsf{CurLines})$, and all
heavy lines together contribute at most $k(a-1)$.

Removing at most $a-1$ points divides $H$ into at most $a$ open
cells. Each small cell contains at most $k$ input points, so
Rule~\ref{rule:mark-small-cell} marks at most $ak$ points on $H$ and at most $k^2a$
over all heavy lines. 
Adding the upper bounds obtained from the three marking
rules, we get
\[
    |\mathsf{MrkdPts}(\mathsf{CurLines})|
    \leq k^2+k(a-1)+k^2a.
\]
Since $k\geq 1$ and $a\geq 1$, we have
$k(a-1)\leq k^2a$. Consequently,
\[
    |\mathsf{MrkdPts}(\mathsf{CurLines})|
    \leq k^2(2a+1)
    \leq 3k^2(a+1).
\]

If a point is counted
on more than one heavy line, the sum is still an upper bound.
\end{proof}

We now use the marked points to specify the branches of the search.
For distinct points $p,q$, let $\operatorname{line}(p,q)$ denote
the unique line through them. A \emph{possible next carrier} at
the current node is a line through two distinct marked points that
does not already belong to $\mathsf{CurLines}$. The set of all such lines is
\begin{equation}\label{eq:next-carriers}
    \mathsf{NxtLines}(\mathsf{CurLines})
    :=
    \{\operatorname{line}(p,q):p,q\in\mathsf{MrkdPts}(\mathsf{CurLines}),\
    p\neq q\}\setminus\mathsf{CurLines}.
\end{equation}

When the algorithm branches at this node, it creates one child for
each distinct line $L\in\mathsf{NxtLines}(\mathsf{CurLines})$. At that child
the current line family is $\mathsf{CurLines}\cup\{L\}$. Thus a pair of marked
points proposes a line to explore, and only one line is added
along each branch at this step.

To see why this is sufficient, consider a fixed solution.
If one of its segments lies on a carrier outside $\mathsf{CurLines}$ and covers
two marked points, then those points determine its carrier and
the search has a child that adds precisely that line. The remaining
case is when every segment on a carrier outside $\mathsf{CurLines}$ covers at
most one marked point.
\patchrevision{To handle this case, we first show how to restore
coverage within one open cell. We then apply this operation after
removing the segments on carriers outside $\mathsf{CurLines}$.}

\subsection{Local saturation}

\begin{figure}[ht]
\centering
\begin{adjustbox}{max width=\linewidth}
\begin{tikzpicture}[scale=0.9]
  \begin{scope}[xshift=-4.2cm]
    \draw[gray,dashed] (-3,0)--(3,0);
    \draw[cellgreen,thick] (-2,-1.5)--(-1.6,1.5);
    \draw[cellgreen,thick] (2,-1.5)--(2.4,1.5);
    \draw[heavyblue,line width=2.4pt] (-1.35,0)--(-0.35,0);
    \draw[heavyblue,line width=2.4pt] (0.35,0)--(1.15,0);
    \foreach \x in {-1.2,-0.75,-0.15,0.05,0.45,0.9,1.55}
      \fill (\x,0) circle (1.8pt);
    \foreach \x in {-0.15,0.05,1.55}
      \fill[resred] (\x,0) circle (3pt);
    \node[resred,above=6pt] at (0.35,0) {singleton segments};
    \node at (0,-1.9) {before};
  \end{scope}
  \draw[-{Latex[length=3mm]},very thick] (-0.65,0)--(0.65,0);
  \begin{scope}[xshift=4.2cm]
    \draw[gray,dashed] (-3,0)--(3,0);
    \draw[cellgreen,thick] (-2,-1.5)--(-1.6,1.5);
    \draw[cellgreen,thick] (2,-1.5)--(2.4,1.5);
    \draw[markorange,line width=3pt] (-1.35,0)--(1.55,0);
    \foreach \x in {-1.2,-0.75,-0.15,0.05,0.45,0.9,1.55}
      \fill (\x,0) circle (1.8pt);
    \node at (0,-1.9) {after saturation};
    \node[markorange,above] at (0.25,0) {one merged segment};
  \end{scope}
\end{tikzpicture}
\end{adjustbox}
\caption[Local saturation]{Local saturation.
The dashed line is $L$. The two green lines meet
$L$ at the endpoints of the open cell $C$ shown here. Before
saturation, two blue segments and three red singleton segments
cover the input points in $C$. The orange segment replaces all
five. It fills the gap between the blue segments and extends to
the rightmost input point in $C$.}
\label{fig:saturation}
\end{figure}
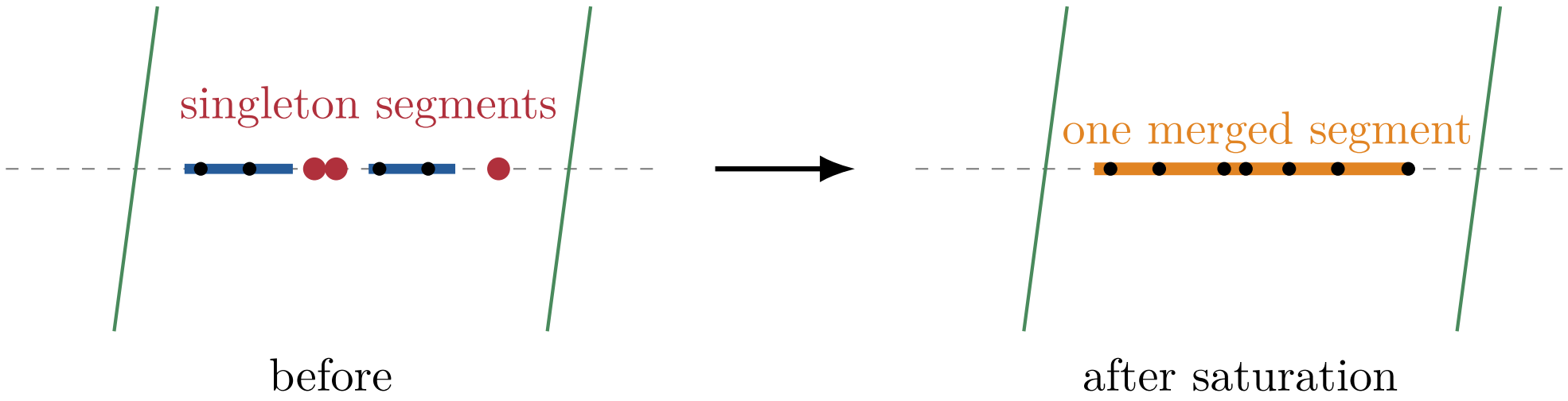

\patchrevision{%
Let $C$ be an open cell of $L\in\mathsf{CurLines}$ and suppose all
selected nondegenerate segments use current carriers. Only
segments on $L$ and singletons can meet $C$. If at least one
nondegenerate segment meets $C$, we can merge all segments meeting
$C$ into one and extend it to cover all of $P\cap C$. We call
this operation \emph{local saturation}
(Figure~\ref{fig:saturation}).
\par}

\patchrevision{%
We next show how to restore coverage within an open cell.
Since an open cell of a current line does not intersect
any other current line, we can merge the segments meeting
the cell and extend the resulting segment within the cell
without creating intersections with segments on other
current lines. We call this operation \emph{local saturation}.
\par}

\begin{lemma}\label{lem:local-saturation}
Let $\mathsf{CurLines}$ be a finite set of lines and let $C$ be an
open cell of a line $L\in\mathsf{CurLines}$ with respect to this set.
Let $\cS$ be a finite family of pairwise disjoint segments whose
nondegenerate members have carriers in $\mathsf{CurLines}$.

If a nondegenerate member of $\cS$ meets $C$, then all members in $\cS$
meeting $C$ can be replaced by a single segment on $L$ so that
the resulting family is pairwise disjoint, has at most $|\cS|$
segments and covers every point of $P\cap C$ as well as every
input point previously covered by $\cS$.
\end{lemma}

\begin{proof}
Choose an orientation of $L$ so that we can order its points from
left to right. Let $J_1,\ldots,J_t$ be the nondegenerate segments
of $\cS$ carried by $L$ and meeting $C$, listed from left to
right. By hypothesis, $t\geq 1$. Define
\[
    K:=\conv\bigl((P\cap C)\cup J_1\cup\cdots\cup J_t\bigr).
\]
Since all these points lie on $L$, their convex hull $K$ is the
closed segment between their leftmost and rightmost points.
It is nondegenerate because it contains $J_1$. Remove
$J_1,\ldots,J_t$ and every singleton segment in $C$ from $\cS$,
and insert $K$.

The replacement segment $K$ may extend outside $C$ because
some of the segments being merged may already extend outside
$C$. However, we show that every newly added point lies
strictly inside $C$. More precisely,
\begin{equation}\label{eq:new-part-inside-cell}
    K\setminus(J_1\cup\cdots\cup J_t)\subseteq C.
\end{equation}
For each $j$, choose a point $c_j\in J_j\cap C$. Every point in
the gap between two consecutive segments $J_j$ and $J_{j+1}$
lies between $c_j$ and $c_{j+1}$. Both points belong to $C$.
Since $C$ is an interval on $L$, the whole gap lies in $C$.

It remains to consider the ends of $K$. If $K$ extends to the
left of $J_1$, its left endpoint must belong to $P\cap C$, since
$J_1$ is the leftmost segment being merged. The portion added at
this end lies between that endpoint and $c_1$, both of which
belong to $C$. Likewise, if $K$ extends to the right of $J_t$,
its right endpoint belongs to $P\cap C$ and the portion added
there lies between $c_t$ and that endpoint. This proves
\eqref{eq:new-part-inside-cell}.

Now let $s$ be a segment of $\cS$ that was retained. The original
segments were pairwise disjoint, so $s$ is disjoint from each
$J_j$. By~\eqref{eq:new-part-inside-cell}, it suffices to check
that $s$ misses $C$. There are three cases.
\begin{itemize}
    \item Suppose $s$ is carried by a line
    $L'\in\mathsf{CurLines}\setminus\{L\}$. Any point common to
    $L'$ and $L$ belongs to $\mathsf{IntPts}(L,\mathsf{CurLines})$.
    All such points were removed when the open cells of $L$ were
    defined. Hence $L'$ misses $C$, and so does $s$.

    \item Suppose $s$ is carried by $L$. Every
    nondegenerate segment on $L$ that meets $C$ was included
    among $J_1,\ldots,J_t$. Since $s$ was retained, it misses $C$.

    \item Suppose $s$ is a singleton. Its point lies
    outside $C$, since every singleton in $C$ was removed.
\end{itemize}
Thus $K$ is disjoint from every retained segment. The retained
segments were already pairwise disjoint.

Finally, $K$ contains every $J_j$ and every point of $P\cap C$.
In particular, any input point covered by a removed singleton
now lies in $K$. Every input point covered by a retained segment
is still covered by that segment. Since at least one segment was
removed and only $K$ was inserted, the number of segments does
not increase.
\end{proof}

\begin{remark}
\patchrevision{%
By~\eqref{eq:new-part-inside-cell}, the replacement segment
does not contain any boundary point of $C$ that was not
already contained in one of the merged segments. Hence
local saturation preserves coverage at the boundary of $C$.
Moreover, every singleton lying in $C$ is removed during
this operation, since retaining it would create an
intersection with the replacement segment.
\par}
\end{remark}



\subsection{Eliminating unknown carrier lines}

\patchrevision{%
A carrier is \emph{unknown} at a node if it does not belong to
$\mathsf{CurLines}$. A selected segment on an unknown carrier that
contains two marked points identifies a line in
$\mathsf{NxtLines}(\mathsf{CurLines})$. The next lemma handles
the case in which every such segment contains at most one marked
point. We remove the segments on unknown carriers before saturating
cells because an unknown carrier can pass through the interior of
a cell.
\par}

\patchrevision{%
We now use local saturation to eliminate segments whose
carriers are not among the current lines. The crucial
observation is that a large cell of a heavy line contains
more than $k$ input points. Therefore, in any cover by at
most $k$ segments, some segment must cover at least two
points of that cell. Such a segment is necessarily carried
by the heavy line itself and can be used to restore coverage
after the removal of segments on unknown carriers.
\par}

\begin{lemma}\label{lem:support-elimination}
Let $\mathsf{CurLines}$ be a finite set of lines containing
$\mathsf{HvyLines}$ and let $\cS$ be a cover of $P$ by at most
$k$ pairwise disjoint segments. Suppose that every nondegenerate
segment of $\cS$ whose carrier is unknown contains at most one
point of $\mathsf{MrkdPts}(\mathsf{CurLines})$. Then $P$ has a
cover by at most $|\cS|$ pairwise disjoint segments in which every
nondegenerate segment has its carrier in $\mathsf{CurLines}$.
\end{lemma}

\begin{proof}
By Lemma~\ref{lem:reduced-normal-form}, we may first shrink each
segment to the convex hull of the input points it covers and
discard any segment that covers no input point. Shrinking preserves
the hypothesis on marked points and the carrier of every segment
that remains nondegenerate.

Consider each nondegenerate segment $s\in\cS$ whose carrier is
unknown. If $s$ contains a marked point $p$, replace $s$ by the
singleton $\{p\}$. Otherwise, delete $s$. By hypothesis, $p$ is
the only marked point of $s$ in the first case. Thus every marked
point remains covered. The resulting segments are still pairwise
disjoint, their number has not increased and every remaining
nondegenerate segment has its carrier in $\mathsf{CurLines}$.

\begin{claim}\label{clm:elimination-damaged-cell}
Every input point left uncovered lies in a large open cell $C$
of a heavy line $H$. Moreover, some remaining nondegenerate
segment on $H$ meets $C$.
\end{claim}

\begin{proof}
Let $x$ be an input point left uncovered. Then $x$ is unmarked.
By Rule~\ref{rule:mark-residual}, every point of $\mathsf{ResPts}$
is marked, so $x$ lies on a heavy line $H$. By
Rule~\ref{rule:mark-intersection}, every input point in
$\mathsf{IntPts}(H,\mathsf{CurLines})$ is marked. Hence $x$ lies
in an open cell $C$ of $H$. Finally, Rule~\ref{rule:mark-small-cell}
marks every input point in a small cell, so $C$ is large.

Since $C$ is large, it contains more than $k$ input points.
Before we removed the segments on unknown carriers, at most $k$
segments covered all these points. At least one segment therefore
covered two distinct points of $C$. These two points lie on $H$,
so the segment is nondegenerate and its carrier is $H$. Since
$H\in\mathsf{HvyLines}\subseteq\mathsf{CurLines}$, this segment
was retained and still meets $C$.
\end{proof}

Now process, in any order, the cells containing input points
left uncovered by the removal step. For each such cell $C$ on
a heavy line $H$, Claim~\ref{clm:elimination-damaged-cell}
supplies a nondegenerate segment on $H$ meeting $C$. This remains
true even if an earlier application of local saturation has merged
that segment with others. Indeed, the replacement segment in the
proof of Lemma~\ref{lem:local-saturation} contains every
nondegenerate segment it replaces. It therefore still lies on $H$
and meets $C$.

We may thus apply Lemma~\ref{lem:local-saturation} to $C$. This
covers every point of $P\cap C$, preserves pairwise disjointness
and retains coverage of every input point already covered. The
replacement segment lies on $H$, and the number of segments does
not increase. After all these cells have been processed, every
point of $P$ is covered. The resulting cover uses at most $|\cS|$
segments and every nondegenerate segment has its carrier in
$\mathsf{CurLines}$.
\end{proof}

\subsection{A bounded candidate family at one search node}

\patchrevision{%
Once all nondegenerate segments use current carriers, we test for
a cover using only a bounded collection of endpoints. Fix
$\mathsf{CurLines}$ containing $\mathsf{HvyLines}$ and let
$a=|\mathsf{CurLines}|$. All intersections and open cells in this
subsection refer to this fixed family.
\par}

Choose an orientation of each line $L\in\mathsf{CurLines}$ so
that its points are ordered from first to last. Let
$\mathsf{EndPts}(L)$ be the set of input points obtained as follows.
\begin{itemize}
    \item Include every point of $P\cap\mathsf{IntPts}(L,\mathsf{CurLines})$.
    \item For each open cell $C$ of $L$ containing
    at least one input point, include the first and last points
    of $P\cap C$. If $P\cap C$ consists of one point, include it
    once.
\end{itemize}

For each $L\in\mathsf{CurLines}$, the other $a-1$ lines meet $L$
in at most $a-1$ distinct points. Removing these points divides
$L$ into at most $a$ open cells. Each cell contributes at most
two points to $\mathsf{EndPts}(L)$, so
\begin{equation}\label{eq:E-size}
    |\mathsf{EndPts}(L)|
    \leq (a-1)+2a\leq 3a.
\end{equation}

\begin{figure}[ht]
\centering
\begin{adjustbox}{max width=\linewidth}
\begin{tikzpicture}[scale=0.95]
  \draw[heavyblue,very thick] (-5,0)--(5,0) node[right] {$L$};
  \draw[cellgreen,thick] (-2.7,-1.7)--(-2.2,1.7);
  \draw[cellgreen,thick] (1.0,-1.7)--(1.7,1.7);
  \fill[markorange] (-2.45,0) circle (2.5pt);
  \fill[markorange] (1.35,0) circle (2.5pt);
  \foreach \x in {-4.4,-3.9,-3.4}
    \fill (\x,0) circle (1.7pt);
  \foreach \x in {-2.0,-1.55,-0.9,-0.25,0.45,0.8}
    \fill (\x,0) circle (1.7pt);
  \foreach \x in {1.75,2.3,3.1,4.1}
    \fill (\x,0) circle (1.7pt);
  \foreach \x in {-4.4,-3.4,-2.45,-2.0,0.8,1.35,1.75,4.1}
    \draw[markorange,very thick] (\x,-0.16)--(\x,0.16);
  \node[markorange,font=\small,below=7pt] at (-3.9,0)
    {cell extremes};
  \node[markorange,font=\small,above=7pt] at (-2.45,0)
    {intersection};
  \node[markorange,font=\small,below=7pt] at (-0.6,0)
    {cell extremes};
  \node[markorange,font=\small,below=7pt] at (2.9,0)
    {cell extremes};
\end{tikzpicture}
\end{adjustbox}
\caption[Possible endpoints on a current line]{%
The orange ticks indicate $\mathsf{EndPts}(L)$. In this example,
both intersections of $L$ with the green lines are input points.
The other ticks mark the first and last input points in each of
the three open cells.}
\label{fig:endpoint-set}
\end{figure}
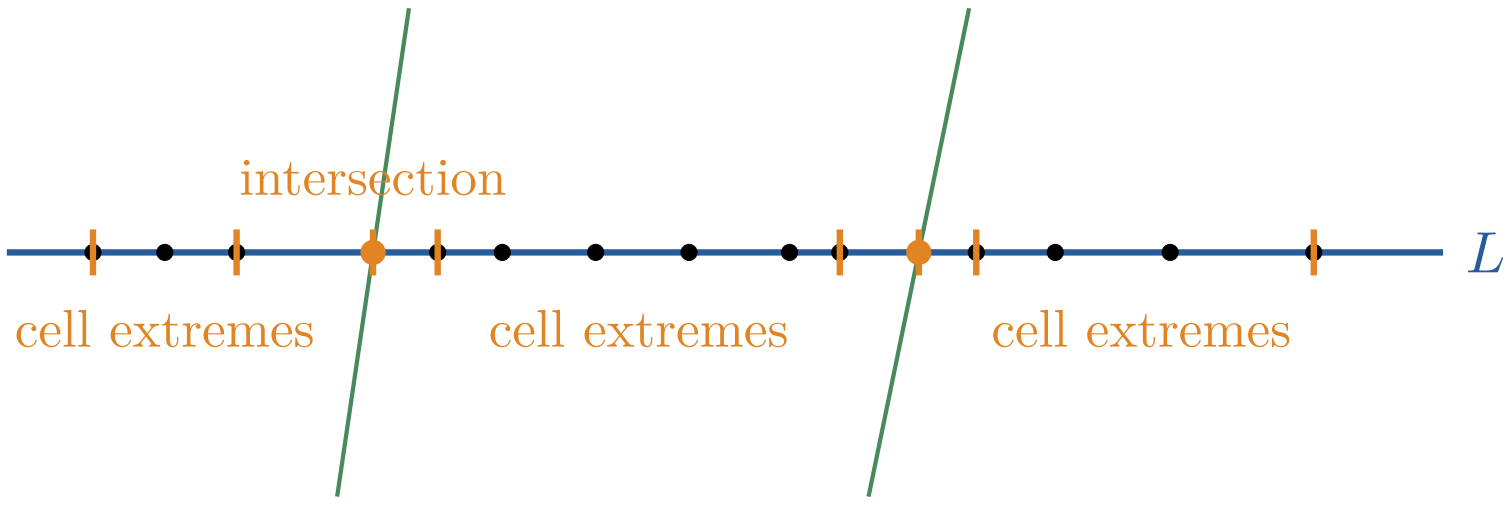

Figure~\ref{fig:endpoint-set} illustrates the endpoint choices on
one line. The following lemma shows that these choices suffice
for every nondegenerate segment. It also identifies which input
points may still need singleton segments.

\begin{lemma}\label{lem:arrangement-normalization}
Suppose $\cS$ is a cover of $P$ by at most $k$ pairwise disjoint
segments and every nondegenerate segment in $\cS$ has its carrier
in $\mathsf{CurLines}$. Then $P$ has a cover by at most $|\cS|$
pairwise disjoint segments satisfying the following properties.
\begin{enumerate}
    \item Every nondegenerate segment has a carrier
    $L\in\mathsf{CurLines}$ and both its endpoints belong to
    $\mathsf{EndPts}(L)$.
    \item For every singleton $\{x\}$ in the cover,
    at least one of the following holds.
    \begin{enumerate}[label=(\alph*),leftmargin=2em]
        \item $x\in\mathsf{ResPts}$.
        \item $x$ is an input point at the
        intersection of two lines in $\mathsf{CurLines}$.
        \item $x$ is the only input point in an open
        cell of some line $L\in\mathsf{CurLines}$.
    \end{enumerate}
\end{enumerate}
\end{lemma}

\begin{proof}
Following Lemma~\ref{lem:reduced-normal-form}, discard each
segment of $\cS$ that covers no input point. For every remaining
segment $s$, replace $s$ by the smallest closed subsegment
containing $P\cap s$. If $s$ covers just one input point $p$,
this subsegment is the singleton $\{p\}$. Otherwise its endpoints
are the two extreme points of $P\cap s$ along $s$.

Each replacement lies inside the original segment and covers all
the input points that segment covered. Thus we still have a
pairwise disjoint cover of $P$ with at most $|\cS|$ segments.
Every nondegenerate replacement lies on the same carrier as its
original segment, so its carrier belongs to $\mathsf{CurLines}$.

Process each open cell of each line in $\mathsf{CurLines}$ once,
in any fixed order. Let $C$ be the cell currently being processed
and let $L$ be its line.

Suppose first that a nondegenerate segment on $L$ meets $C$.
Apply Lemma~\ref{lem:local-saturation}. The replacement segment
lies on $L$, contains the segments it replaces and covers all
of $P\cap C$. The family remains a pairwise disjoint cover and
its size does not increase.

Now suppose that no nondegenerate segment on $L$ meets $C$.
No other line in $\mathsf{CurLines}$ meets $C$ either, since
every intersection with another current line was removed when
the cells of $L$ were defined. Hence every point of $P\cap C$
is covered by a singleton. If $P\cap C$ is empty, there is
nothing to do. Otherwise replace these singletons by the segment
\[
    K_C:=\operatorname{conv}(P\cap C).
\]
This is the closed segment joining the first and last input
points of $C$. Since $C$ is an interval on $L$, we have
$K_C\subseteq C$. Every segment meeting $C$ before this
replacement was one of the singletons just removed. Thus $K_C$
is disjoint from every retained segment. The replacement
preserves coverage and uses at most as many segments as before.
If $C$ contains exactly one input point, it simply keeps that
singleton.

In both cases, once a cell containing input points has been
processed, all its input points belong to one segment. They
remain together for the rest of the procedure. Indeed, each
later operation either retains that segment or replaces it by
a segment containing it. Also, every endpoint remains an input
point. For $K_C$ this follows from its definition. In a local
saturation, each endpoint of the replacement is either an
endpoint of a segment being merged or a point of $P\cap C$.

Let $J$ be a nondegenerate segment in the final cover, let $L$
be its carrier and let $x$ be one of its endpoints. Every
nondegenerate segment created during the procedure lies on a
line in $\mathsf{CurLines}$, so $L\in\mathsf{CurLines}$. If
$x\in\mathsf{IntPts}(L,\mathsf{CurLines})$, then $x$ belongs to
$\mathsf{EndPts}(L)$ because it is an input point. Otherwise
$x$ lies in an open cell $C$ of $L$. All points of $P\cap C$
belong to one final segment. That segment must be $J$, since
it contains $x$ and the final segments are pairwise disjoint.
If $x$ is the left endpoint of $J$ in the chosen orientation,
then $x$ is the first point of $P\cap C$. If it is the right
endpoint, then it is the last. Thus $x\in\mathsf{EndPts}(L)$
in either case.

Finally, let $\{x\}$ be a singleton in the final cover. If $x$
lies on no line in $\mathsf{CurLines}$, then it lies on no heavy
line, since $\mathsf{HvyLines}\subseteq\mathsf{CurLines}$.
Hence $x\in\mathsf{ResPts}$. If $x$ lies on two or more current
lines, it is an input point at their intersection. In the
remaining case, $x$ lies on exactly one current line $L$ and
therefore lies in an open cell $C$ of $L$. All points of
$P\cap C$ belong to the same final segment as $x$. Since that
segment is the singleton $\{x\}$, we have $P\cap C=\{x\}$.
\end{proof}

Let $\mathsf{CandSegs}(\mathsf{CurLines})$ denote the family of
\emph{candidate segments for the current set of lines}
$\mathsf{CurLines}$. We construct this family as follows.
On each line $L\in\mathsf{CurLines}$, choose two points
$p,q\in\mathsf{EndPts}(L)$ and include the closed segment
$[p,q]_L$ joining them. We include every such choice, allowing
$p=q$ so that each endpoint also gives a singleton segment.
Finally, for each residual point $r\in\mathsf{ResPts}$, include
the singleton $\{r\}$, even if $r$ lies on no current line.

\begin{remark}
Suppose an open cell $C$ of a current line $L$ contains exactly
one input point $x$ and no nondegenerate selected segment on $L$
meets $C$. In the proof of Lemma~\ref{lem:arrangement-normalization},
the segment inserted for this cell is
$\operatorname{conv}(P\cap C)=\{x\}$. Since $x$ is both the first
and the last input point of $C$, it belongs to
$\mathsf{EndPts}(L)$. Thus the candidate family includes the
required singleton as $[x,x]_L$.
\end{remark}

\begin{corollary}\label{cor:candidate-completeness}
Suppose $P$ can be covered by at most $k$ pairwise disjoint
segments with every nondegenerate segment carried by a line in
$\mathsf{CurLines}$. Then at most $k$ pairwise disjoint segments
from $\mathsf{CandSegs}(\mathsf{CurLines})$ suffice to cover $P$.
\end{corollary}

\begin{proof}
Take the cover given by Lemma~\ref{lem:arrangement-normalization}.
Every nondegenerate segment belongs to the candidate set because
both its endpoints belong to $\mathsf{EndPts}(L)$ for its carrier
$L$. For a singleton $\{x\}$, the construction includes it
directly if $x\in\mathsf{ResPts}$. If $x$ is an input point at
the intersection of two current lines, it belongs to the endpoint
set of either line. If $x$ is the only input point in an open
cell of $L$, it is both the first and last input point in that
cell, so again $x\in\mathsf{EndPts}(L)$. In either case the
construction includes $[x,x]_L=\{x\}$.
\end{proof}

It remains to bound the number of candidates that the node must
test. By~\eqref{eq:E-size}, each current line has at most $3a$
possible endpoints. Choosing an unordered pair of endpoints,
with repetition allowed, gives at most $\binom{3a+1}{2}$
segments on that line. There are $a$ lines and, by
\eqref{eq:basic-bounds}, at most $k^2$ residual points. Hence
\begin{equation}\label{eq:candidate-count}
    |\mathsf{CandSegs}(\mathsf{CurLines})|
    \leq a\binom{3a+1}{2}+k^2
    =\Oh(a^3+k^2).
\end{equation}
In particular, whenever $a\leq 2k$, the node has only $\Oh(k^3)$
candidate segments.

\subsection{The bounded search tree for carrier lines}

\patchrevision{%
At a node, the algorithm first tests the segments in
$\mathsf{CandSegs}(\mathsf{CurLines})$. If the test fails and the
depth limit allows another step, it branches on
$\mathsf{NxtLines}(\mathsf{CurLines})$.

When $k=0$, the answer is yes exactly when $P$ is empty. Otherwise
assume the instance passes the bounds in~\eqref{eq:basic-bounds}.
Let $\mathsf{dep}$ be the number of lines added along the current
path. The root is $(\mathsf{HvyLines},0)$.
\par}

\begin{center}
\fbox{\begin{minipage}{0.91\textwidth}
\textbf{Procedure} \textsc{Search}%
$(\mathsf{CurLines},\mathsf{dep})$.
\begin{enumerate}
    \item\label{step:segment-search-test}
    Construct $\mathsf{CandSegs}(\mathsf{CurLines})$.
    Test each subfamily of at most $k$ candidates. If its segments
    are pairwise disjoint and together cover $P$, return
    \textsc{yes}.

    \item\label{step:segment-search-cutoff}
    If $\mathsf{dep}=k$, return \textsc{no}.

    \item\label{step:segment-search-branch}
    Compute $\mathsf{MrkdPts}(\mathsf{CurLines})$ and
    $\mathsf{NxtLines}(\mathsf{CurLines})$. For each
    $L\in\mathsf{NxtLines}(\mathsf{CurLines})$, call
    \[
        \text{\textsc{Search}}
        (\mathsf{CurLines}\cup\{L\},\mathsf{dep}+1).
    \]
    Return \textsc{yes} if any such call returns \textsc{yes}.
    Otherwise return \textsc{no}.
\end{enumerate}
\end{minipage}}
\end{center}

A \textsc{yes} answer is sound because
Step~\ref{step:segment-search-test} checks both coverage and
pairwise disjointness. To prove that the search finds a cover
whenever one exists, we fix one solution and follow a branch
that adds carriers of that solution. The algorithm itself
explores the branches using only the input and the current
set of lines.

\begin{theorem}\label{thm:search-completeness}
If $P$ has a cover by at most $k$ pairwise disjoint segments,
then $\text{\textsc{Search}}(\mathsf{HvyLines},0)$ returns
\textsc{yes}. At every node reached by the search,
$|\mathsf{CurLines}|\leq 2k$.
\end{theorem}

\begin{proof}
Suppose a cover exists. Fix one such cover $\cS$ of size at most
$k$, with each segment shrunk to the convex hull of the input
points it covers, as in Lemma~\ref{lem:reduced-normal-form}.
At a node with current line set $\mathsf{CurLines}$, let
$\mu_{\cS}(\mathsf{CurLines})$ be the number of distinct carriers
of nondegenerate segments of $\cS$ that have yet to be added.
Thus
\begin{equation}\label{eq:segment-witness-deficit}
    \mu_{\cS}(\mathsf{CurLines})
    :=
    \bigl|\{\car(s):s\in\cS,\ s\text{ is nondegenerate and }
               \car(s)\notin\mathsf{CurLines}\}\bigr|.
\end{equation}
At the root this number is at most $k$, since $\cS$ contains at
most $k$ segments.

Consider a node at which Step~\ref{step:segment-search-test}
fails. We claim that some nondegenerate segment of $\cS$ on a
carrier outside $\mathsf{CurLines}$ contains two distinct marked
points. Indeed, suppose every segment of $\cS$ on such a carrier
contained at most one marked point.
Lemma~\ref{lem:support-elimination} would give a cover of size
at most $k$ whose nondegenerate segments all have carriers in
$\mathsf{CurLines}$. By Corollary~\ref{cor:candidate-completeness},
the candidate family at this node would then contain a pairwise
disjoint cover of size at most $k$.
Step~\ref{step:segment-search-test} would have found it.

Let $p$ and $q$ be two distinct marked points on such a segment
$s\in\cS$. The line through them is precisely $\car(s)$. Since
this line is outside $\mathsf{CurLines}$, the definition
in~\eqref{eq:next-carriers} gives
\[
    L:=\car(s)=\operatorname{line}(p,q)
      \in\mathsf{NxtLines}(\mathsf{CurLines}).
\]
If we follow the child that adds $L$, we add exactly one
previously missing carrier of $\cS$. Hence
\[
    \mu_{\cS}(\mathsf{CurLines}\cup\{L\})
       =\mu_{\cS}(\mathsf{CurLines})-1.
\]

Starting at the root, follow such a child whenever the candidate
test fails. At depth $\mathsf{dep}$ on this
branch, the number of missing carriers is
$\mu_{\cS}(\mathsf{HvyLines})-\mathsf{dep}$.
If the test still fails, the claim above gives at least one
missing carrier, so
\[
    \mathsf{dep}
       <\mu_{\cS}(\mathsf{HvyLines})\leq k.
\]
Thus the cutoff in Step~\ref{step:segment-search-cutoff} allows
the required recursive call. Once all carriers of $\cS$ have
been added, Corollary~\ref{cor:candidate-completeness} ensures
that the candidate test succeeds. Since the test is performed
before the cutoff, it also succeeds if this node has depth
exactly $k$. Therefore at least one branch returns \textsc{yes}.

Finally, on every branch the root contains at most $k$ heavy
lines by~\eqref{eq:basic-bounds}. Each recursive call adds one
new line and the cutoff ensures $\mathsf{dep}\leq k$.
Thus every node satisfies
\[
    |\mathsf{CurLines}|
       =|\mathsf{HvyLines}|+\mathsf{dep}
       \leq 2k.
\]
\end{proof}

\begin{lemma}\label{lem:search-size}
The search tree has at most $k^{\Oh(k)}$ nodes. At each node the
candidate test takes $k^{\Oh(k)}|I|^{\Oh(1)}$ time, where $|I|$
is the binary encoding length of the input instance.
\end{lemma}

\begin{proof}
Fix a node and put $a:=|\mathsf{CurLines}|$. By
Theorem~\ref{thm:search-completeness}, $a\leq 2k$.
Lemma~\ref{lem:marked-bound} therefore gives
\[
    |\mathsf{MrkdPts}(\mathsf{CurLines})|
       \leq 3k^2(a+1)
       \leq 3k^2(2k+1)
       =\Oh(k^3).
\]
Each possible next line is determined by two distinct marked
points. Hence the number of children of the node is at most
\[
    |\mathsf{NxtLines}(\mathsf{CurLines})|
       \leq \binom{|\mathsf{MrkdPts}(\mathsf{CurLines})|}{2}
       =\Oh(k^6).
\]
The root has depth zero and the maximum depth is $k$. A tree
with $\Oh(k^6)$ children per node and depth at most $k$ has
$k^{\Oh(k)}$ nodes, equivalently
$2^{\Oh(k\log(k+2))}$ nodes.

For the candidate test, let
$M:=|\mathsf{CandSegs}(\mathsf{CurLines})|$.
By~\eqref{eq:candidate-count} and $a\leq 2k$, we have
$M=\Oh(k^3)$. The number of subfamilies tested is at most
\[
    \sum_{j=0}^{\min\{k,M\}}\binom{M}{j}
       \leq (M+1)^k
       =k^{\Oh(k)}.
\]
In the bounded search tree described next, we have
$a\leq 2k$. Consequently, each node has only $\Oh(k^3)$
candidate segments. The candidate endpoints are input
points, so these checks use exact comparisons on rational
coordinates and take polynomial time in $|I|$ and the number
of selected segments.

The sets used at a node can also be constructed in polynomial
time in $|I|$ and $k$. Every current line is determined by two
input points. We can therefore compute its intersections with
the other current lines, order these intersections and the input
points along the line and identify the points required by the
marking and endpoint rules. All intersection coordinates have
polynomial encoding length because each is computed directly
from two lines determined by input points. Together with the
bounds above, this gives the claimed running time.
\end{proof}

Table~\ref{tab:segment-search-bounds} summarizes the bounds used
in the search.

\begin{table}[ht]
\centering
\caption{Bounds for the carrier-line search.}
\label{tab:segment-search-bounds}
\small
\begin{tabular}{lll}
\toprule
Quantity & Bound & Reason\\
\midrule
Current lines
  & $2k$
  & Theorem~\ref{thm:search-completeness}\\
Marked points
  & $\Oh(k^3)$
  & Lemma~\ref{lem:marked-bound}\\
Possible next lines
  & $\Oh(k^6)$
  & At most one line per pair of distinct marked points\\
Candidate segments
  & $\Oh(k^3)$
  & Equation~\eqref{eq:candidate-count} with $a\leq 2k$\\
Search depth $\mathsf{dep}$
  & $k$
  & Cutoff in Step~\ref{step:segment-search-cutoff}\\
\bottomrule
\end{tabular}
\end{table}

\subsection{The algorithm and its correctness}

\patchrevision{%
The preprocessing tests~\eqref{eq:basic-bounds} and initializes
the search with $\mathsf{HvyLines}$. Let $I=(P,k)$ with binary
encoding length $|I|$.
\par}

\begin{theorem}\label{thm:main}
\textup{\textsc{Disjoint Segment Point Cover}} can be solved in
\[
    2^{\Oh(k\log(k+2))}\,|I|^{\Oh(1)}
\]
time. In particular, it is fixed-parameter tractable parameterized by $k$.
\end{theorem}

\begin{proof}
If $k=0$, the algorithm accepts exactly when $P=\varnothing$.
Suppose $k\geq 1$. Recall that a line is heavy if it contains
more than $k$ input points. Every heavy line therefore contains
at least two distinct input points of $P$. To compute $\mathsf{HvyLines}$,
the algorithm enumerates the distinct lines determined by pairs
of input points and retains each line that contains more than $k$
points of $P$. If $|\mathsf{HvyLines}|>k$, the algorithm rejects.
Otherwise it computes $\mathsf{ResPts}$, the set of input points
lying on no heavy line, and rejects if $|\mathsf{ResPts}|>k^2$.
If both tests pass, the algorithm returns the answer of
$\text{\textsc{Search}}(\mathsf{HvyLines},0)$.

To see that the algorithm is correct, first suppose that $P$
has a cover by at most $k$ pairwise disjoint segments. By
Lemmas~\ref{lem:heavy-forcing} and~\ref{lem:residual-bound},
we have $|\mathsf{HvyLines}|\leq k$ and
$|\mathsf{ResPts}|\leq k^2$. Thus the instance passes both tests,
and Theorem~\ref{thm:search-completeness} ensures that the search
returns \textsc{yes}. Conversely, the search returns \textsc{yes}
only if Step~\ref{step:segment-search-test} finds a family of at
most $k$ pairwise disjoint segments covering every point of $P$.
Such a family is a solution to the input instance.

It remains to bound the running time. There are at most
$\binom{|P|}{2}$ lines to examine when computing
$\mathsf{HvyLines}$. For each line, we can count its input points
by testing every point of $P$ for membership. These tests and
the subsequent computation of $\mathsf{ResPts}$ take polynomial
time in $|I|$ using exact rational arithmetic. By
Lemma~\ref{lem:search-size}, the search visits at most
$k^{\Oh(k)}$ nodes and spends at most
$k^{\Oh(k)}|I|^{\Oh(1)}$ time at each node. Multiplying these
bounds and including the preprocessing gives a total running
time of
\[
    2^{\Oh(k\log(k+2))}\,|I|^{\Oh(1)}.
\]
\end{proof}

\begin{remark}
\patchrevision{%
The polynomial bound on the number of candidates is specific
to a search node. Different current line families may generate
different candidates, so the bound by itself does not establish
a polynomial kernel.
\par}
\end{remark}

\subsection{Implementation details}

\patchrevision{%
We give the exact geometric tests used in the planar algorithm,
starting with the representation of a line.}
Recall that $n=|P|$ and that the input
coordinates are rational. To compute $\mathsf{HvyLines}$, enumerate
the lines determined by pairs of distinct input points. There are
at most $\binom{n}{2}$ such lines. To recognize repeated lines,
write each line in the form $Ax+By+C=0$, clear denominators and
divide the three integer coefficients by their greatest common
divisor. Choose the sign so that the first nonzero coefficient
is positive. Two lines are equal exactly when their resulting
triples $(A,B,C)$ agree. For each distinct line, count the input
points on it and retain the line if this count exceeds $k$.
The input points on none of the retained lines form
$\mathsf{ResPts}$.

At a search node, compute $\mathsf{IntPts}(L,\mathsf{CurLines})$
for each $L\in\mathsf{CurLines}$. Order these intersection points
and the input points on $L$ along the line. In the plane, it
suffices to sort by the $x$-coordinate unless $L$ is vertical,
in which case we sort by the $y$-coordinate. An input point
that coincides with an intersection belongs to the boundary
of a cell. Each other input point lies in one of the open cells
between or beyond the intersections.

A scan of this order gives $\mathsf{EndPts}(L)$ for every current
line $L$. On each heavy line the same scan also counts the input
points in each open cell. To obtain
$\mathsf{MrkdPts}(\mathsf{CurLines})$, include all residual points
by Rule~\ref{rule:mark-residual}, all input points at intersections
of a heavy line with another current line by
Rule~\ref{rule:mark-intersection} and all input points in small
cells of heavy lines by Rule~\ref{rule:mark-small-cell}.
Form the lines through pairs of distinct marked points and compare
their normalized coefficient triples. Each distinct line outside
$\mathsf{CurLines}$ gives one member of
$\mathsf{NxtLines}(\mathsf{CurLines})$ and hence one child of the
current node.

To test a subfamily of $\mathsf{CandSegs}(\mathsf{CurLines})$,
first check whether its closed segments are pairwise disjoint.
For two nondegenerate planar segments, use the usual orientation
tests, including the cases of a shared endpoint and collinear
overlap. To test coverage, a point belongs to a nondegenerate
segment exactly when it is collinear with the endpoints and lies
between them, with both endpoints included. For a singleton
$\{p\}$, membership is simply equality with $p$. These same
membership tests handle intersections involving a singleton.

Each geometric test takes polynomial time in the binary input
length $|I|$. The heavy lines are determined by original input
points, and every line added during the search is also determined
by two original input points because
$\mathsf{MrkdPts}(\mathsf{CurLines})\subseteq P$. Thus the
coefficients of every current line have polynomial bit length.
Each cell boundary is computed by intersecting two such lines.
Consequently its coordinates also have polynomial bit length,
uniformly over the depth of the search tree. The number of tests
is accounted for in Lemma~\ref{lem:search-size}.

The algorithm may recompute the marked points and candidate
segments at each node. If desired, it may reuse the result of a
previous call with the same set $\mathsf{CurLines}$. Such calls
also have the same depth, since
$\mathsf{dep}=|\mathsf{CurLines}|-|\mathsf{HvyLines}|$.

\subsection{Extension to arbitrary Euclidean dimension}
\label{subsec:higher-dimensional-segments}

\begin{figure}[ht]
\centering
\begin{adjustbox}{max width=\linewidth}
\begin{tikzpicture}[scale=0.78]
  \begin{scope}
    \draw[heavyblue,very thick] (-1.6,-0.55)--(1.6,0.55);
    \draw[cellgreen,very thick] (-1.35,0.75)--(1.35,-0.75);
    \fill (0,0) circle (2pt);
    \node[align=center] at (0,-1.35)
      {intersecting lines\\one boundary point};
  \end{scope}
  \begin{scope}[xshift=4.4cm]
    \draw[heavyblue,very thick] (-1.6,-0.42)--(1.6,-0.42);
    \draw[cellgreen,very thick] (-1.6,0.42)--(1.6,0.42);
    \node[align=center] at (0,-1.35)
      {parallel lines\\no boundary point};
  \end{scope}
  \begin{scope}[xshift=8.8cm]
    \draw[heavyblue,very thick] (-1.6,-0.55)--(1.6,0.55);
    \draw[cellgreen,very thick] (-1.35,0.75)--(-0.14,0.078);
    \draw[cellgreen,very thick] (0.14,-0.078)--(1.35,-0.75);
    \node[align=center] at (0,-1.35)
      {skew lines\\no boundary point};
  \end{scope}
\end{tikzpicture}
\end{adjustbox}
\caption[Intersections of distinct carrier lines]{%
Two distinct carrier lines contribute a boundary point only when
they meet. In the right panel the gap indicates that one line
passes behind the other in the drawing.}
\label{fig:segment-line-positions}
\end{figure}
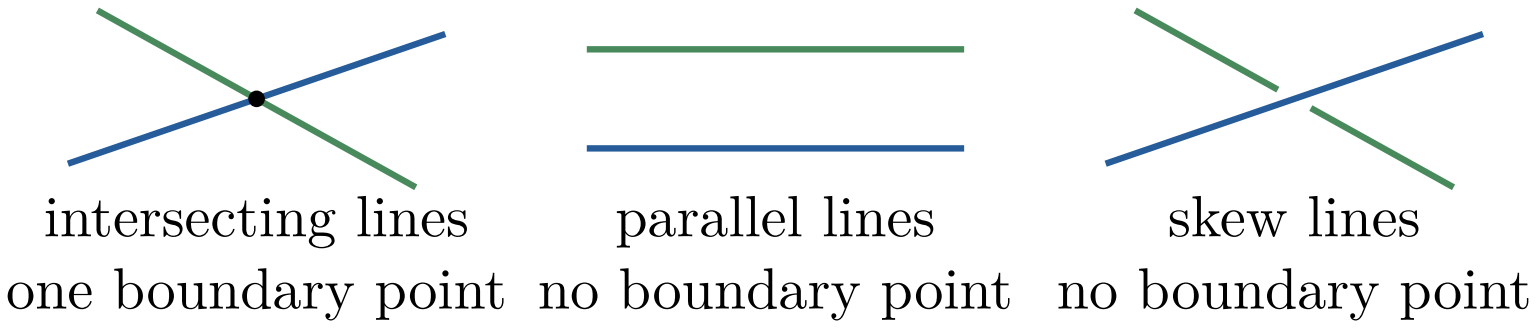

\patchrevision{%
The algorithm uses the order along a line and the fact that
distinct affine lines have at most one common point. Both facts
hold in $\R^d$. In $d\geq 3$, two distinct lines can be skew,
meaning disjoint and nonparallel. Whether the lines are parallel,
skew or intersecting, only an actual intersection contributes a
cell boundary (Figure~\ref{fig:segment-line-positions}).
\par}

\begin{theorem}\label{thm:higher-dimensional-segments}
Let $d\geq 2$. Given a finite set $P\subseteq\mathbb{Q}^d$ and
an integer $k\geq 0$, one can decide whether $P$ is covered by
at most $k$ pairwise disjoint closed segments in $\R^d$ in
\[
    2^{\Oh(k\log(k+2))}|I|^{\Oh(1)}
\]
time, even when $d$ is part of the input. Here $|I|$ is the
binary encoding length of the full instance, including all
coordinates.
\end{theorem}

\begin{proof}
For each $L\in\mathsf{CurLines}$, use the same intersection set
as before:
\[
    \mathsf{IntPts}(L,\mathsf{CurLines})
    =
    \{x\in L : x\in L'
       \text{ for some } L'\in\mathsf{CurLines}\setminus\{L\}\}.
\]
The open cells of $L$ are the connected components of
$L\setminus\mathsf{IntPts}(L,\mathsf{CurLines})$. We verify that
the geometric arguments and the search bounds continue to hold
with this definition.

Two distinct affine lines in $\R^d$ have at most one common
point, since two distinct points determine a unique line.
Consequently, a nondegenerate segment on a carrier other than
$L$ covers at most one input point of $L$. This is the property
used in Lemma~\ref{lem:heavy-forcing} to force a segment on each
heavy line. The bound on the residual set in
Lemma~\ref{lem:residual-bound} follows as in the plane. Also, if
$a=|\mathsf{CurLines}|$, the other $a-1$ lines give at most
$a-1$ distinct intersection points on $L$. Removing these points
leaves at most $a$ open cells. The counts of marked points and
possible endpoints on $L$ therefore hold in every dimension.

Now consider an open cell $C$ of $L$. If another current line
meets $L$, its intersection point was removed when $C$ was
formed. A line disjoint from $L$ misses $C$ altogether. Thus
no other current line passes through $C$. Moreover, the points
on $L$ have a linear order in every dimension. Shrinking a
segment to the extreme input points that it covers and merging
segments inside $C$ therefore work exactly as in
Lemmas~\ref{lem:reduced-normal-form} and~\ref{lem:local-saturation}.
These are the geometric steps used in
Lemma~\ref{lem:support-elimination} to restore coverage after
removing unknown carriers and in
Lemma~\ref{lem:arrangement-normalization} to restrict the possible
endpoints.

Finally, two distinct marked points on a segment still determine
its carrier. Hence the search in
Theorem~\ref{thm:search-completeness} can follow a branch that
reduces the number of missing carriers in
\eqref{eq:segment-witness-deficit} by one at each step.
For $k\geq 1$, the bounds in Table~\ref{tab:segment-search-bounds}
therefore hold independently of $d$. The case $k=0$ is decided
by testing whether $P$ is empty.

It remains to check the cost of the geometric tests when $d$
is part of the input. Represent a line by two distinct input
points $p_0,p_1$ and write $u=p_1-p_0$ for its direction vector.
A point $x$ lies on the line exactly when $x=p_0+\lambda u$ for
some scalar $\lambda$. Choose a coordinate $h$ with $u_h\neq0$.
The $h$-th coordinate determines $\lambda$, and we check the
remaining coordinates by substitution. For points on the line,
sorting by $\lambda$ gives their order. This membership test
also decides equality of two lines by checking whether both
defining points of one lie on the other.

For two lines represented by $p_0+\lambda u$ and $r_0+\mu v$,
an intersection is a solution of
\[
    p_0+\lambda u=r_0+\mu v.
\]
For distinct lines, the system either has a unique solution,
which gives the intersection point, or has no solution. For
two nondegenerate closed segments, take $p_0,r_0$ to be their
initial endpoints and $u,v$ their respective endpoint differences.
The segments intersect exactly when the same system has a
solution with $0\leq\lambda,\mu\leq1$. This formulation also
detects touching and collinear overlap. Singletons are handled
by the point-membership test, with the scalar restricted to
$[0,1]$ when testing membership in a segment.

These systems have $d$ coordinate equations and only two scalar
unknowns. They can be solved exactly over the rationals in time
polynomial in the full input length. As in the planar algorithm,
each current line is determined by original input points, so the
coordinates of its intersections with other current lines have
polynomial bit length. Thus the geometric work per test is
polynomial in $|I|$, while the number of nodes and candidate
subfamilies depends on $k$ as in Lemma~\ref{lem:search-size}.
This gives the stated running time.
\end{proof}
\section{Hardness for freely chosen planar patches}\label{sec:planar-patches}

\patchrevision{%
We now work in $\R^3$ and allow a covering object to contain
three noncollinear points. A \emph{planar patch} is a compact
convex subset of an affine plane. Strict disjointness applies
to the entire patch, including its boundary.
\par}

\subsection{\texorpdfstring{\patchrevision{The planar-patch problem and reduction overview}}{The planar-patch problem and reduction overview}}
\label{patch-sec:overview}

\noindent\fbox{\begin{minipage}{0.94\linewidth}
\patchrevision{%
\textbf{Disjoint Planar-Patch Point Cover.}
Given a finite set $P\subseteq\Q^3$ and an integer $K\ge0$,
decide whether at most $K$ freely chosen, pairwise disjoint
planar patches cover $P$. The parameter is the patch budget $K$.
}
\end{minipage}}
\smallskip

\patchrevision{%
A patch containing three noncollinear points has affine dimension
two. Its \emph{carrier} is its affine hull, the unique plane
containing it. A nonempty patch of smaller affine dimension is a
segment or singleton and is called \emph{degenerate}. In a local
construction we may specify a plane containing a degenerate patch.
The input is $I=(P,K)$ and $|I|$ is its binary encoding length.
\par}

\patchrevision{The Exponential Time Hypothesis (ETH) is the
conjecture that 3-SAT on $N$ variables admits no $2^{o(N)}$-time
algorithm, up to a polynomial factor in the input length.}

\begin{theorem}\label{patch-thm:main}

\textup{\textsc{Disjoint Planar-Patch Point Cover}} in $\R^3$
is $\mathrm{W}[1]$-hard parameterized by the patch budget $K$. \patchrevision{This holds both when
degenerate patches are allowed and when every patch must have affine
dimension two.} \patchrevision{
Under ETH, neither version admits an algorithm with running time
$f(K)|I|^{o(\sqrt K)}$ for any computable function $f$.}

\end{theorem}

\paragraph{\patchrevision{The source problem.}}
\patchrevision{%
Section~\ref{sec:discrete-segments} uses the equality version of
\textsc{Grid Tiling}. Here we reduce from \textsc{Grid Tiling with
Inequality}, where the corresponding coordinate must be
nondecreasing across each adjacency.
\par}

An instance consists of positive integers $\kappa$ and $n$ and a
set $S_{ij}\subseteq\{0,\ldots,n-1\}^2$ for each cell
$(i,j)$ with $0\le i,j<\kappa$. The parameter is $\kappa$.
The question is whether we can choose a pair $(a_{ij},b_{ij})\in S_{ij}$
in every cell so that
\[
\begin{aligned}
a_{ij}&\le a_{i+1,j} &&\text{for }0\le i<\kappa-1,\quad 0\le j<\kappa,\\
b_{ij}&\le b_{i,j+1} &&\text{for }0\le i<\kappa,\quad 0\le j<\kappa-1.
\end{aligned}
\]
A pair $(a,b)$ is \emph{allowed in cell $(i,j)$} if $(a,b)\in S_{ij}$.

\patchrevision{%
Since the constraints involve only comparisons between
coordinate values, we may replace the occurring values
of each coordinate independently by consecutive integers
starting at zero in increasing order. We use the same
replacement in every cell. This preserves all the
inequalities. Thus, assuming that every set $S_{ij}$ is
nonempty, we may take $n$ to be at most the total number
of pairs listed in the input. An instance with an empty
set can be rejected immediately.
\par}

The source problem is $\mathrm{W}[1]$-hard parameterized
by $\kappa$. \patchrevision{
Under ETH, the source problem admits no algorithm
with running time
$f(\kappa)n^{o(\kappa)}$ for any computable function
$f$~\cite[Section~2, p.~19:5]{FeldmannMarx2018}.}

\paragraph{Main components of the reduction.}
The reduction uses selectors to encode the choices made in
the source instance, guards to force patches on prescribed
carrier planes and comparators to enforce inequalities
between selected states. Relays transmit these inequalities
between neighboring cells. Within each cell, a relation
patch certifies that the selected coordinates form an
allowed pair.

The geometric placement preserves the intended relations
and comparisons while preventing unintended incidences.
Finally, a counting argument using the patch budget
ensures that an arbitrary cover induces a valid solution
of the source instance.

\paragraph{\patchrevision{How a cover determines a tiling.}}
\patchrevision{%
Each cell has a fixed input point $O$ and three point lists
$X_a$, $Y_b$ and $W_c$, where $0\le a,b<n$ and $0\le c<n^2$.
The code $c=a+nb$ records the first coordinate $a$ as its remainder
modulo $n$ and the second coordinate $b$ as its quotient. We place
the points so that $O,X_a,Y_b,W_c$ lie in a common plane precisely
when $c=a+nb$ and $(a,b)\in S_{ij}$. A patch covering such a
quadruple is called a \emph{relation patch}.

A \emph{selector} has eight prescribed carrier planes and
encodes a choice of an index, called its \emph{state}. A selector
for each of the three lists must leave its state point uncovered
by its own eight patches. The state is determined by the
assignment of input points called \emph{controls} to the patches.
The construction also uses \emph{guards}, which are input points
that force the prescribed planes and enforce containment of
the anchor points when exactly one patch uses each plane.
A fixed point $O$ lies on none of these prescribed planes.

The reduction must also account for arbitrary covers. An
\emph{atom} comprises the input points of a single selector or
the singleton $\{O\}$ of a cell. The budget allows at most
$\kappa^2$ extra patches after choosing one patch per prescribed
plane. Only relation patches can meet four atoms. A patch
that covers a control or duplicates a carrier already meets
that selector's atom and can meet at most two other atoms.
The count in Theorem~\ref{patch-thm:budget} then forces one
relation patch per cell and the intended control assignments.

Finally, consecutive selectors on a \emph{wire} can be disjoint
only if their states are nondecreasing. Wires from $(i,j)$ to
$(i+1,j)$ compare first coordinates. Wires from $(i,j)$ to
$(i,j+1)$ compare second coordinates. The states recorded by
the relation patches therefore give a tiling.
\par}

\paragraph{\patchrevision{Anchors and traces.}}
\patchrevision{%
An \emph{anchor} is a point that a specified patch must contain.
The reduction places guards near an anchor to force its containment
without requiring the anchor itself to be an input point.

For patches $G,G'$ on distinct nonparallel planes $H_G,H_{G'}$,
the \emph{interface} is the line $\ell=H_G\cap H_{G'}$.
The \emph{trace} of $G$ on $\ell$ is $G\cap\ell$, which is empty,
a singleton or a closed interval by compactness and convexity.
Since every common point lies on $\ell$,
\[
    G\cap G'=(G\cap\ell)\cap(G'\cap\ell).
\]
For instance, $z=0$ and $y=0$ meet on the $x$-axis. If the two
traces are $[a,b]$ and $[c,d]$ in the $x$-coordinate, the
patches are disjoint exactly when $b<c$ or $d<a$.
\par}

\subsection{\texorpdfstring{\patchrevision{A selector with explicit sentinels}}{A selector with explicit sentinels}}
\patchrevision{%
Fix $m\ge1$. A selector of length $m$ uses eight pairwise disjoint
compact convex patches $A,B,\bar A,\bar B,T,\bar T,U,\bar U$.
Its ordinary tokens $w_0,\ldots,w_{m-1}$ lie on a common line.
The controls and the auxiliary endpoint positions, called
\emph{sentinels}, determine which token cannot be covered.

A \emph{realization} places one patch on each designated plane.
Under the anchor and control ownership requirements below, a
disjoint realization has a state $p\in\{0,\ldots,m-1\}$ and
leaves $w_p$ uncovered. For each $p$, the proof constructs a
\emph{canonical realization} that covers every other ordinary
token. Each of its patches is the convex hull of its anchors
and the controls and tokens assigned to it.
\par}

Choose numbers $s_i$ satisfying
$i\le s_i\le i+1/10$ for $0\le i<m$.
Introduce two auxiliary endpoint indices, $-1$ and $m$,
called sentinel indices, and set
$s_{-1}=-1$ and $s_m=m$.
For every $i\in\{-1,0,\ldots,m\}$, define
\[
w_i=(s_i,0,0),\qquad
c_i=(5s_i/6,1,0),\qquad
d_i=(5s_i/6,0,1).
\]
The ordinary tokens $w_0,\ldots,w_{m-1}$ lie on the local $x$-axis, which we call the \emph{selector axis}.
The points $c_0,\ldots,c_{m-1}$ and
$d_0,\ldots,d_{m-1}$ form two families of controls,
lying on the lines $(y,z)=(1,0)$ and $(y,z)=(0,1)$,
respectively.
The sentinel-indexed points serve as endpoint anchors
or auxiliary points in the proof.

The two remaining families of control points are
\[
r_i=(i,3,3),\qquad v_i=(i,2,2),
\qquad 0\le i\le m.
\]
Thus $r_0,\ldots,r_m$ lie on the line $(y,z)=(3,3)$,
and $v_0,\ldots,v_m$ lie on the line $(y,z)=(2,2)$.
These families will help synchronize the assignments
of the $c$ and $d$ controls.

Choose a \patchrevision{real} number $M\ge10(m+1)$ and define
\[
Q_T=(-M,6,2),\qquad Q_{\bar T}=(M,2,6).
\]
The outgoing and incoming labels specify the direction in which we
will compare consecutive selectors. We call $Q_T$ the \emph{outgoing port anchor} of $T$
and $Q_{\bar T}$ the \emph{incoming port anchor} of $\bar T$. They will also be used later to connect
selectors and compare their encoded choices.

Table~\ref{tab:selector-anchors} specifies the carrier plane and fixed
anchors of each patch. In the local construction, each patch
must lie in its listed plane and contain all its listed anchors.

\begin{table}[htbp]
\centering
\small
\caption[Carrier planes and fixed anchors of the selector patches]{Carrier planes and fixed anchors of the eight selector patches.}
\label{tab:selector-anchors}
\begin{tabular}{lll}
\toprule
Patch & Carrier plane & Fixed anchors\\
\midrule
$A$
& $z=0$
& $P_A=(0,6,0)$, $w_{-1}$\\
$B$
& $y=0$
& $P_B=(0,0,6)$, $w_m$\\
$\bar A$
& $z-y=-1$
& $E_{\bar A}=(0,8/3,5/3)$, $c_m$\\
$\bar B$
& $z-y=1$
& $E_{\bar B}=(0,5/3,8/3)$, $d_{-1}$\\
$T$
& $y+3z=12$
& $C_T=(1/8,-3/2,9/2)$, $r_0$, $Q_T$\\
$\bar T$
& $3y+z=12$
& $C_{\bar T}=(-5/8,9/2,-3/2)$, $r_m$, $Q_{\bar T}$\\
$U$
& $y=2$
& $C_U=(-1/8,2,1/2)$, $v_0$\\
$\bar U$
& $z=2$
& $C_{\bar U}=(-3/8,1/2,2)$, $v_m$\\
\bottomrule
\end{tabular}
\end{table}

We call the following coverage conditions the \emph{control ownership
requirements}. For $0\le i<m$, each $c_i$ must be covered by $A$ or $\bar A$
and each $d_i$ by $B$ or $\bar B$.
For $0\le i\le m$, each $r_i$ must be covered by $T$ or $\bar T$
and each $v_i$ by $U$ or $\bar U$.
Since the patches are pairwise disjoint, each control belongs
to exactly one patch in its designated pair.

For points ordered along a line, a prefix is an initial
consecutive block and a suffix is a final consecutive block.
Convexity, disjointness and the endpoint anchors will force
the controls in each family to be divided into a prefix
and a suffix between their designated patches.
For example, a split of the $c$ controls at index $p$ means
that $A$ contains those with $i<p$ and $\bar A$ contains
those with $i\ge p$.
The proof below shows how the four families constrain one
another so that their split positions determine a common
index $p$.

\patchrevision{%
The next lemma assumes both anchor containment and control
ownership. Section~\ref{patch-sec:generic} and
Theorem~\ref{patch-thm:budget} show how the guards and the budget
enforce these conditions in a cover of the full instance.
\par}

\begin{lemma}\label{patch-lem:selector}
Under the stated anchor and control ownership requirements, every pairwise-disjoint realization of the eight patches has a state $p\in\{0,\ldots,m-1\}$ such that $w_p$ belongs to none of them. Conversely, every such state has a canonical pairwise-disjoint realization covering all the other tokens.
\end{lemma}

\begin{proof}
On each control line, convexity places every control between two
controls of the same patch in that patch. Since all controls have a
designated owner and the patches are disjoint, the patch containing
the left endpoint takes a prefix and the patch containing the right
endpoint takes the remaining suffix. Write $p$ for the first $c$-index assigned to $\bar A$, $q$ for the last $d$-index assigned to $\bar B$, $t$ for the last $r$-index assigned to $T$, and $u$ for the last $v$-index assigned to $U$.
The endpoint anchors determine the initial ranges of
$p,q,t,u$. Since $P_A,w_{-1}\in A$, convexity gives
\[
c_{-1}=\frac16P_A+\frac56w_{-1}\in A.
\]
Disjointness therefore excludes $c_{-1}$ from $\bar A$.
Since $c_m$ is a fixed anchor of $\bar A$, the first
$c$-index $p$ assigned to $\bar A$ satisfies $-1<p\le m$.

Similarly, $d_{-1}$ is a fixed anchor of $\bar B$.
On the other hand, $P_B,w_m\in B$ and convexity give
\[
d_m=\frac16P_B+\frac56w_m\in B.
\]
Disjointness excludes $d_m$ from $\bar B$.
Thus the last $d$-index $q$ assigned to $\bar B$
satisfies $-1\le q<m$.

The fixed anchors $r_0\in T$ and $r_m\in\bar T$
ensure that the last $r$-index $t$ assigned to $T$
satisfies $0\le t<m$.
Likewise, $v_0\in U$ and $v_m\in\bar U$
give $0\le u<m$.
Since all four indices are integers, we obtain
\[
0\le p\le m,\qquad -1\le q<m,\qquad 0\le t,u<m.
\]

Table~\ref{tab:selector-traces} gives intervals that the patches
must contain in every realization. To see how the endpoints are
forced, consider $A$. For $j=-1,p-1$, the point
$\tfrac35 P_A+\tfrac25 c_j=(s_j/3,4,0)$ lies in $A$. Thus $A$
contains the entire first interval in the table. The corresponding
endpoints for $B$ follow from $P_B,d_{q+1},d_m$. In the other
entries, intersect the segments from the fixed anchors to the
extreme assigned controls or to the port anchors with the stated
line. The edge calculations below for the canonical hulls give the
same endpoints, using the appropriate split index for each patch.
In each row, let $G,G'$ denote the two patches in the
order listed and let $\ell$ be the intersection of
their carrier planes. The last two columns
give intervals contained in $G\cap\ell$ and $G'\cap\ell$, respectively.
In both columns $[a,b]$ represents the points on $\ell$ with $a\le x\le b$.

\begin{table}[htbp]
\centering
\small
\caption{Intervals contained in the traces of the two patches on
         each interface. Each interval gives the $x$-coordinates
         along the line specified by $(y,z)$.}
\label{tab:selector-traces}
\begin{tabular}{@{}cccll@{}}
\toprule
$G$ & $G'$ & Interface $(y,z)$
& Interval for $G$ & Interval for $G'$ \\
\midrule
$A$ & $\bar T$ & $(4,0)$
& $[-1/3,s_{p-1}/3]$
& $[(t-1/4)/3,M/5-1/2]$ \\
$T$ & $B$ & $(0,4)$
& $[1/10-M/5,(t+1/4)/3]$
& $[s_{q+1}/3,m/3]$ \\
$\bar B$ & $\bar U$ & $(1,2)$
& $[-1/3,s_q/3]$
& $[(u+1/4)/3,(m-3/4)/3]$ \\
$U$ & $\bar A$ & $(2,1)$
& $[-1/12,(u-1/4)/3]$
& $[s_p/3,m/3]$ \\
\bottomrule
\end{tabular}
\end{table}

Since the patches are pairwise disjoint, the two listed intervals in each row must be disjoint.
In every row, the right endpoint of the second interval
is greater than the left endpoint of the first, using
$M\ge10(m+1)$ and $m\ge1$.
Thus the second interval cannot lie entirely to the left
of the first. The first interval must therefore lie
strictly to the left of the second.
Comparing their adjacent endpoints gives
\[
s_{p-1}<t-1/4,\quad t+1/4<s_{q+1},\quad
s_q<u+1/4,\quad u-1/4<s_p.
\]

Using $i\le s_i\le i+1/10$, the four inequalities give,
respectively,
\[
p<t+\frac34,\qquad
t<q+\frac{17}{20},\qquad
q<u+\frac14,\qquad
u<p+\frac7{20}.
\]
Since $p,q,t,u$ are integers, these imply
\[
p\le t\le q\le u\le p.
\]
Hence $p=q=t=u\in\{0,\ldots,m-1\}$.
We now show that none of the eight patches can contain $w_p$.
Since the four split indices coincide, the control assignments
give $c_p\in\bar A$ and $d_p\in\bar B$.

Suppose first that $w_p\in A$.
The fixed anchor $P_A$ also belongs to $A$, so convexity
requires $A$ to contain the entire segment joining
$P_A$ to $w_p$.
However,
\[
c_p=\frac16P_A+\frac56w_p
\]
lies on this segment. Hence $c_p\in A\cap\bar A$,
contradicting pairwise disjointness.
Therefore $w_p\notin A$.

Similarly, if $w_p\in B$, then $P_B\in B$ and convexity
would imply
\[
d_p=\frac16P_B+\frac56w_p\in B.
\]
Since $d_p\in\bar B$, this would contradict the
disjointness of $B$ and $\bar B$.
Thus $w_p\notin B$.

Finally, $w_p$ lies on the $x$-axis, where $y=z=0$.
Substituting $y=z=0$ into the carrier equations of
$\bar A,\bar B,T,\bar T,U,\bar U$ shows that none
of these six planes meets the $x$-axis.
Consequently none of their patches can contain $w_p$.
Thus $w_p$ is uncovered by all eight patches.

We next prove the converse by constructing a canonical
realization for every prescribed state
$p\in\{0,\ldots,m-1\}$.
Define the eight patches by
\begin{align*}
A&=\operatorname{conv}\{P_A,w_{-1},w_{p-1}\},\\
B&=\operatorname{conv}\{P_B,w_{p+1},w_m\},\\
\bar A&=\operatorname{conv}\{E_{\bar A},c_p,c_m\},\\
\bar B&=\operatorname{conv}\{E_{\bar B},d_{-1},d_p\},\\
T&=\operatorname{conv}\{C_T,r_0,r_p,Q_T\},\\
\bar T&=\operatorname{conv}
\{C_{\bar T},r_{p+1},r_m,Q_{\bar T}\},\\
U&=\operatorname{conv}\{C_U,v_0,v_p\},\\
\bar U&=\operatorname{conv}\{C_{\bar U},v_{p+1},v_m\}.
\end{align*}
These definitions also apply when $p=0$ or $p=m-1$,
using the sentinel points $w_{-1},w_m$.
Repeated vertices in a convex hull cause no difficulty.

Each patch is compact and convex.
Every defining vertex lies in its prescribed carrier
plane, so the entire patch lies in that plane.
The definitions also include all prescribed fixed anchors.

We first verify coverage.
Since $i\le s_i\le i+1/10$ for $0\le i<m$, with
$s_{-1}=-1$ and $s_m=m$, we have
\[
s_i\le i+\frac1{10}<i+1\le s_{i+1}
\qquad\text{for }-1\le i<m.
\]
Thus $w_{-1},w_0,\ldots,w_m$ occur in this order
along the $x$-axis.
The segment $w_{-1}w_{p-1}$ contained in $A$
therefore covers all $w_i$ with $-1\le i<p$.
Similarly, the segment $w_{p+1}w_m$ contained in $B$
covers all $w_i$ with $p<i\le m$.

For every $-1\le i\le m$, the identities
\[
c_i=\frac16P_A+\frac56w_i,\qquad
d_i=\frac16P_B+\frac56w_i
\]
show that $c_i$ lies on the segment $P_Aw_i$
and $d_i$ lies on the segment $P_Bw_i$.
Consequently, $A$ contains every $c_i$ with $-1\le i<p$,
and $B$ contains every $d_i$ with $p<i\le m$.
The segment $c_pc_m$ contained in $\bar A$
covers all $c_i$ with $p\le i\le m$.
Likewise, the segment $d_{-1}d_p$ contained in $\bar B$
covers all $d_i$ with $-1\le i\le p$.

The remaining controls lie on the segments
$r_0r_p\subseteq T$, $r_{p+1}r_m\subseteq\bar T$,
$v_0v_p\subseteq U$ and
$v_{p+1}v_m\subseteq\bar U$.
Thus every required control is covered according to
its designated ownership requirement.
Moreover, every ordinary token other than $w_p$
is covered.

We now prove pairwise disjointness.
First, we identify which patch pairs can possibly meet.
Consider the projection
\[
\pi:\mathbb R^3\longrightarrow\mathbb R^2,
\qquad \pi(x,y,z)=(y,z).
\]
If two patches have a common point, their projections
must also have a common point.
For each canonical hull, all its defining vertices
project onto a common line.
Its projection is the closed segment whose endpoints
are listed in Table~\ref{tab:selector-projections}.

\begin{table}[htbp]
\centering
\small
\caption[Endpoints of the projected segments]{Endpoints of the projections of the eight canonical patches onto the $yz$-plane.}
\label{tab:selector-projections}
$\begin{array}{c|c@{\qquad}c|c}
\text{Patch} & \text{Endpoints }(y,z) &
\text{Patch} & \text{Endpoints }(y,z)\\
\hline
A&(0,0),(6,0)
&B&(0,0),(0,6)\\
\bar A&(1,0),(8/3,5/3)
&\bar B&(0,1),(5/3,8/3)\\
T&(-3/2,9/2),(6,2)
&\bar T&(9/2,-3/2),(2,6)\\
U&(2,1/2),(2,2)
&\bar U&(1/2,2),(2,2)
\end{array}$
\end{table}
Solving the equations of the lines containing these
segments and checking whether each intersection lies
within both segments gives exactly nine intersecting
pairs of projections.
The corresponding patch pairs are listed in
Table~\ref{tab:selector-canonical-traces}.
Every other pair has disjoint projections and hence
consists of disjoint patches.

For each of the nine remaining pairs, any common point
must lie on the intersection of their carrier planes.
We therefore calculate the traces of the two patches
on that line.
In Table~\ref{tab:selector-canonical-traces}, the first four rows
are the pairs used to synchronize the split indices. The five rows
below the horizontal rule are the additional pairs needed here. The patches
are denoted by $G$ and $G'$.
The displayed $(y,z)$-coordinates specify their common
interface line
\[
\ell=\{(x,y,z):x\in\mathbb R\}.
\]
The last two columns give the exact traces
$G\cap\ell$ and $G'\cap\ell$, expressed as intervals
of $x$-coordinates.

\begin{table}[htbp]
\centering
\small
\caption{Exact traces of the canonical patches on all
nine interfaces where their projections intersect.
Each interval records $x$-coordinates along the line
specified by the $(y,z)$-coordinates in its row.}
\label{tab:selector-canonical-traces}
\begin{tabular}{lllll}
\toprule
$G$ & $G'$ & Interface $(y,z)$
& Trace of $G$ & Trace of $G'$\\
\midrule
$A$ & $\bar T$ & $(4,0)$
& $[-1/3,s_{p-1}/3]$
& $[(p-1/4)/3,M/5-1/2]$\\
$T$ & $B$ & $(0,4)$
& $[1/10-M/5,(p+1/4)/3]$
& $[s_{p+1}/3,m/3]$\\
$\bar B$ & $\bar U$ & $(1,2)$
& $[-1/3,s_p/3]$
& $[(p+1/4)/3,(m-3/4)/3]$\\
$U$ & $\bar A$ & $(2,1)$
& $[-1/12,(p-1/4)/3]$
& $[s_p/3,m/3]$\\
\midrule
$A$ & $B$ & $(0,0)$
& $[-1,s_{p-1}]$
& $[s_{p+1},m]$\\
$A$ & $\bar A$ & $(1,0)$
& $[-5/6,5s_{p-1}/6]$
& $[5s_p/6,5m/6]$\\
$\bar B$ & $B$ & $(0,1)$
& $[-5/6,5s_p/6]$
& $[5s_{p+1}/6,5m/6]$\\
$T$ & $\bar T$ & $(3,3)$
& $[1/20-3M/5,p]$
& $[p+1,3M/5-1/4]$\\
$U$ & $\bar U$ & $(2,2)$
& $[0,p]$
& $[p+1,m]$\\
\bottomrule
\end{tabular}
\end{table}

The trace endpoints in
Table~\ref{tab:selector-canonical-traces}
are obtained by intersecting the edges of the defining
hulls with their interface lines.
For example, the interface of $A$ and $\bar T$ is
$\ell=\{(x,4,0):x\in\mathbb R\}$.
The endpoints of $A\cap\ell$ are
\[
\frac23P_A+\frac13w_j
=\left(\frac{s_j}{3},4,0\right),
\qquad j\in\{-1,p-1\}.
\]
The endpoints of $\bar T\cap\ell$ are
\begin{align*}
\frac23C_{\bar T}+\frac13r_{p+1}
&=\left(\frac{p-1/4}{3},4,0\right),\\
\frac45C_{\bar T}+\frac15Q_{\bar T}
&=\left(\frac M5-\frac12,4,0\right).
\end{align*}
These calculations give the row for $(A,\bar T)$.
The same calculation on the corresponding interface
lines gives the rows for $(T,B)$,
$(\bar B,\bar U)$ and $(U,\bar A)$.

For these four patch pairs, the following strict
inequalities show that the first trace lies entirely
to the left of the second:
\begin{align*}
s_{p-1}
&\le p-\frac9{10}<p-\frac14,\\
p+\frac14
&<p+1\le s_{p+1},\\
s_p
&\le p+\frac1{10}<p+\frac14,\\
p-\frac14
&<p\le s_p.
\end{align*}
The inequalities involving $s_{p-1}$ or $s_{p+1}$
remain valid when these are sentinel values.
Thus the pairs
$(A,\bar T)$, $(T,B)$, $(\bar B,\bar U)$ and $(U,\bar A)$
are disjoint.

We next explain the five other rows of
Table~\ref{tab:selector-canonical-traces}.
The interface of $A$ and $B$ is the $x$-axis.
Their traces are exactly the segments
$w_{-1}w_{p-1}$ and $w_{p+1}w_m$.

The interface of $A$ and $\bar A$ is the $c$ control
line, given by $(y,z)=(1,0)$.
Their traces are the segments $c_{-1}c_{p-1}$
and $c_pc_m$.
Similarly, the interface of $\bar B$ and $B$ is the
$d$ control line, given by $(y,z)=(0,1)$.
Their traces are the segments $d_{-1}d_p$
and $d_{p+1}d_m$.
Since
\[
s_{p-1}<s_p<s_{p+1},
\]
the two traces are strictly separated in each of
these three patch pairs.

For $T$ and $\bar T$, the two carrier equations
\[
y+3z=12,\qquad 3y+z=12
\]
give the interface $(y,z)=(3,3)$.
On this line, one endpoint of the trace of $T$ is
\[
\frac25C_T+\frac35Q_T
=\left(\frac1{20}-\frac{3M}{5},3,3\right),
\]
and its other endpoint is $r_p=(p,3,3)$.
Likewise, the trace of $\bar T$ has endpoints
$r_{p+1}=(p+1,3,3)$ and
\[
\frac25C_{\bar T}+\frac35Q_{\bar T}
=\left(\frac{3M}{5}-\frac14,3,3\right).
\]
The choice $M\ge10(m+1)$ places the first additional
endpoint to the left of $r_0$ and the second to the
right of $r_m$.
The two traces are strictly separated because $p<p+1$.

Finally, the interface of $U$ and $\bar U$ is the
$v$ control line, given by $(y,z)=(2,2)$.
Their traces are the segments $v_0v_p$
and $v_{p+1}v_m$.
These are also strictly separated because $p<p+1$.

We have therefore checked disjointness for every pair
with intersecting projections.
All other patch pairs have disjoint projections.
Consequently, all eight canonical hulls are pairwise
disjoint.

The traces of $A$ and $B$ on the $x$-axis exclude $w_p$,
since $s_{p-1}<s_p<s_{p+1}$.
The other six prescribed carrier planes do not meet
the $x$-axis, so their patches cannot contain $w_p$.
Thus the canonical realization satisfies all anchor
and control ownership requirements and leaves exactly
$w_p$ uncovered among the ordinary tokens.
This proves the converse.
\end{proof}

\subsubsection*{Connecting selectors through two designated lines}

The preceding lemma shows how a selector encodes an index
$p$ by leaving the token $w_p$ uncovered.
We now describe how the same index determines the positions
of two trace endpoints.
These endpoints will later allow us to compare the choices
made by different selectors.

For this purpose, designate the following two lines,
both parallel to the $x$-axis:
\begin{align*}
\ell^+
&=\{(x,9/2,5/2):x\in\mathbb R\},\\
\ell^-
&=\{(x,5/2,9/2):x\in\mathbb R\}.
\end{align*}
The line $\ell^+$ lies in the carrier $y+3z=12$
of $T$, while $\ell^-$ lies in the carrier $3y+z=12$
of $\bar T$.
We call them the outgoing and incoming port lines,
respectively.
Here, a port line is simply a designated line on which
a patch's trace will be used to connect this selector
to another selector.

Consider the canonical realization in state $p$.
Expressed as intervals of $x$-coordinates, the two
traces are
\begin{align*}
T\cap\ell^+
&:\left[\frac1{40}-\frac{4M}{5},
        \frac{p-M}{2}\right],\\
\bar T\cap\ell^-
&:\left[\frac{p+1+M}{2},
        \frac{4M}{5}-\frac18\right].
\end{align*}

To obtain the first interval, recall that
\[
T=\operatorname{conv}\{C_T,r_0,r_p,Q_T\}.
\]
The outgoing line meets the segment $Q_Tr_p$ at
\[
\frac12Q_T+\frac12r_p
=\left(\frac{p-M}{2},\frac92,\frac52\right).
\]
It meets the segment $Q_TC_T$ at
\[
\frac45Q_T+\frac15C_T
=\left(\frac1{40}-\frac{4M}{5},
       \frac92,\frac52\right).
\]
These are the two endpoints of $T\cap\ell^+$.

Similarly,
\[
\bar T=\operatorname{conv}
\{C_{\bar T},r_{p+1},r_m,Q_{\bar T}\}.
\]
The incoming line meets the segment $Q_{\bar T}r_{p+1}$
at
\[
\frac12Q_{\bar T}+\frac12r_{p+1}
=\left(\frac{p+1+M}{2},\frac52,\frac92\right),
\]
and it meets the segment $Q_{\bar T}C_{\bar T}$ at
\[
\frac45Q_{\bar T}+\frac15C_{\bar T}
=\left(\frac{4M}{5}-\frac18,
       \frac52,\frac92\right).
\]
These are the two endpoints of $\bar T\cap\ell^-$.

Thus the right endpoint of the outgoing trace has
$x$-coordinate $(p-M)/2$, and the left endpoint of the
incoming trace has $x$-coordinate $(p+1+M)/2$.
Increasing $p$ by one moves each of these endpoints
by exactly $1/2$ in the positive $x$-direction.
The other endpoint of each trace is independent of $p$.

In the later construction, we place two selectors so that
the outgoing port line of one coincides with the incoming
port line of the other.
Their patches can then be disjoint only if the corresponding
trace intervals are disjoint.
Because the relevant endpoints depend on the selected
indices, this disjointness condition will impose an
inequality between those indices.

We now allow the outgoing and incoming port anchors to be placed
at different distances along the $x$-direction. We also consider
a version of the selector in which the ordinary tokens
$w_0,\ldots,w_{m-1}$ are omitted. We call this version a
\emph{token-free relay}. It retains all the controls and fixed
anchors, including the sentinel anchors $w_{-1}$ and $w_m$.
Its state is determined by the control assignments.

\begin{lemma}[Independent port anchor positions]
\label{patch-lem:unequal}

Let $M_+$ and $M_-$ be independently chosen \patchrevision{real} numbers
satisfying $M_+,M_-\ge 10(m+1)$. In the construction of
Lemma~\ref{patch-lem:selector}, take
\[
Q_T=(-M_+,6,2)
\qquad\text{and}\qquad
Q_{\bar T}=(M_-,2,6).
\]
For both the selector and the token-free relay, the following hold.
\begin{enumerate}
\item In every pairwise-disjoint realization satisfying the
prescribed carrier, anchor and control ownership requirements,
the four split indices satisfy
\[
p=q=t=u\in\{0,\ldots,m-1\}.
\]
In the selector, the ordinary token $w_p$ is uncovered by all
eight patches.

\item For every $p\in\{0,\ldots,m-1\}$, there exists a canonical
pairwise-disjoint realization of state $p$. In the selector,
this realization covers every ordinary token except $w_p$.
In both versions, the outgoing and incoming traces of the
canonical realization have the following $x$-coordinate intervals:
\[
\begin{aligned}
\{x:(x,9/2,5/2)\in T\}
  &=\left[\frac1{40}-\frac{4M_+}{5},
           \frac{p-M_+}{2}\right],\\
\{x:(x,5/2,9/2)\in\bar T\}
  &=\left[\frac{p+1+M_-}{2},
           \frac{4M_-}{5}-\frac18\right].
\end{aligned}
\]
\end{enumerate}

\end{lemma}

\begin{proof}
We first prove that the four split indices $p,q,t,u$ coincide in every
pairwise-disjoint realization satisfying the hypotheses.
Moving $Q_T$ and $Q_{\bar T}$ changes only their $x$-coordinates.
In particular, the control points and the anchors that determine
the prefix and suffix assignments are the same as in
Lemma~\ref{patch-lem:selector}. We may therefore define
$p,q,t,u$ as in that lemma, with
\[
0\le p\le m,\qquad -1\le q<m,\qquad 0\le t,u<m.
\]

Consider the four pairs of patches in
Table~\ref{tab:selector-traces}. Only the first two rows
involve a port anchor. We check how the two new anchor
positions affect those rows.

For the pair $(A,\bar T)$, the interface is the line
$(y,z)=(4,0)$. The interval for $A$ is
$[-1/3,s_{p-1}/3]$. The right endpoint of the interval
listed for $\bar T$ comes from the point
\[
\frac45 C_{\bar T}+\frac15 Q_{\bar T}
=\left(\frac{M_-}{5}-\frac12,4,0\right).
\]
Its left endpoint comes from the segment joining
$C_{\bar T}$ to $r_{t+1}$ and hence still has
$x$-coordinate $(t-1/4)/3$. Thus the two patches must
contain, on their common interface, the respective intervals
\[
\left[-\frac13,\frac{s_{p-1}}3\right]
\qquad\text{and}\qquad
\left[\frac{t-1/4}{3},\frac{M_-}{5}-\frac12\right].
\]
Since $M_-\ge10(m+1)$, the right endpoint of the second
interval is greater than $m/3$ and hence greater than
$-1/3$. The second interval therefore cannot lie to the
left of the first. Disjointness forces the right endpoint
of the first interval to be strictly smaller than the left
endpoint of the second. This gives
\[
s_{p-1}<t-\frac14.
\]

For the pair $(T,B)$, the interface is the line $(y,z)=(0,4)$.
The left endpoint of the interval listed for $T$ comes from
\[
\frac45 C_T+\frac15 Q_T
=\left(\frac1{10}-\frac{M_+}{5},0,4\right).
\]
Its right endpoint comes from the segment joining $C_T$
to $r_t$. The two intervals in this row are therefore
\[
\left[\frac1{10}-\frac{M_+}{5},\frac{t+1/4}{3}\right]
\qquad\text{and}\qquad
\left[\frac{s_{q+1}}3,\frac m3\right].
\]
Since $M_+\ge10(m+1)$, the left endpoint of the first
interval is less than $-1/3$ and hence less than $m/3$.
Again, only the first interval can lie to the left of the
second. Comparing their adjacent endpoints gives
\[
t+\frac14<s_{q+1}.
\]

The pairs $(\bar B,\bar U)$ and $(U,\bar A)$ involve
neither $T$ nor $\bar T$. The last two rows of
Table~\ref{tab:selector-traces} therefore give
\[
s_q<u+\frac14
\qquad\text{and}\qquad
u-\frac14<s_p.
\]
Using $i\le s_i\le i+1/10$, which also holds for the
sentinel values, the four inequalities give
\[
p<t+\frac34,\qquad
t<q+\frac{17}{20},\qquad
q<u+\frac14,\qquad
u<p+\frac7{20}.
\]
Since the indices are integers,
$p\le t\le q\le u\le p$. Thus
\[
p=q=t=u\in\{0,\ldots,m-1\}.
\]

To see why the same argument applies to a token-free relay,
consider how the intervals for $A$ and $B$ were obtained.
The patch $A$ contains $P_A$ and the points
$c_{-1},c_{p-1}$. For $j\in\{-1,p-1\}$, it therefore
contains the point
\[
\frac35P_A+\frac25c_j
=\left(\frac{s_j}{3},4,0\right).
\]
These two points and the segment between them give the
required interval for $A$ on $(y,z)=(4,0)$. Similarly,
$B$ contains $P_B$ and $d_{q+1},d_m$. For
$j\in\{q+1,m\}$, it contains
\[
\frac35P_B+\frac25d_j
=\left(\frac{s_j}{3},0,4\right),
\]
giving its required interval on $(y,z)=(0,4)$.
Here $c_{-1}\in A$ and $d_m\in B$ follow from the
sentinel anchors $w_{-1}\in A$ and $w_m\in B$, which
the relay retains. All the other intervals used above
come from fixed anchors and assigned controls as well.
Thus omitting the ordinary tokens preserves all four
inequalities that force the split indices to coincide.

For a selector with ordinary input tokens, the common index $p$ gives an uncovered
ordinary token. Indeed, $c_p\in\bar A$ and $d_p\in\bar B$.
If $A$ contained $w_p$, convexity would place
$c_p=\frac16P_A+\frac56w_p$ in $A\cap\bar A$.
Likewise, if $B$ contained $w_p$, then
$d_p=\frac16P_B+\frac56w_p$ would belong to $B\cap\bar B$.
Both conclusions contradict pairwise disjointness.
The other six carrier planes miss the $x$-axis.
This proves the first part of the lemma.

For the converse, fix $p\in\{0,\ldots,m-1\}$ and take the
canonical hulls from Lemma~\ref{patch-lem:selector}, using
the new $Q_T$ in $T$ and the new $Q_{\bar T}$ in $\bar T$.
Each hull contains its prescribed anchors and assigned
controls. As before, $A$ covers the ordinary tokens with
index less than $p$ and $B$ covers those with index greater
than $p$. The same hulls can be used for a relay because
omitting these tokens removes only the requirement to
cover them.

It remains to check that the canonical hulls are disjoint.
The projection onto the $yz$-plane discards the
$x$-coordinate, so moving the port anchors in the
$x$-direction preserves the projected segment of every hull.
It therefore suffices to check the nine pairs in
Table~\ref{tab:selector-canonical-traces}.

For the first four pairs, substitute $q=t=u=p$ in the
intervals considered above. In each row, the right endpoint
of the first trace lies strictly to the left of the left
endpoint of the second, by the respective inequalities
\[
s_{p-1}<p-\frac14,\qquad
p+\frac14<s_{p+1},\qquad
s_p<p+\frac14,\qquad
p-\frac14<s_p.
\]
These follow directly from $i\le s_i\le i+1/10$.
Among the remaining five pairs, only $(T,\bar T)$ involves
a modified hull. The pairs $(A,B)$, $(A,\bar A)$,
$(\bar B,B)$ and $(U,\bar U)$ are disjoint by
Lemma~\ref{patch-lem:selector}.

For $(T,\bar T)$, the interface is the line $(y,z)=(3,3)$.
The hull $T$ has $r_0,r_p$ on this line, and the segment
$C_TQ_T$ meets it at
\[
\frac25C_T+\frac35Q_T
=\left(\frac1{20}-\frac{3M_+}{5},3,3\right).
\]
The trace is the convex hull of these three points.
Since $\frac1{20}-\frac{3M_+}{5}<0$, its interval of
$x$-coordinates is $[\frac1{20}-\frac{3M_+}{5},p]$.
Likewise, $\bar T$ has $r_{p+1},r_m$ on the interface,
and $C_{\bar T}Q_{\bar T}$ meets it at
\[
\frac25C_{\bar T}+\frac35Q_{\bar T}
=\left(\frac{3M_-}{5}-\frac14,3,3\right).
\]
Since $\frac{3M_-}{5}-\frac14>m$, this trace has interval
$[p+1,\frac{3M_-}{5}-\frac14]$.
The first trace ends at $p$ and the second begins at $p+1$,
so the patches are disjoint. This completes the check for
all nine pairs. In the selector, the first part of the proof
now shows that $w_p$ is the only ordinary token left uncovered.

Finally, we compute the canonical traces on the two port
lines. On the outgoing line $\ell^+$, the segment $Q_TC_T$
gives the left endpoint and $Q_Tr_p$ gives the right endpoint.
Their $x$-coordinates are, respectively,
\[
\frac45(-M_+)+\frac15\cdot\frac18
=\frac1{40}-\frac{4M_+}{5},
\qquad
\frac12(-M_+)+\frac12p
=\frac{p-M_+}{2}.
\]
On the incoming line $\ell^-$, the segment
$Q_{\bar T}r_{p+1}$ gives the left endpoint and
$Q_{\bar T}C_{\bar T}$ gives the right endpoint.
Their $x$-coordinates are
\[
\frac12M_-+\frac12(p+1)
=\frac{p+1+M_-}{2},
\qquad
\frac45M_-+\frac15\left(-\frac58\right)
=\frac{4M_-}{5}-\frac18.
\]
The coefficients in these convex combinations are the same
as for equal anchor distances because the $y$- and
$z$-coordinates determine where each segment meets its
port line. This gives the two intervals in the statement.
\end{proof}

\subsection{\texorpdfstring{\patchrevision{Forcing carriers and anchors with guards}}{Forcing carriers and anchors with guards}}

\patchrevision{%
The selector lemma prescribes a plane and anchors for each
patch. For an anchor $a$ on a plane $H$, we place input points
in $H$ near $a$, called the \emph{guards of $a$}. Their number
forces a two-dimensional patch on $H$. When exactly one patch
uses $H$ as its carrier, their placement forces that patch to
contain $a$ in its relative interior. The construction can
therefore use an anchor even when $a$ is absent from the input.
\par}

\begin{lemma}\label{patch-lem:guard}

Let $H$ be a rational affine plane in $\mathbb R^3$, let
$a\in H\cap\mathbb Q^3$ and let $K\ge1$ be an integer.
For every rational $\delta>0$, one can construct a set $S_a$
of $4K+4$ rational points in $H$, each at distance less than
$\delta$ from $a$, with the following property:

Suppose that at most $K$ convex planar patches cover $S_a$ and
that exactly one of these patches, denoted by $P$, has carrier
plane $H$. Then $P$ contains a neighborhood of $a$ in $H$.
In particular, $P$ is two-dimensional and $a$ lies in its
relative interior. The coordinates of the guards have encoding
length polynomial in the encoding lengths of $H$, $a$, $\delta$
and $K$.

\end{lemma}

\begin{proof}
Here a rational affine plane is one given by a linear equation with
rational coefficients and nonzero normal. Choose two linearly
independent rational vectors $e_1,e_2$ parallel to $H$. The map
\[
\phi(u,v)=a+u e_1+v e_2
\]
identifies $\mathbb R^2$ with $H$ and sends the origin to $a$.
Since $\phi$ preserves midpoints, it sends antipodal
points on a circle centered at the origin to points with midpoint $a$.

Set $N=2K+2$. Choose $N$ distinct rational points on the unit
circle, all in the open first quadrant, and include
the antipode of each. This gives $2N=4K+4$ points
in $N$ antipodal pairs. For an explicit choice, take
\[
t_j=\frac{j}{N+1},\qquad
b_j=\left(\frac{1-t_j^2}{1+t_j^2},
          \frac{2t_j}{1+t_j^2}\right),
\qquad 1\le j\le N.
\]
Since $0<t_j<1$, the points $b_j$ lie in the open first quadrant
and their antipodes $-b_j$ lie in the open third quadrant.

Scale all these points by the same positive rational number
$\lambda$, chosen below so that every guard is within distance
$\delta$ of $a$, and apply $\phi$. The guard set is
\[
S_a=\{\,\phi(\lambda b_j),\phi(-\lambda b_j)
          \mid 1\le j\le N\,\}.
\]
The scaled points $\pm\lambda b_j$ lie on the circle of radius
$\lambda$ centered at the origin. The affine bijection $\phi$ maps
this circle to an ellipse in $H$ centered at $\phi(0,0)=a$,
so all guards lie on this ellipse. Every line in $H$ contains at
most two guards, since its inverse image under $\phi$ is a line
and a line meets a circle in at most two points.
The guards $\phi(\lambda b_j)$ and $\phi(-\lambda b_j)$
are antipodal on the ellipse because their midpoint is $a$.

We next count how many guards must belong to $P$. \patchrevision{%
Let $P'$ be any other patch in the cover. If $P'$ has affine
dimension at most one, it is contained in a line. A line in $H$
contains at most two guards, and a line outside $H$ meets $H$
in at most one point. If $P'$ has affine dimension two, its
affine hull is its unique carrier plane $H'$. By hypothesis,
$P$ is the only patch with carrier plane $H$, so $H'\ne H$.
The intersection $H'\cap H$ is either empty or a line.
In either case $P'$ covers at most two guards.} There are at most $K-1$ patches
other than $P$, so at most $2(K-1)$ guards can be covered by
those patches. Since every guard must be covered, $P$ contains
at least
\[
(4K+4)-2(K-1)=2K+6
\]
guards.

To see why this forces $a$ into the interior of $P$ in $H$,
consider any line $L$ in $H$ through $a$. For every
antipodal pair whose guards lie off $L$, one
guard lies on each side of $L$, because their midpoint is $a$.
At most one antipodal pair can lie on $L$,
since $L$ contains at most two guards. Hence either closed
halfplane bounded by $L$ contains at most one guard from each
of the $N$ pairs, with at most one additional guard from a pair
on $L$. This gives an upper bound of
\[
N+1=2K+3
\]
guards in any such closed halfplane.

Now let $C$ be the convex hull of the guards contained in $P$.
If $a$ were outside $C$, a line through $a$ would place $C$
strictly on one side. If $a$ were on the boundary of $C$ in $H$,
a supporting line through $a$ would again put $C$ in a closed
halfplane. Both possibilities contradict the count above, since
$C$ contains at least $2K+6$ guards. Thus $C$ contains a
neighborhood of $a$ in $H$. Convexity gives $C\subseteq P$,
so $P$ contains the same neighborhood.

Finally, we verify the coordinate bound. Write $\lVert v\rVert_1$
for the sum of the absolute values of the coordinates of $v$.
A rational basis $e_1,e_2$ of the direction space of $H$ can
be obtained by solving the linear equation for that space.
With this basis, choose
\[
\lambda=\frac{\delta}
 {1+\lVert e_1\rVert_1+\lVert e_2\rVert_1}.
\]
Both coordinates of every $b_j$ have absolute value at most one.
Its guard is therefore at Euclidean distance at most
$\lambda(\lVert e_1\rVert_1+\lVert e_2\rVert_1)<\delta$ from $a$,
and the same bound holds for the antipodal guard. The coordinates of $b_j$ have
$O(\log(K+1))$ bits. The basis computation, the choice of
$\lambda$ and the map $\phi$ use rational arithmetic on numbers
of polynomial encoding length. This gives the claimed bound.
\end{proof}

\paragraph{Forcing a patch on the prescribed plane.}

The same guards also force a cover to use a two-dimensional
patch on $H$. Indeed, suppose that no two-dimensional patch
in the cover lies in $H$. A patch on a different carrier plane
covers at most two guards by the line-intersection argument in
Lemma~\ref{patch-lem:guard}. A patch of dimension at most one
also covers at most two guards, since it is contained in a line.
Thus $K$ patches could cover at most $2K$ of the $4K+4$ guards,
a contradiction.

Consequently, placing guards on each prescribed plane forces
at least one two-dimensional patch on each such plane.
When the number of distinct prescribed planes equals the patch
budget $K$, these patches already use the entire budget.
There is then exactly one patch on each prescribed plane, and
Lemma~\ref{patch-lem:guard} applies to every guarded anchor
on that plane.

\paragraph{Preserving disjointness when guards are added.}

In the argument that follows, distance means Euclidean distance.
We first construct the canonical hulls using their anchor
centers and verify that the hulls required to be disjoint
have positive separation. We then choose the guard radius.
Let $\eta>0$ be a lower bound on the distance between every
pair of canonical hulls required to be disjoint, over all
canonical realizations under consideration. Choose a rational
$\delta$ with $0<\delta<\eta/3$. For each anchor $a$ of a
canonical hull $P$, construct its guards within distance
$\delta$ of $a$ and add them to the points defining $P$.
Write $P^+$ for the resulting convex hull.

Every point $x\in P^+$ is a convex combination of old defining
points and new guards. In this combination, replace each guard
by its own anchor center and keep the coefficients unchanged.
The resulting point $x_0$ lies in $P$, since all the anchor
centers belong to $P$. Each replacement moves its point by
less than $\delta$ and the coefficients sum to one. Hence
$\lVert x-x_0\rVert\le\delta$.

Now consider two original hulls $P$ and $R$ whose distance
is at least $\eta$. For any $x\in P^+$ and $y\in R^+$, choose
$x_0\in P$ and $y_0\in R$ as above. The triangle inequality
gives
\[
\lVert x-y\rVert
\ge \lVert x_0-y_0\rVert
     -\lVert x-x_0\rVert-\lVert y-y_0\rVert
\ge \eta-2\delta>0.
\]
Thus the enlarged hulls remain disjoint. The same choice of
$\delta$ works for all the required pairs.

\paragraph{Actual input points and relays.}

A selector whose ordinary tokens belong to the input is called a
\emph{principal selector}. Both principal selectors and relays include the control points
\[
c_i,d_i \quad (0\le i<m),
\qquad
r_i,v_i \quad (0\le i\le m)
\]
as input points. The guards are also input points and must be
covered. Whenever a control is also a fixed anchor, its center
is already present as a control. For every other fixed anchor,
we add its guards to the input and enforce containment of its
center by Lemma~\ref{patch-lem:guard}. In particular,
$w_{-1},w_m,c_m$ and $d_{-1}$ serve only as anchor centers.

The ordinary tokens of a principal selector are also called its
\emph{candidates}. In the canonical
realization of state $p$, its eight patches cover every
ordinary token except $w_p$. Since $w_p$ is an input point,
the full construction must cover it with another patch.

A relay omits all $m$ ordinary tokens from the input.
Its state is still determined by the assignments of the
$c$, $d$, $r$ and $v$ controls. In particular, the proof that
their four split indices coincide uses only the anchors,
the controls and pairwise disjointness. When describing a
canonical relay in state $p$, we may still use the positions
$w_i$ with $i<p$ to define the hull of $A$ and those with
$i>p$ to define the hull of $B$. These positions specify
the shapes of the hulls. Since the ordinary tokens are absent
from the relay input, they impose no coverage requirement.

\subsection{\texorpdfstring{\patchrevision{Enforcing the allowed pairs in a cell}}{Enforcing the allowed pairs in a cell}}
\label{patch-sec:cell-relation}

\patchrevision{%
Fix a cell $(i,j)$. Its three principal selectors leave one
candidate each for the relation patch. The lists encode a
first coordinate $a$, a second coordinate $b$ and a pair
code $c$. We choose their heights so that a patch can cover
these three points and $O$ precisely when the code represents
$(a,b)$ and that pair belongs to $S_{ij}$.
\par}

We encode $(a,b)$ by the integer $a+nb$. Every integer $c$ with
$0\le c<n^2$ encodes a unique pair. Dividing $c$ by $n$ gives
the first coordinate $a_c$ as the remainder and the second coordinate
$b_c$ as the quotient. Thus $c=a_c+nb_c$ with $0\le a_c,b_c<n$.
For this cell, define
\[
\eta_c=
\begin{cases}
0 & \text{if }(a_c,b_c)\in S_{ij},\\
1/10 & \text{if }(a_c,b_c)\notin S_{ij}.
\end{cases}
\]
In global coordinates $(X,Y,Z)$, place the fixed point and the
three lists of ordinary tokens at
\[
O=(0,0,0),\qquad X_a=(1,0,a),\qquad
Y_b=(0,1,nb),\qquad W_c=(1,1,c+\eta_c).
\]
Here $Z$ is the height. All tokens in a given list lie on one
vertical line. The projection $(X,Y,Z)\mapsto(X,Y)$ sends $O$ and
the three token lists to the four corners of the same unit square
for every $n$. The offset $\eta_c$ raises just the tokens whose
codes represent forbidden pairs.

\begin{lemma}\label{patch-lem:cell-coplanarity}
For $0\le a,b<n$ and $0\le c<n^2$, the points $O,X_a,Y_b,W_c$
lie in a common plane if and only if $c=a+nb$ and $(a,b)\in S_{ij}$.
In that case their convex hull is a parallelogram with vertices
$O,X_a,W_c,Y_b$ in cyclic order.

\end{lemma}

\begin{proof}
The three points $O,X_a,Y_b$ are noncollinear and determine a unique plane $Z=aX+nbY$.
$W_c$ lies in the plane exactly
when
\[
c+\eta_c=a+nb.
\]
The right-hand side is an integer. Since $c$ is also an integer,
equality forces $\eta_c=0$ and $c=a+nb$. Since $c=a+nb$ and $0\le a<n$, division of $c$ by $n$
gives remainder $a$ and quotient $b$. Recall that $(a_c,b_c)$ denotes the pair encoded by
$c$, so $c=a_c+nb_c$ with $0\le a_c<n$. Comparing this with
$c=a+nb$, where $0\le a<n$, gives $a_c=a$ and $b_c=b$. So $\eta_c=0$ means precisely
that $(a,b)\in S_{ij}$. Conversely, suppose that $c=a+nb$ and $(a,b)\in S_{ij}$.
Then $c$ encodes the allowed pair $(a,b)$, so $\eta_c=0$.
Thus $W_c=(1,1,a+nb)$ satisfies the plane equation
$Z=aX+nbY$. Hence $O,X_a,Y_b$ and $W_c$ are coplanar.

In this case $W_c-X_a=Y_b-O$ and $W_c-Y_b=X_a-O$. Thus both
pairs of opposite sides of $O,X_a,W_c,Y_b$ are parallel and
equal in length. Its convex hull is the claimed parallelogram.
\end{proof}

\paragraph{Placing the three selectors.}
Recall that an ordinary token of a selector has local coordinates
$w_k=(s_k,0,0)$ with $k\le s_k\le k+1/10$. We place each selector
so that its local $x$-axis runs along the vertical line of its token
list. For the $X$-selector, take $m=n$ and $s_k=k$ and use the
local $x$-coordinate as the height. This puts token $k$ at $X_k$.
For the $Y$-selector, again take $m=n$ and $s_k=k$, but multiply
the local $x$-coordinate by $n$. This puts token $k$ at $Y_k$.
For the $W$-selector, take $m=n^2$ and $s_k=k+\eta_k$ and use the
local $x$-coordinate as the height. The choices of $\eta_k$ satisfy
the required bounds on $s_k$. In particular, the scale factors
for the three lists are $1,n,1$. In the $W$-list the actual height
difference between consecutive tokens is $1+\eta_{k+1}-\eta_k$.

Later we compare first-coordinate choices between cells by connecting
selectors along an $X$-wire and second-coordinate choices along a
$Y$-wire. Here a wire is a chain of selector comparisons. Every
selector on an $X$-wire uses axial scale $1$ and every selector on a
$Y$-wire uses axial scale $n$. Thus both selectors in each comparison
use the same scale. The projected positions of the token lists are
independent of $n$, so the same layout in the $XY$-plane can be used
as the number of values changes.

\paragraph{Moving the cell and choosing its heights.}
When placing the cells, we may apply an invertible affine map to the
$(X,Y)$-coordinates. This moves the unit square to a parallelogram
and preserves coplanarity. We may also adjust the heights. To see
which adjustments preserve Lemma~\ref{patch-lem:cell-coplanarity},
choose rational numbers $h_O,h_X,h_Y$ and, in the original square
coordinates, add
\[
f(X,Y)=h_O+(h_X-h_O)X+(h_Y-h_O)Y
\]
to the height of every point. The values of $f$ at $(0,0),(1,0)$
and $(0,1)$ are $h_O,h_X$ and $h_Y$, respectively. Its value at
the fourth corner is therefore $f(1,1)=h_X+h_Y-h_O$. The new
heights are
\[
\begin{aligned}
Z(O)&=h_O,         & Z(X_a)&=h_X+a,\\
Z(Y_b)&=h_Y+nb,    & Z(W_c)&=h_X+h_Y-h_O+c+\eta_c.
\end{aligned}
\]
The map $(X,Y,Z)\mapsto(X,Y,Z+f(X,Y))$ is invertible and affine,
so the coplanarity test and the parallelogram conclusion still hold. For an allowed pair,
we call this convex hull the \emph{cell-relation parallelogram}.
The three independently chosen heights give us freedom to separate
wires and to avoid unintended coplanarities in the later construction.

\subsection{\texorpdfstring{\patchrevision{Comparing two selector states}}{Comparing two selector states}}\label{patch-sec:quant}

We now connect two selectors to enforce one of the inequalities between
neighboring cells. Let $r$ be the state of the first selector and $s$
the state of the second. We place the incoming port line of the second
selector on the outgoing port line of the first. \patchrevision{%
For the placement specified below, the two canonical port traces
on this line are disjoint exactly when $r\le s$. For arbitrary
patches satisfying the anchor and control ownership requirements,
disjointness of the two port patches implies $r\le s$.} To use this
comparison along a wire, we also need some freedom to move the second
selector. Lemma~\ref{patch-lem:uniform} quantifies this freedom for canonical
patches. Corollary~\ref{patch-cor:comparison-necessity} then gives
the implication needed for arbitrary disjoint realizations.

We work in the local coordinates of the first selector. Write a point
as $(x,v)$, where $x$ is its coordinate along the selector axis and
$v=(y,z)^\top$ is its projection onto the plane perpendicular to that
axis. Recall that the outgoing and incoming port lines project to
\[
P=(9/2,5/2)^\top \qquad\text{and}\qquad Q=(5/2,9/2)^\top,
\]
respectively. Write $\Delta=P-Q=(2,-2)^\top$. A subscript $1$ or $2$
on a patch indicates the selector to which it belongs.

\begin{lemma}\label{patch-lem:uniform}

Take two canonical selectors with the same integer token positions
$s_i=i$ for $0\le i<m$ and the same port-anchor distance $M\ge10(m+1)$.
Keep the first selector fixed and place the second by the map
\[
F_B(x,v)=(x-M,\ P+B(v-Q)),
\]
where $I$ denotes the $2\times2$ identity matrix, $B$ is a rational
$2\times2$ matrix and every entry of $B+I$
has absolute value at most $1/40$. If the two states are $r$ and $s$,
respectively, then $T_1$ and $\bar T_2$ are disjoint exactly when
$r\le s$. Every other pair consisting of one patch from each selector
is disjoint for all $r,s$.

\end{lemma}

\begin{proof}
We first determine which pairs can meet after projection. For $B=-I$, a point of the second selector with projection $v$
has projection $P-(v-Q)=P+Q-v=(7,7)^\top-v$ after placement.
For example, it sends the second incoming port position $Q$ to $P$
and the second outgoing port position $P$ to $Q$. Thus the projections
of $T_1$ and $\bar T_2$ meet at $P$ and those of $\bar T_1$ and $T_2$
meet at $Q$.

Table~\ref{tab:comparator-separation} gives the distance check for all
eight choices of a patch from the first selector. For each row we use
its projected segment from Table~\ref{tab:selector-projections} and
compare it with the eight segments of the second selector after
applying $v\mapsto P+Q-v$ to their endpoints.

\begin{table}[htbp]
\centering\small
\caption[Distances between projected patches]{Distances
between projected patches for $B=-I$. The last column gives the minimum
squared distance to a disjoint projected segment of the second selector.}
\label{tab:comparator-separation}
\begin{tabular}{ccc}
\toprule
First patch & Intersecting projections
& Minimum squared distance\\
\midrule
$A_1$       & none       & $1$\\
$B_1$       & none       & $1$\\
$\bar A_1$ & none       & $361/90$\\
$\bar B_1$ & none       & $361/90$\\
$T_1$       & $\bar T_2$ & $1$\\
$\bar T_1$ & $T_2$       & $1$\\
$U_1$       & none       & $32/5$\\
$\bar U_1$ & none       & $32/5$\\
\bottomrule
\end{tabular}
\end{table}

For clarity, the entries can be computed as follows. For projected
segments $[a,b]$ and $[c,d]$, first test whether
$a+t(b-a)=c+u(d-c)$ has a solution with $0\le t,u\le1$.
For a disjoint pair, the squared distance is the least of the four
squared distances from an endpoint of one segment to the other segment.
For example, the point of $[a,b]$ closest to $c$ is $a+t(b-a)$ with
\[
t=\max\!\left\{0,\min\!\left\{1,
\frac{(c-a)\cdot(b-a)}{\|b-a\|_2^2}\right\}\right\}.
\]
In the first row, the projected segment of $A_1$ runs from $(0,0)$
to $(6,0)$. The reflected segment of $\bar T_2$ runs from
$(5/2,17/2)$ to $(5,1)$. Its endpoint $(5,1)$ is at distance $1$
from $(5,0)$ on the first segment, giving the minimum in that row.

Now put $E=B+I$ and $\eta=1/40$. Changing $B$ from $-I$ to $-I+E$
moves the image of $v$ by $E(v-Q)$. The endpoints in
Table~\ref{tab:selector-projections} satisfy
$\|v-Q\|_1=|y-5/2|+|z-9/2|\le8$. Convexity gives the same bound
along each segment. Each coordinate of $E(v-Q)$ therefore has
absolute value at most $8\eta$, so its Euclidean length is at most
$8\sqrt{2}\eta<1$. Only the second selector moves. It follows from
Table~\ref{tab:comparator-separation} that the $62$ pairs whose
projections were at distance at least $1$ still have disjoint
projections. It remains to check the two pairs identified above.

\paragraph{The pair $T_1,\bar T_2$.}

For every allowed $B$, the second incoming port position $Q$ maps
to $P$. The two projected segments therefore meet at $P$. To see that
this is their only intersection, take direction vectors
$d_T=(3,-1)^\top$ and $d_{\bar T}=(-1,3)^\top$ for the two local
segments. After placement their directions are $d_T$ and $Bd_{\bar T}$.
At $B=-I$ their determinant is $-8$. Each coordinate of $Ed_{\bar T}$
has absolute value at most $4\eta$, so the change in determinant has
absolute value at most $(3+1)4\eta=16\eta<8$. The directions are
therefore nonparallel. Any common point of the two patches must lie
on the line projecting to $P$.

By the port trace formulas of Lemma~\ref{patch-lem:unequal} with
$M_+=M_-=M$, the intervals of $x$-coordinates on this line are
\[
 I_r=\left[\frac1{40}-\frac{4M}{5},\frac{r-M}{2}\right]
 \quad\text{and}\quad
 J_s=\left[\frac{s+1-M}{2},-\frac M5-\frac18\right].
\]
Here the second interval includes the translation $x\mapsto x-M$.
The right endpoint of $J_s$ exceeds the left endpoint of $I_r$ by
$3M/5-3/20>0$. Hence the intervals are disjoint exactly when the
right endpoint of $I_r$ is strictly smaller than the left endpoint
of $J_s$. This is equivalent to
\[
\frac{r-M}{2}<\frac{s+1-M}{2}
\quad\Longleftrightarrow\quad r<s+1
\quad\Longleftrightarrow\quad r\le s,
\]
where the last equivalence uses that $r$ and $s$ are integers.
In particular, when $r=s+1$ the patches share an endpoint.

\paragraph{The pair $\bar T_1,T_2$.}

We show that at their projected crossing the two patches have axial
coordinates of different signs. Put $R_0=(3,3)^\top$, the projection
of the controls $r_i$. Parametrize the first projected line by
$R_0+u d_{\bar T}$ and the second, before placement, by $R_0+v d_T$.
Here $u,v$ are scalar line parameters. The value $0$ corresponds to
the control line in each copy and the value $1$ corresponds to the
respective port anchor. At a crossing,
\[
 R_0+u d_{\bar T}=P+B(R_0+v d_T-Q).
\]
For $B=-I$, the solution is $u=v=1/2$. We bound the change in this
solution. Write $z=(u,v)^\top$ and $z_0=(1/2,1/2)^\top$. The
coefficient matrix is $A=(d_{\bar T},-Bd_T)$. At $B=-I$ it is
\[
 A_0=\begin{pmatrix}-1&3\\3&-1\end{pmatrix},
 \qquad A_0^{-1}=\frac18\begin{pmatrix}1&3\\3&1\end{pmatrix}.
\]
Use the maximum absolute coordinate as the vector norm
$\|\cdot\|_\infty$ and the maximum absolute row sum as the matrix
norm. Then $\|A_0^{-1}\|_\infty=1/2$. Only the second column of $A$
changes, by $-Ed_T$, so $\|A-A_0\|_\infty\le4\eta$.
To check that $A$ is invertible, suppose $Ah=0$. Then
$\|h\|_\infty\le(1/2)(4\eta)\|h\|_\infty$, which forces $h=0$.

Since $R_0+\tfrac12d_T=P$, substituting the old solution into the
new crossing equation gives
$A(z-z_0)=E(P-Q)=E\Delta$. Each coordinate of $E\Delta$ has
absolute value at most $4\eta$. Multiplying by $A_0^{-1}$ after
moving $(A-A_0)(z-z_0)$ to the right gives
\[
\|z-z_0\|_\infty
\le \tfrac12\bigl(4\eta+4\eta\|z-z_0\|_\infty\bigr),
\qquad
\|z-z_0\|_\infty\le\frac{2\eta}{1-2\eta}=\frac1{19}.
\]
Thus $17/38\le u,v\le21/38$. In particular, the crossing lies
strictly between the control position and the port anchor on each
projected segment.

In the canonical hull $\bar T_1$, only $Q_{\bar T}$ has positive
$u$-coordinate. Its value is $1$, the controls have value $0$ and
$C_{\bar T}$ has value $-3/2$. Hence any convex combination at the
crossing must give $Q_{\bar T}$ weight at least $u\ge17/38$.
That anchor has axial coordinate $M$ and all other vertices have
axial coordinate at least $-5/8$. Every point of $\bar T_1$ over the
crossing therefore has axial coordinate at least $(17/38)M-5/8>0$.
In the second copy every vertex of $T_2$ has axial coordinate at most
$\max\{m-1,1/8\}$ before placement. After subtracting $M$, the whole
patch has negative axial coordinate. Thus $\bar T_1$ and $T_2$ are
disjoint. This completes the check of all $64$ pairs.
\end{proof}

\begin{corollary}\label{patch-cor:comparison-necessity}

Place two selectors as in Lemma~\ref{patch-lem:uniform} and impose
the anchor and control ownership requirements of
Lemma~\ref{patch-lem:selector} on each copy. In every pairwise-disjoint
realization their states $r,s$ satisfy $r\le s$. Conversely, for every
$r\le s$ the two canonical selectors give a pairwise-disjoint realization.

\end{corollary}
\begin{proof}
In state $r$, convexity forces $T_1$ to contain the hull of its fixed
anchors and assigned $r$-controls. These are precisely the points
defining its canonical hull. The same argument applies to $\bar T_2$
in state $s$. Thus their traces on the common port line contain
$I_r$ and $J_s$, respectively, as computed in
Lemma~\ref{patch-lem:uniform}. If $r>s$, those intervals share a
point, so the two patches share that point in every realization.
Pairwise disjointness therefore implies $r\le s$. Conversely, suppose
$r\le s$. Lemma~\ref{patch-lem:selector} gives disjoint canonical
patches within each copy and Lemma~\ref{patch-lem:uniform} gives
disjointness for every pair from different copies.
\end{proof}

We next use two successive comparisons to move a wire in the
projection plane.
We describe the placement of a selector in the transverse plane
by a point $C\in\mathbb R^2$ and an invertible $2\times2$ matrix $G$.
The selector's axis projects to $C$. The columns of $G$ give the
projected displacements corresponding to one unit in the local
$y$- and $z$-directions, respectively. Thus a point with local
coordinates $(x,y,z)$ projects to $C+Gv$, where $v=(y,z)^\top$.
We denote this transverse placement by $(C,G)$.
We want to
move the origin by a prescribed vector $d$ and recover the same
matrix $G$ at the end of the two comparisons.

\begin{lemma}\label{patch-lem:translation}

Let $(C,G)$ be a transverse placement and let $d\in\mathbb R^2$.
Suppose that
\[
B=-I+\frac{(G^{-1}d)\Delta^\top}{8}
\]
is invertible and that both $B$ and $B^{-1}$ satisfy the matrix
hypotheses of Lemma~\ref{patch-lem:uniform}.
Then two successive comparisons with matrices $B$ and $B^{-1}$,
in that order, take $(C,G)$ to $(C+d,G)$.
For prescribed initial and final states $r$ and $s$, an intermediate
state satisfying both comparisons exists if and only if $r\le s$.

\end{lemma}
\begin{proof}
Let $v=(y,z)^\top$ be the local transverse coordinates of a point
in the second selector. The first comparison places this point at
$P+B(v-Q)$ in the transverse coordinates of the first selector.
Since the first selector has placement $(C,G)$, the point projects
to
\[
C+G\bigl(P+B(v-Q)\bigr)
=\bigl(C+G(P-BQ)\bigr)+(GB)v.
\]
Thus the second selector has placement $(C_1,G_1)$, where
\[
C_1=C+G(P-BQ),\qquad G_1=GB.
\]

Applying the same formula with starting placement $(C_1,G_1)$
and comparison matrix $B^{-1}$ gives the placement $(C_2,G_2)$
of the third selector. In particular,
\[
C_2=C_1+G_1(P-B^{-1}Q),\qquad G_2=G_1B^{-1}=G.
\]
It remains to compute the displacement $C_2-C$. Substituting
the expressions for $C_1$ and $G_1$ gives
\begin{align*}
C_2-C
&=G(P-BQ)+GB(P-B^{-1}Q)\\
&=G(P-BQ+BP-Q)\\
&=G(I+B)(P-Q).
\end{align*}
Write $E=I+B=(G^{-1}d)\Delta^\top/8$. Since
$P-Q=\Delta=(2,-2)^\top$, we have $\Delta^\top\Delta=8$.
Therefore
\[
C_2-C=GE\Delta
=G(G^{-1}d)\frac{\Delta^\top\Delta}{8}=d.
\]
Hence the third selector has transverse placement $(C+d,G)$.

Let $r,t,s$ be the states of the first, second and third selectors,
respectively. By Lemma~\ref{patch-lem:uniform}, the first comparison
is satisfied exactly when $r\le t$ and the second exactly when
$t\le s$. Thus any intermediate state satisfying both comparisons
gives $r\le t\le s$ and hence $r\le s$. Conversely, if $r\le s$,
choosing $t=r$ satisfies both comparisons. Disjointness between
nonconsecutive selectors is verified in Section~\ref{patch-sec:assembly}.
\end{proof}

\subsection{\texorpdfstring{\patchrevision{Assembling the grid and wires}}{Assembling the grid and wires}}
\label{patch-sec:assembly}

\patchrevision{%
We assemble the grid using the two-comparison translation of
Lemma~\ref{patch-lem:translation}. In each source cell $(i,j)$,
the relation patch checks membership in $S_{ij}$. An $X$ wire
compares first coordinates from $(i,j)$ to $(i+1,j)$ for fixed
source column $j$. A $Y$ wire compares second coordinates from
$(i,j)$ to $(i,j+1)$ for fixed source row $i$.
\par}

If some $S_{ij}$ is empty, the reduction returns a fixed no-instance.
Otherwise, sort the distinct values occurring in either coordinate
of any allowed pair and replace each value by its rank, starting at
zero. This preserves all comparisons and gives a bijection between
the old and new allowed pairs in each cell. We use $n$ for the size
of the resulting value set. Since $n\le 2\sum_{i,j}|S_{ij}|$, even
a list of $n^2$ tokens has polynomial size in the explicit input.

In global coordinates $(X,Y,Z)$, the $Z$-axis is vertical and the
projection onto the $XY$-plane sends $(X,Y,Z)$ to $(X,Y)$. Cell
$(i,j)$ occupies the closed unit square with corners
\[
 C_O=(3i,3j),\quad C_X=(3i+1,3j),\quad
 C_Y=(3i,3j+1),\quad C_W=(3i+1,3j+1).
\]

Thus increasing the source row index $i$ moves a cell to the right
in the drawing and increasing the source column index $j$ moves it
up. An $X$ wire connects cells from left to right and a $Y$ wire
connects cells from bottom to top.
We place the fixed input point $O$ above $C_O$ and the three principal
selectors above $C_X,C_Y,C_W$. For a selector with local coordinates
$(x,v)$, where $v=(y,z)^\top$, the placement is
\[
 (x,v)\longmapsto (C+Gv,\ H+ux).
\]
Here $C$ is the projection of the selector's axis, which we call its
\emph{core}. The number $H$ is the height of its local origin, $u$ is
the scale along its axis and $G$ places its transverse coordinates
in the $XY$-plane. The $X$ and $Y$ selectors each have $n$ ordinary tokens, one for
each value $h\in\{0,\ldots,n-1\}$. In both selectors the token
for $h$ has local axial coordinate $s_h=h$. The axial scale is
$1$ for the $X$ selector and $n$ for the $Y$ selector.
The $W$ selector has axial scale $1$ and one ordinary token for
each of the $n^2$ codes $c\in\{0,\ldots,n^2-1\}$. The token for
$c$ has local axial coordinate $s_c=c+\eta_c$, where $\eta_c=0$
if the pair encoded by $c$ belongs to $S_{ij}$ and $\eta_c=1/10$
otherwise. For the transverse placements of the three selectors,
we choose the matrices
\[
 G_X=\frac1{10}\begin{pmatrix}1&-1\\-1&-1\end{pmatrix},\quad
 G_Y=\frac1{10}\begin{pmatrix}-1&-1\\1&-1\end{pmatrix},\quad
 G_W=\frac1{10}\begin{pmatrix}1&-1\\1&1\end{pmatrix}.
\]

\paragraph{Routes and their length.}

\begin{figure}[ht]
\centering
\begin{adjustbox}{max width=\linewidth}\begin{tikzpicture}[scale=1.05,>=Latex,font=\small]
\foreach \i in {0,3}{\foreach \j in {0,3}{
 \draw (\i,\j) rectangle ++(1,1);
 \fill (\i,\j) circle(1.5pt) node[below left] {$O$};
 \fill (\i+1,\j) circle(1.5pt) node[below right] {$X$};
 \fill (\i,\j+1) circle(1.5pt) node[above left] {$Y$};
 \fill (\i+1,\j+1) circle(1.5pt) node[above right] {$W$};
}}
\foreach \j in {0,3}{\draw[heavyblue,thick,->] (1,\j)--(1,\j-.25)--(4,\j-.25)--(4,\j);}
\foreach \i in {0,3}{\draw[resred,thick,->] (\i,1)--(\i-.25,1)--(\i-.25,4)--(\i,4);}
\node[align=left,anchor=west] at (5,3.6) {Transverse projection};
\node[heavyblue,align=left,anchor=west] at (5,2.9) {$X$ chains: high axial band};
\node[resred,align=left,anchor=west] at (5,2.3) {$Y$ chains: low axial band};
\node[align=left,anchor=west,text width=4cm] at (5,1.1) {Projected wire crossings are separated in the axial coordinate.};
\end{tikzpicture}\end{adjustbox}
\caption{Four cells of the base assembly. Squares show the projected relation patches. The horizontal routes connect cells of a fixed source column and the vertical routes connect cells of a fixed source row. The paths pass through the even selector cores. Each displacement is implemented by two comparison links. The selector hulls and the odd cores are omitted.}
\label{fig:patch-grid-layout}
\end{figure}
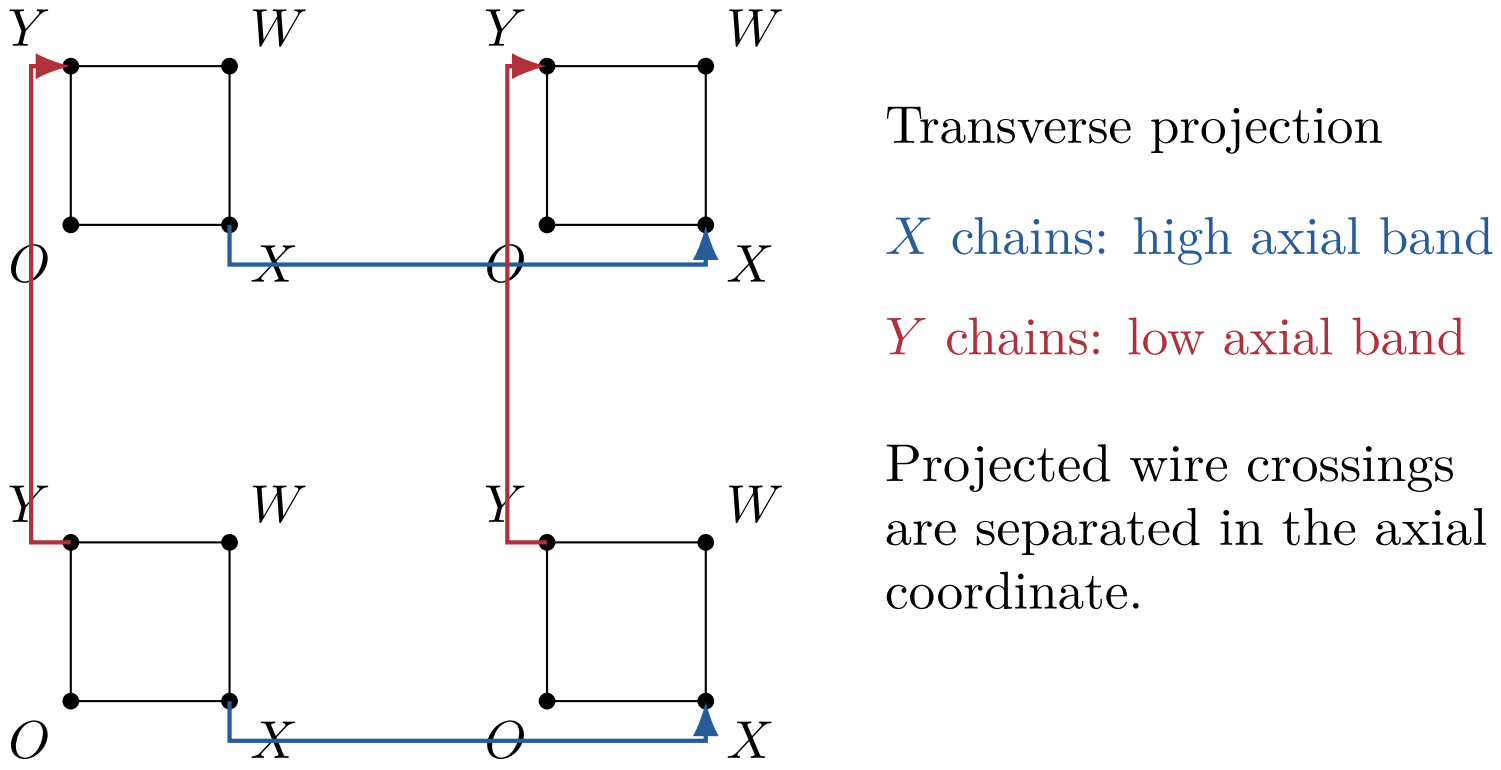

Figure~\ref{fig:patch-grid-layout} shows how to join neighboring
principal selectors. From the $X$ corner of cell $(i,j)$ to the $X$
corner of cell $(i+1,j)$, go down $1/4$, right $3$ and up $1/4$ in
the $XY$-plane. For the $Y$ corners of cells $(i,j)$ and $(i,j+1)$,
go left $1/4$, up $3$ and right $1/4$. Divide each path into
$25+300+25=350$ displacements of length $1/100$. For each displacement
$d$, Lemma~\ref{patch-lem:translation} places three successive
selectors. The first and third have cores at the endpoints of $d$
and the middle selector supplies the two comparisons between them.
The third selector of one displacement is the first of the next.
Thus a path between neighboring principal selectors has
\[
 L=700\text{ comparison links and }699\text{ new relay selectors}.
\]

Number the selectors on an entire wire starting at $0$. The even
indices mark the subdivision points of the path. Between successive
even indices there is one odd-indexed selector. The principal
selectors occur at multiples of $L$. Every relay has the same number of states and the same axial scale
as the principal selectors on its wire. Its input consists of the controls
and, once guards are added, the guard points. The ordinary token
positions can still be used as vertices of its canonical hulls
although the relay has no input points to cover at those positions.

We verify the matrix hypotheses for the two comparisons implementing
$d$. Write $G=G_X$ on an $X$ wire and $G=G_Y$ on a $Y$ wire. By
Lemma~\ref{patch-lem:translation},
\[
 E=\frac{(G^{-1}d)\Delta^\top}{8},\qquad B=-I+E,
 \qquad \Delta=(2,-2)^\top.
\]
Every entry of $G^{-1}$ has absolute value $5$. Since $d$ has a
single nonzero coordinate of absolute value $1/100$, both entries
of $G^{-1}d$ have absolute value $1/20$. Thus every entry of $E$
has absolute value $1/80$. Writing $\operatorname{tr}E$ for the sum
of its two diagonal entries, we obtain $|\operatorname{tr}E|\le1/40$.
The displayed formula for $E$ gives $E^2=(\operatorname{tr}E)E$.
Multiplying out $(I-E)(I+E/(1-\operatorname{tr}E))$ therefore gives
$I$. In particular, $B$ is invertible and
\[
 B^{-1}+I=-\frac{E}{1-\operatorname{tr}E}.
\]

Each entry on the right has absolute value at most
$(1/80)/(1-1/40)=1/78$. Thus both $B$ and $B^{-1}$ meet the
$1/40$ bound in Lemma~\ref{patch-lem:uniform}. After the two
comparisons the placement is exactly $(C+d,G)$. In particular,
each successive displacement starts with the same matrix $G$ and
its prescribed rational core.

\paragraph{Axial placement.}
Set $R=100(n^2+1)$. 
For a selector of scale $u$ take $M=R/u$. Its two port anchors
then have global heights $H-R$ and $H+R$. For the three choices
$(m,u)=(n,1),(n,n),(n^2,1)$ we have $10u(m+1)\le R$, as required
by Lemma~\ref{patch-lem:unequal}. At index $t$ on a wire, where
$0\le t\le(\kappa-1)L$, set
\[
 H_X(t)=10\kappa LR-tR,\qquad H_Y(t)=-10\kappa LR-tR.
\]

Each comparison lowers the origin by $R$, which is precisely the
shift by $M$ in local axial coordinates. The principal $X$ selector
of cell $(i,j)$ is at index $iL$ on the $X$ wire for column $j$.
Its principal $Y$ selector is at index $jL$ on the $Y$ wire for row $i$. Hence
\[
 H_X(i,j)=10\kappa LR-iLR,\qquad
 H_Y(i,j)=-10\kappa LR-jLR.
\]

In this cell set $H_O=0$ and $H_W=H_X+H_Y=-(i+j)LR$.
The heights at the four corners are then $0$, $H_X+a$, $H_Y+nb$
and $H_W+c+\eta_c$. The height at $W$ equals the sum of the heights
at $X$ and $Y$ exactly when $c+\eta_c=a+nb$. Thus
Lemma~\ref{patch-lem:cell-coplanarity} gives the same parallelogram
for each allowed choice, translated in projection and with the
prescribed base heights.

For later use, every canonical patch of a selector with origin
height $H$ lies in the closed height interval $[H-R,H+R]$.
The only defining vertices at the two extremes are $Q_T$ at $H-R$
and $Q_{\bar T}$ at $H+R$. A convex combination attaining either
extreme can use only vertices at that height. Hence the corresponding
port anchor is the only possible point of the selector at that height.

\begin{lemma}\label{patch-lem:separation}

Every solution of the \textup{\textsc{Grid Tiling with Inequality}} instance extends to a choice of relay
states for which all canonical selector patches and the $\kappa^2$
cell-relation parallelograms are pairwise disjoint before guards are
added. For any two distinct selectors with no comparison link between
them, their canonical patches are disjoint for every choice of their
states. For a link directed from a selector in state $r$ to one in
state $s$, their canonical patches are pairwise disjoint if and only
if $r\le s$.

\end{lemma}
\begin{proof}
Fix a \textsc{Grid Tiling with Inequality} solution. If cell $(i,j)$ chooses $(a,b)$, give its
$X,Y,W$ selectors states $a,b,a+nb$ and use the parallelogram through
$O$ and the three selected tokens. On the path between two neighboring
principal selectors with states $r$ and $s$, the source inequality
gives $r\le s$. Give every internal relay on this path state $r$.
Then all $L$ comparisons hold, including the last one from $r$ to $s$.
Within each selector the canonical patches are disjoint by
Lemma~\ref{patch-lem:selector}, with the token-free relay case given
by Lemma~\ref{patch-lem:unequal}. For selectors joined by a link,
applying the inverse placement of the first selector puts the second
in the coordinates of Lemma~\ref{patch-lem:uniform}. That lemma gives
disjointness exactly for the stated order of their states.

\emph{Nonconsecutive selectors on the same wire.}

If their indices differ by at least three, their origin heights
differ by at least $3R$. Their closed height intervals are disjoint.
If their indices differ by two, the intervals meet at just one
height, namely $H-R=(H-2R)+R$ for the earlier origin height $H$.
The only possible contact is therefore between $Q_T$ of the earlier
selector and $Q_{\bar T}$ of the later one. We show that these two
anchors have different projections.

Write $v_+=(6,2)^\top$ and $v_-=(2,6)^\top$ for the local projections
of $Q_T$ and $Q_{\bar T}$. At even indices the two placements are
$(C,G)$ and $(C+d,G)$. Subtracting the later anchor projection from
the earlier gives $G(v_+-v_-)-d$. The vector $G(v_+-v_-)$ is
$(4/5,0)^\top$ on an $X$ wire and $(0,4/5)^\top$ on a $Y$ wire.
Since $\|d\|_\infty=1/100$, the difference has infinity norm at
least $79/100$. Here $\|\cdot\|_\infty$ is the largest absolute
coordinate.

For odd indices, let $C$ be the even core just before the earlier
selector and let $d,d'$ be the successive route displacements.
Let $\Phi_{C,d}(v)$ denote the global $XY$-coordinates of the
point with local transverse coordinates $v$ in the odd selector
for the displacement $d$ starting at core $C$. By the placement
formula for the first comparison,
\[
\Phi_{C,d}(v)
 = C+G\bigl(P+B(v-Q)\bigr)
 = C+G(P+Q-v)+d\,\frac{\Delta^\top(v-Q)}{8},
\]
where the second equality uses $B=-I+E$ and $GE=d\Delta^\top/8$.
For the later odd selector use the same formula with $C+d,d'$.
Recall that $Q=(5/2,9/2)^\top$. The scalar multiplying $d$ is
$3/2$ at $v_+$ and $-1/2$ at $v_-$. Thus
\[
 \Phi_{C,d}(v_+)-\Phi_{C+d,d'}(v_-)
 =-G(v_+-v_-)+\frac{d+d'}{2}.
\]
The last term has infinity norm at most $1/100$, so the two
projections are again at least $79/100$ apart in infinity norm.
This estimate also applies when the route turns or passes through
a principal selector, since $d$ and $d'$ may point in different
directions.

\emph{Selectors on different wires of the same type.}

We bound the global $Y$-coordinates of the patches on the $X$ wire for column $j$.
Table~\ref{tab:selector-projections} gives
$0\le v_1+v_2\le8$ and $\|v-Q\|_1\le8$ at every projected vertex,
where $\|w\|_1=|w_1|+|w_2|$. At an even selector the $Y$ displacement
from its core is $-(v_1+v_2)/10$, which lies in $[-4/5,0]$.
At an odd selector use $\Phi_{C,d}$, measured from the preceding
even core $C$. Since $P+Q=(7,7)^\top$, the $Y$-coordinate of
$G_X(P+Q-v)$ lies in $[-7/5,-3/5]$. The remaining term in
$\Phi_{C,d}$ has infinity norm at most
\[
 \frac{1}{100}\cdot\frac{2\|v-Q\|_1}{8}\le\frac1{50}.
\]
These vertex bounds hold throughout each convex patch. Every even
core on this wire has $Y$-coordinate between $3j-1/4$ and $3j$.
Consequently the whole wire lies in the horizontal strip
\[
 3j-167/100\le Y\le3j.
\]
The horizontal strips for distinct source columns are disjoint
since their upper boundaries are spaced by $3$. For a $Y$ wire the first row of $G_Y$
is the second row of $G_X$, so the same calculation gives the
vertical strip $3i-167/100\le X\le3i$ for the $Y$ wire of row $i$.
These strips are disjoint for distinct source rows.

\emph{Selectors of different types and distinct $W$ selectors.}

The lowest $X$ origin is $(9\kappa+1)LR$, the highest $Y$ origin
is $-10\kappa LR$ and the $W$ origins lie in
$[-2(\kappa-1)LR,0]$. The gaps between these three height ranges
exceed $2R$, so extending each range by $R$ at both ends still
separates the three types. For two distinct $W$ selectors we use
projection. By Table~\ref{tab:selector-projections},
$|v_1-v_2|\le6$ and $0\le v_1+v_2\le8$ on each patch. Applying
$G_W$ therefore puts its projection in the box
$[-3/5,3/5]\times[0,4/5]$ relative to its core. Two distinct $W$
cores differ by at least $3$ in at least one coordinate, so their
boxes are disjoint.

\emph{A cell-relation parallelogram and a selector.}

The parallelogram projects onto its closed unit square. Its plane
is the graph of an affine height function over that square. Thus
the vertical line through each corner meets the parallelogram in
exactly its vertex at that corner.

The horizontal strip for the $X$ wire of column $j$ misses every
cell $(i',j')$ with $j'\ne j$. If $j'<j$, the top edge of that cell
has $Y=3j'+1\le 3j-2$, below the strip. If $j'>j$, its bottom edge
has $Y=3j'\ge 3j+3$, above the strip. For $j'=j$, the strip meets
the cell only along its bottom edge $Y=3j$. Every
even relay core lies strictly below this edge. Every odd relay lies
below its preceding even core, since its relative $Y$-coordinate
is at most $-3/5+1/50<0$. Only principal $X$ selectors can
therefore reach the edge.

For a principal $X$ selector, reaching the edge requires
$v_1+v_2=0$. Among the endpoints in
Table~\ref{tab:selector-projections}, only $(0,0)$ has zero sum.
All other endpoints have positive sum, so the only projected
point with zero sum is $(0,0)$ in local coordinates. In global
coordinates this is the selector's own corner $C_X$. Above $C_X$
the parallelogram contains just the selected token $X_a$, which
the canonical selector in state $a$ leaves uncovered by
Lemma~\ref{patch-lem:selector}. The two are therefore disjoint.
Likewise, the vertical strip for the $Y$ wire of row $i$ misses
cells in every other source row. In row $i$ it meets each cell only
along the left edge $X=3i$. The same argument at $C_Y$ excludes
contact with the selected token $Y_b$.
For a $W$ selector, its projection box misses all other cells.
Its displacement above its own cell's top edge is $(v_1+v_2)/10$,
which vanishes only at its own corner $C_W$. There the parallelogram
contains just the selected token $W_{a+nb}$, again excluded by its
selector.

\emph{Two cell-relation parallelograms.}

Distinct cells have disjoint closed unit squares in projection.
Their parallelograms are therefore disjoint in space. This completes
the check of all pairs.
\end{proof}

\paragraph{Number of selectors and the budget.}

Each of the $\kappa^2$ cells has three principal selectors.
There are $\kappa(\kappa-1)$ adjacencies in each direction and
each adjacency introduces $L-1=699$ relays. Let $S$ be the total
number of selectors and $F$ the number of prescribed selector patches.
Each selector contributes eight patches. Allowing one further patch
for the relation in each cell gives the budget $K$. Thus
\begin{align*}
 S&=3\kappa^2+1398\kappa(\kappa-1)
   =1401\kappa^2-1398\kappa,\\
 F&=8S,\qquad
 K=F+\kappa^2=11209\kappa^2-11184\kappa.
\end{align*}

At this base placement different prescribed patches can still have
the same carrier plane. The perturbation in the following sections
separates these planes while preserving the selector count. We use
the budget to force the prescribed patches after that perturbation.

\subsection{\texorpdfstring{\patchrevision{Perturbations that preserve the comparisons}}{Perturbations that preserve the comparisons}}
\label{patch-sec:open}

\patchrevision{%
The base layout gives a disjoint canonical cover for every
tiling. We now describe a family of nearby placements in which
the cell coplanarity tests and wire comparisons are exact.
Section~\ref{patch-sec:generic} uses the free coordinates of this
family to avoid unintended point-plane incidences.
\par}

\paragraph{Positions in the projection plane.}

For each selector $\alpha$, its axis projects to a single point
$C_\alpha$ in the global $XY$-plane. We call this point the
transverse core of $\alpha$. Let $E_\alpha^+$ and
$E_\alpha^-$ be the projected positions of its outgoing and incoming
port lines, respectively. Thus the global outgoing port line is the
vertical line above $E_\alpha^+$.
For two consecutive selectors on a wire, write $\alpha\to\beta$
when $\alpha$ comes first. The inequality to be enforced is $r\le s$, where $r$ and $s$
are the states of $\alpha$ and $\beta$, respectively.
We choose a single
point in the $XY$-plane for the outgoing port of $\alpha$ and
the incoming port of $\beta$, so $E_\alpha^+=E_\beta^-$. The outgoing port line of $\alpha$ and the incoming port line of
$\beta$ are therefore the same vertical line. Subject to these
identifications, we choose all selector cores and port positions
independently.

Recall that in local transverse coordinates the two port lines
project to $P=(9/2,5/2)^\top$ and $Q=(5/2,9/2)^\top$.
Write $[P\ Q]$ for the matrix with columns $P$ and $Q$. Set
\[
 D=[P\ Q],\quad \det D=14,\qquad
 G_\alpha=[E_\alpha^+-C_\alpha\ \ E_\alpha^--C_\alpha]D^{-1}.
\]

Then $v\mapsto C_\alpha+G_\alpha v$ sends the local transverse origin $(0,0)^\top$ to
$C_\alpha$ and the two local port positions to their prescribed
global positions. In each cell the three principal selectors supply
$C_X,C_Y,C_W$. Define the fourth corner by $C_O=C_X+C_Y-C_W$.
Thus $C_W=C_X+C_Y-C_O$ throughout the family. At the base placement
the four corners form a unit square, so sufficiently small motions
preserve a nondegenerate parallelogram.

\paragraph{Heights and port anchors.}

In each cell choose the height $h_O$ of the fixed input point and
the origin heights $h_X,h_Y$ of the $X,Y$ selectors independently.
Give the $W$ selector origin height $h_W=h_X+h_Y-h_O$. Write
$H_\alpha$ for the origin height of selector $\alpha$. For a
principal selector this is its cell height $h_X,h_Y$ or $h_W$.
Each relay has an independently chosen origin height. For each selector $\alpha$, let $u_\alpha$ denote its axial scale
from Section~\ref{patch-sec:assembly}. Thus a unit step along its
local $x$-axis increases the global height by $u_\alpha$.
This scale is fixed throughout the perturbation. It is $1$ for
the $X$ and $W$ selectors and $n$ for the $Y$ selectors.
Each relay has the scale of its wire.

For each $\alpha$, also choose two coefficients
$\lambda_{\alpha,1},\lambda_{\alpha,2}$ independently. They define
the linear change in height
$\ell_\alpha(v)=\lambda_{\alpha,1}v_1+\lambda_{\alpha,2}v_2$
at local transverse position $v=(v_1,v_2)^\top$. With this shear,
the full placement is
\begin{equation}\label{patch-eq:selector-placement}
 (x,v)\longmapsto
 \bigl(C_\alpha+G_\alpha v,\ H_\alpha+u_\alpha x+\ell_\alpha(v)\bigr).
\end{equation}

The base values are the placements of Section~\ref{patch-sec:assembly}
with all shear coefficients zero. Every ordinary token has $v=0$. Using $C_O=C_X+C_Y-C_W$ and $h_W=h_X+h_Y-h_O$, we obtain
the following global coordinates for the four points of the cell:
\begin{equation}\label{patch-eq:cell-vertices}
\begin{aligned}
 O   &= (C_X+C_Y-C_W,\,h_O), &
 X_a &= (C_X,\,h_X+a),\\
 Y_b &= (C_Y,\,h_Y+nb), &
 W_c &= (C_W,\,h_X+h_Y-h_O+c+\eta_c).
\end{aligned}
\end{equation}
Since $C_W=C_X+C_Y-C_O$, the plane through $O,X_a,Y_b$ has
height $(h_X+a)+(h_Y+nb)-h_O=h_W+a+nb$ above $C_W$.
The point $W_c$ has height $h_W+c+\eta_c$ above the same corner.
Thus $O,X_a,Y_b,W_c$ are coplanar exactly when $c+\eta_c=a+nb$,
as in Lemma~\ref{patch-lem:cell-coplanarity}.

Using the notation of Lemma~\ref{patch-lem:unequal}, write
$A_\alpha^+=u_\alpha M_+$ and $A_\alpha^-=u_\alpha M_-$ for the
two port-anchor distances in global axial units before the shear.
The superscripts specify the outgoing and incoming ports. The
corresponding anchors have local axial coordinates
$-A_\alpha^+/u_\alpha$ and $A_\alpha^-/u_\alpha$, respectively.
For each link $\alpha\to\beta$ on a wire, we choose the outgoing
port-anchor distance of $\alpha$ and the incoming port-anchor
distance of $\beta$ by setting
\[
 A_\alpha^+=H_\alpha-H_\beta+2\ell_\alpha(P),\qquad
 A_\beta^-=H_\alpha-H_\beta-2\ell_\beta(Q).
\]

Each port belongs to at most one comparison. At a port belonging
to none, keep its distance equal to $R=100(n^2+1)$. At the base
placement, consecutive origin heights differ by $R$ and both shears
vanish, so every port distance equals $R$. For a selector of scale
$u$ with $m$ possible states, the base assembly gives
$R>10u(m+1)$. We shall preserve this strict inequality for each
port distance.

\paragraph{The comparison on the shared port line.}

Fix a link $\alpha\to\beta$ with common axial scale $u$. Let $r$ be
the state of $\alpha$, let $s$ be the state of $\beta$ and put
$h_*=(H_\alpha+H_\beta)/2$. The distance formulas give
\[
 H_\alpha+\ell_\alpha(P)=h_*+A_\alpha^+/2,\qquad
 H_\beta+\ell_\beta(Q)=h_*-A_\beta^-/2.
\]
By~\eqref{patch-eq:selector-placement}, a point with local axial
coordinate $x$ on the outgoing port line of $\alpha$ has height
$H_\alpha+ux+\ell_\alpha(P)$, since $v=P$ on this line.
Similarly, on the incoming port line of $\beta$, we have $v=Q$,
so the corresponding height is $H_\beta+ux+\ell_\beta(Q)$.
In the local port intervals of Lemma~\ref{patch-lem:unequal},
take $M_+=A_\alpha^+/u$ for $\alpha$ and $M_-=A_\beta^-/u$
for $\beta$. Evaluating the $Z$-coordinate in~\eqref{patch-eq:selector-placement}
at the endpoints of the outgoing interval ($v=P$) and the incoming
interval ($v=Q$) gives the following two height intervals on the
shared vertical line.
\begin{align*}
 I_{\mathrm{out}}
 &=\left[h_*-\frac{3A_\alpha^+}{10}+\frac{u}{40},\
          h_*+\frac{ur}{2}\right],\\
 I_{\mathrm{in}}
 &=\left[h_*+\frac{u(s+1)}{2},\
          h_*+\frac{3A_\beta^-}{10}-\frac{u}{8}\right].
\end{align*}
These are the exact traces for the canonical outgoing $T$ patch and
incoming $\bar T$ patch. For any realization satisfying the local
anchor and control ownership requirements, convexity forces the
corresponding patches to contain these intervals. Indeed, the placement
is an invertible affine map when $\det G_\alpha\ne0$ and $u_\alpha>0$,
so we may apply the local convexity argument in the coordinates of
each selector, as in
Corollary~\ref{patch-cor:comparison-necessity}.

The lower endpoint of $I_{\mathrm{out}}$ is below $h_*$ and the upper
endpoint of $I_{\mathrm{in}}$ is above $h_*$, since both distances
exceed $10u(m+1)$. Thus the only way the intervals can be disjoint
is for $I_{\mathrm{out}}$ to lie strictly below $I_{\mathrm{in}}$.
Comparing the two remaining endpoints gives $r<s+1$, or equivalently
$r\le s$. If $r=s+1$, the two closed intervals share an endpoint
for every placement in this family. The next lemma ensures that when
$r\le s$, all the canonical patches of the two selectors are disjoint.

Let $\theta$ be the vector of all independent coordinates chosen
above and let $\theta_0$ be its base value. For $\rho>0$, consider all placements obtained by varying each free
coordinate by less than $\rho$ from its value in the base assembly.
Thus, if a coordinate has base value $b$, we may choose any value
in $(b-\rho,b+\rho)$, independently of the other free coordinates.
These choices form an open box centered at $\theta_0$ with side
length $2\rho$. We call $\rho$ its radius.

We will choose a single radius such that every placement in the box preserves
all wire comparisons and the canonical realization of every source
solution. Moreover, there is a fixed polynomial $p$, positive for
all $n,\kappa\ge 1$, such that for every instance we can choose
$\rho\ge 1/p(n,\kappa)$. We refer to this guarantee as an
inverse-polynomial lower bound on the radius.

\begin{lemma}\label{patch-lem:box}

There is a rational open box about $\theta_0$ on which all wire
comparisons are exact and every source solution has its canonical
disjoint realization. The box is computable in polynomial time and
has inverse-polynomial radius in $n$ and $\kappa$. Each canonical vertex is affine
in $\theta$, with polynomially bounded rational coefficients.

\end{lemma}
\begin{proof}
Recall that $D=[P\ Q]$ has determinant $14$. For selector $\alpha$,
the projected core and ports determine the transverse placement by
\[
 G_\alpha=[E_\alpha^+-C_\alpha\quad E_\alpha^--C_\alpha]D^{-1}.
\]

Since $D^{-1}$ is fixed, each entry of $G_\alpha$ is an affine
function of the coordinates of $C_\alpha$, $E_\alpha^+$ and
$E_\alpha^-$.
For each fixed state, a defining
vertex other than a port anchor has fixed local coordinates, so its
global coordinates are affine in $\theta$. The two port anchors have
fixed local transverse positions $(6,2)^\top$ and $(2,6)^\top$.
Their heights are respectively
\[
 H_\alpha-A_\alpha^++\ell_\alpha((6,2)^\top),\qquad
 H_\alpha+A_\alpha^-+\ell_\alpha((2,6)^\top),
\]
which are also affine in $\theta$. For fixed $a,b,c$, the offsets $a$, $nb$ and $c+\eta_c$ are
constants. Thus~\eqref{patch-eq:cell-vertices} shows that every
coordinate of the four vertices is an affine function of $\theta$.
In these
expressions the local indices are at most $n^2$, the scales are at
most $n$ and the remaining numerical factors have fixed denominators.
Thus the affine coefficients have polynomial magnitude and encoding
length.

At $\theta_0$ the global vertex coordinates have polynomial magnitude
and share an absolute constant denominator $Q_0$. To see the
denominator bound in projection, recall that each pair of route links
restores the matrix $G_X$ or $G_Y$. The even cores lie on the
$1/100$ grid and each odd placement uses one of finitely many fixed
rational matrices. In height, the base shears vanish, the scales
and origin heights are integers and the two extreme heights are
$H_\alpha\pm R$. Thus dividing a local port distance by the scale
introduces no denominator in the global anchor height.

We next list the pairs of hulls that must remain disjoint.
Within a selector take all patch pairs in each state. Between
selectors joined by a link take all patch pairs for all $r\le s$.
Between any other two selectors take all patch pairs for all states.
For two distinct cells take every pair of allowed relation
parallelograms. Finally, compare each allowed relation for
$(a,b)\in S_{ij}$ with every selector patch. At the three principal
selectors of its own cell use states $a,b,a+nb$, respectively.
At every other selector use all states. The separation proof of
Lemma~\ref{patch-lem:separation} applies to each listed pair at the
base placement. In particular, its check at a shared cell corner
uses only the matching state of the selector at that corner.
The list has polynomial size since there are polynomially many
selectors, at most $n^2$ states per selector and at most $n^2$
allowed relations per cell. Each hull has a constant-size set of
defining vertices. For each assigned block of collinear points,
its two endpoints suffice together with the fixed anchors.

For one listed pair let $V_1,V_2$ denote its two sets of defining
vertices at $\theta_0$. Their convex hulls are compact and disjoint,
so a plane strictly separates them. Scaling its normal vector and
offset gives a solution $a\in\mathbb R^3$, $b\in\mathbb R$ to
\[
 a\cdot v-b\le-1\quad(v\in V_1),\qquad
 a\cdot w-b\ge 1\quad(w\in V_2).
\]
We bound how much the vertices can move while this same plane still
separates them. Introduce $t\ge0$, impose $|a_i|\le t$ for
$i=1,2,3$ and $|b|\le t$ and minimize $t$. A feasible value of $t$
bounds all five variables on the corresponding sublevel set. Thus
an optimum is attained and the bounded optimal face contains a
vertex. At such a vertex five linearly independent constraints
hold with equality.

Let $B_0\ge1$ bound the absolute values of all base vertex
coordinates. After clearing $Q_0$, the five equations have integer
coefficients and right-hand sides of magnitude $O(B_0)$. Their
coefficient determinant is a nonzero integer. Cramer's rule thus
bounds $t$ by $O(B_0^5)$. Enumerating sets of five independent
constraints and testing feasibility computes an optimal rational
separator in polynomial time. Perform this calculation for every
listed pair and let $T_0$ be the maximum of $1$ and the resulting
values of $t$.

For each coordinate of each affine vertex map, sum the absolute
values of its linear coefficients. Let $J$ be the maximum of $1$
and all these sums. If each coordinate of $\theta$ changes by at
most $\rho$, each vertex coordinate changes by at most $J\rho$.
Consequently the value of $a\cdot v-b$ at a moving vertex changes
by at most $3T_0J\rho$. Taking $\rho\le(12T_0J)^{-1}$ leaves a
margin of at least $3/4$ on each side of every separating plane.
By convexity the entire hulls remain on their respective sides.
Both $J$ and $T_0$ are polynomially bounded.

It remains to preserve the local hypotheses. For each selector
preserve the sign of $\det G_\alpha$ and the positivity of each
port distance minus $10u_\alpha(m+1)$, with $m$ its number of states.
For each cell preserve the sign of
$\det[C_X-C_O\ \ C_Y-C_O]$. For each link $\alpha\to\beta$
preserve the sign of
\[
 \det[\,G_\alpha(3,-1)^\top\ \ G_\beta(-1,3)^\top\,].
\]
The columns are the projected directions of the outgoing $T$
and incoming $\bar T$ carriers. Their determinant is nonzero at
the base by Lemma~\ref{patch-lem:uniform}. Preserving its sign
keeps their projected lines transverse at the common port.

Fix one of the sign conditions above and let $f(\theta)$ denote
the expression whose sign we wish to preserve. Thus $f(\theta)$
is one of the three determinants above or the difference between
a port distance and its lower bound $10u_\alpha(m+1)$.
Each port distance is affine in $\theta$, and each determinant
is a polynomial of degree at most two because its entries are
affine in $\theta$. In every case, $f(\theta_0)\ne 0$ at the
base placement. Let $z=\theta-\theta_0$. Expand $f(\theta_0+z)-f(\theta_0)$
as a polynomial in the coordinates of $z$ and denote the sum
of the absolute values of its coefficients by $S_f$.
Set $J_f=\max\{1,S_f\}$. For
$\|z\|_\infty\le\rho\le1$, each nonconstant monomial has magnitude
at most $\rho$, so the change in $f$ is at most $J_f\rho$.
Let $\mathcal F$ be the collection of functions $f$ corresponding
to the sign conditions above. Choose the radius of the box to be
\[
\rho=\min\left\{
  1,\ \frac{1}{12T_0J},\
  \min_{f\in\mathcal F}\frac{|f(\theta_0)|}{2J_f}
\right\}.
\]
This rational
radius preserves all required signs. It has an inverse-polynomial
lower bound because the base values have fixed denominators, the
coefficients have polynomial magnitude and the expansions have
degree at most two in polynomially many variables. All quantities
in this minimum can be computed in polynomial time.

Throughout the resulting box, the endpoint calculation forces
$r\le s$ for any disjoint realization satisfying local ownership.
For $r\le s$ the separating planes certify disjointness for the
canonical patches. Given a source solution, keep the principal and
relay states chosen in Lemma~\ref{patch-lem:separation}. Every
pair in its realization is among those certified above, so the
whole realization remains disjoint.
\end{proof}

\needspace{13\baselineskip}

\subsection{\texorpdfstring{\patchrevision{Avoiding unintended incidences}}{Avoiding unintended incidences}}
\label{patch-sec:generic}

\patchrevision{%
Lemma~\ref{patch-lem:box} gives a box of placements preserving
the wire comparisons and canonical separation. We choose a
placement in this box in which a plane meeting four atoms is
forced to be a relation plane.

The atoms are the input point groups defined in the overview.
A selector atom contains the controls, the guards and, for
a principal selector, the ordinary candidates. Each cell has
a separate singleton atom for $O$. An anchor center is an
input point only if it is already present as a control.
In particular, the two axial sentinels $w_{-1}$ and $w_m$
are anchor centers only.

For each $(a,b)\in S_{ij}$, set $c=a+nb$.
By Lemma~\ref{patch-lem:cell-coplanarity} and the placement in
Section~\ref{patch-sec:open}, the points $O,X_a,Y_b,W_c$ in
cell $(i,j)$ determine a plane. We call this ordered quadruple
an \emph{intended relation tuple} and its plane an
\emph{intended relation plane}.
\par}

\begin{lemma}\label{patch-lem:generic}

There is a rational placement in the box of Lemma~\ref{patch-lem:box}
and a choice of rational antipodal guards preserving all canonical
separations such that the following hold.

\begin{enumerate}[label=(\roman*)]
\item The $F=8S$ prescribed carrier planes, eight for each of the
$S$ selectors, are pairwise distinct. Each such plane contains
input points only from the atom of its own selector.
\item Each intended relation plane contains exactly the four input points of its intended relation tuple.
\item Every other plane contains input points from at most three distinct atoms.
\end{enumerate}

This placement and the guard coordinates can be computed deterministically in
polynomial time with rational coordinates of polynomial bit length.

\end{lemma}

\begin{proof}
We first choose the placement of the selectors and then choose the
guards on their carriers. In each stage we express an unwanted
incidence as the vanishing of a polynomial in the coordinates still
free at that stage. To show that this polynomial is nonzero, it
suffices to exhibit one choice for which the incidence fails. A
nonzero polynomial cannot vanish throughout an open box. A finite product of nonzero polynomials is nonzero, so finitely many
such conditions can be avoided simultaneously in the same open box. The
algorithm at the end of the proof chooses a single rational point
in the box at which all the required polynomials are nonzero.

\paragraph{Moving a selector core while fixing its ports.}

Consider first the input points present before the guards are added.
These are the candidates and controls of the selectors together
with the point $O$ of each cell. Fix all
port positions. Recall that $P=(9/2,5/2)^\top$ and
$Q=(5/2,9/2)^\top$ are the local transverse positions of the two
ports. They are linearly independent, so every local transverse
position $v=(v_1,v_2)^\top$ can be written uniquely as $v=aP+bQ$.
Both $P$ and $Q$ have coordinate sum $7$, so
$a+b=(v_1+v_2)/7$.
The projected placement of selector $\alpha$ sends the local
transverse origin $(0,0)^\top$ to $C_\alpha$ and the local port
positions $P$ and $Q$ to $E_\alpha^+$ and $E_\alpha^-$,
respectively.
By affinity it sends $v$ to
\begin{equation}\label{patch-eq:core-motion}
 \left(1-\frac{v_1+v_2}{7}\right)C_\alpha
       +aE_\alpha^+ + bE_\alpha^- .
\end{equation}
Thus moving $C_\alpha$ by a vector $d$ moves this projected point
by the coefficient of $C_\alpha$ times $d$.
Table~\ref{patch-tab:core-motion} gives that coefficient for each
type of selector input present at this stage.

\begin{table}[htbp]
\centering\small
\caption{Effect of moving a selector core with both ports fixed.}
\label{patch-tab:core-motion}
\begin{tabular}{lcc}
\toprule
Input point & Local transverse position & Coefficient of $C_\alpha$\\
\midrule
Ordinary candidate & $(0,0)$ & $1$\\
$c_i$ control & $(1,0)$ & $6/7$\\
$d_i$ control & $(0,1)$ & $6/7$\\
$r_i$ control & $(3,3)$ & $1/7$\\
$v_i$ control & $(2,2)$ & $3/7$\\
\bottomrule
\end{tabular}
\end{table}

Every coefficient in the table is nonzero. Hence we can move the
projection of any one of these points a small distance in any
direction by moving its selector core. For the point $O$ we instead use the corner identity. Its projection is $C_O=C_X+C_Y-C_W$, so moving
any one of the three cores of its cell moves $C_O$ as well.

\paragraph{Distinguishing the carriers and the projected points.}

Every carrier is a vertical plane. Its projection is a line in the
$XY$-plane, and a point lies in the carrier exactly when its
projection lies on that line. Consider an input point and a carrier
of a different atom. If the point belongs to a selector, move its
core while fixing the core of the tested carrier and all ports.
The projected point can then move off the tested line. If the point
is $O$, move one of the three cores of its cell that does not
belong to the tested carrier. Thus each incidence between a
carrier and a point of another atom can be avoided.

Next consider two carriers. Within a selector their eight local
planes are distinct and the placement is invertible. For carriers
of different selectors, fix the second selector and all ports.
The line through $P$ and $Q$ has equation $v_1+v_2=7$. None of
the eight local carrier lines has this equation, so the first
carrier line contains a point $v$ with $v_1+v_2\ne7$.
By~\eqref{patch-eq:core-motion}, moving the first core can move
the image of $v$ off the second projected line. The two carriers
are then distinct.

We also require that points from two different atoms have distinct
projections and that points from three different atoms have
noncollinear projections. For a pair of selector atoms we may fix
one core and move the other. For three selector atoms, first make
two projections distinct and then move the third off their line.
If a pair or triple includes $O$, at most two other atoms are
represented. At least one of the three selector cores in the cell
of $O$ is therefore available to move $O$ while the other points
remain fixed. If another chosen point is the $O$ point of a different cell,
moving a selector core in the first cell leaves that point fixed,
since its projection depends only on the three selector cores
of its own cell.

\paragraph{Four points from distinct atoms before adding guards.}

Choose one point from each of four distinct atoms. We show that
coplanarity can be avoided unless the four points form an intended
relation. The preceding paragraph allows us to start with every
three of their projections noncollinear. Three points with
noncollinear projections determine a plane that has a unique
height above each position in the $XY$-plane. Thus it suffices to
vary the height of one point while fixing its projection and the
other three points.

If one point is a control of selector $\alpha$, its local transverse
position $v$ is nonzero by Table~\ref{patch-tab:core-motion}.
Changing a coefficient of the shear $\ell_\alpha$ corresponding
to a nonzero coordinate of $v$ changes its height. The other three
points belong to different atoms. Their heights stay fixed, even
if one is $O$ in the same cell. Recalibrating the port-anchor
distances affects only port anchors. We can therefore move the
control off the plane through the other three points.

Suppose instead that all four points are candidates or singleton
points. If they come from more than one cell, choose a cell containing at least one of the four points. It supplies at most three of the four points,
at distinct corners. Since $C_O,C_X,C_Y$ are noncollinear, we may prescribe the height
changes at these three corners independently. They determine a
unique affine change of height over the cell. If the prescribed
changes are $\delta_O,\delta_X,\delta_Y$, then the height at $C_W$
changes by $\delta_X+\delta_Y-\delta_O$, since $h_W=h_X+h_Y-h_O$. Any three corners of the projected parallelogram
are noncollinear. We can therefore prescribe a small nonzero
change at one participating corner and zero at the other
participating corners of that cell. The heights in other cells
are independent. This again moves one point off the plane through
the other three.

If all four points come from one cell, the four distinct atoms
give exactly $O,X_a,Y_b,W_c$. By
Lemma~\ref{patch-lem:cell-coplanarity} and
Section~\ref{patch-sec:open}, their coplanarity is equivalent to
$c=a+nb$ and $(a,b)\in S_{ij}$. These are precisely the tuples
whose coplanarity we wish to preserve. We now apply the avoidance
algorithm below inside the box of Lemma~\ref{patch-lem:box} and
fix the selector placements.

\paragraph{Choosing the guards on the fixed carriers.}

Fix an anchor center $a$ and choose rational basis vectors
$e_1,e_2$ parallel to its carrier. In coordinates relative to
this basis put
\[
 b_t=\left(\frac{1-t^2}{1+t^2},\frac{2t}{1+t^2}\right),
 \qquad 1\le t\le 2K+2 .
\]
These are distinct points on the unit circle with positive second
coordinate. Together with their negatives they give $4K+4$
distinct points, no three collinear. Choose a positive rational number $\delta$ to scale the distances
of the guards from their anchors. For each $t$, choose a vector $y_t=((y_t)_1,(y_t)_2)$ in a small open box about $b_t$. Place the two guards at
\[
 a+\delta\bigl((y_t)_1e_1+(y_t)_2e_2\bigr)
 \quad\text{and}\quad
 a-\delta\bigl((y_t)_1e_1+(y_t)_2e_2\bigr).
\]
The same $\delta$ is used for all guard pairs. We give an explicit
choice below that keeps the guards close enough to their anchors
to preserve the required separations. Each pair remains antipodal about
$a$, and the two coordinates of $y_t$ can vary independently of
the choices for every other pair. We choose the boxes small enough
that within a cluster all guards remain distinct, no three are
collinear and distinct pairs determine distinct lines through $a$.
The last condition holds initially because the $b_t$ are distinct
and lie in one open semicircle.

These conditions give exactly the counting argument of
Lemma~\ref{patch-lem:guard}. Any line contains at most two guards
of the cluster. Any closed halfplane in the carrier with boundary
through $a$ contains at most $2K+3$: at most one antipodal pair
lies on the boundary and every other pair contributes one point.
We also choose $\delta$ small enough that adding these guards to
the canonical hulls preserves their certified separations. The
size choices are made explicit below.

\paragraph{Avoiding new incidences involving guards.}

A guard may move in an open subset of its carrier. Since the
carriers are now distinct, every carrier of another atom meets
its carrier in at most a line. Hence a guard can avoid each such
carrier. We may also exclude coincidences with existing inputs
or guards of other pairs by the same freedom to move one pair.

Consider a triple of points from distinct atoms that includes a
guard. First avoid incidences with carriers of other atoms as
above. Points from different atoms then have distinct projections:
this was imposed before adding guards, and equality with a guard's
projection would put the other point on its vertical carrier.
Fix the other two points of the triple. Neither projects onto the
guard's carrier line. Thus the line joining their projections
meets the guard's projected carrier line in at most one point.
Moving the guard along its projected carrier line can avoid that
point. Its antipodal mate belongs to the same atom, so this motion
fixes the other two points.

Finally, consider four points from distinct atoms, at least one of
which is a guard. Choose the other three with noncollinear
projections and fix them. Their plane has a unique height above
the guard's projection. A small vertical motion of the guard
within its carrier, accompanied by the opposite motion of its
mate, can avoid that height. This works even when some of the
other three points are guards, since their pair variables are
independent. These arguments show separately that each unwanted
incidence can be avoided. Applying the algorithm below to all
guard conditions together gives a single choice avoiding them
simultaneously.

\paragraph{Which planes can now meet four atoms?}

We have shown that if four points from distinct atoms are coplanar,
then they are $O,X_a,Y_b,W_c$ from a single cell $(i,j)$, where
$(a,b)\in S_{ij}$ and $c=a+nb$. Thus the four points form an intended relation tuple. Now let $\Pi$ be a plane containing
an input point from each of four distinct atoms. Choosing one such
point from each atom gives a coplanar tuple. By the conclusion
above, it is an intended relation tuple, so $\Pi$ is its relation
plane.

It remains to show that $O,X_a,Y_b,W_c$ are the only input points
on $\Pi$. Suppose that $\Pi$ contains an additional input point
$\zeta$. If $\zeta$ belongs to a fifth atom, then $O,X_a,Y_b,\zeta$
form a coplanar tuple from four distinct atoms. This must be an
intended relation tuple. Since $O,X_a,Y_b$ determine the cell
$(i,j)$ and the values $a,b$, the fourth point must be $W_{a+nb}$
in the $W$ selector of that cell. This contradicts the assumption
that $\zeta$ belongs to a fifth atom.

Thus $\zeta$ belongs to one of the original four atoms. The atom
of $O$ contains only $O$, so $\zeta$ belongs to the $X$, $Y$ or $W$
selector of the cell. Replace that selector's candidate in the
tuple by $\zeta$. The four points still lie on $\Pi$ and belong
to four distinct atoms, so they too form an intended relation
tuple. Since each selector contributes an ordinary candidate to
such a tuple, $\zeta$ must be an ordinary candidate of its selector.

All ordinary candidates of that selector lie at distinct heights
on the same vertical line. The projections of $O,X_a,Y_b$ are
noncollinear, so $\Pi$ is the graph of an affine height function
over the $XY$-plane. It meets the selector's vertical line in
exactly one point, namely the candidate in the original tuple.
Hence $\zeta$ coincides with that candidate, contradicting the
assumption that it is an additional point. Thus $\Pi$ contains
exactly its four intended input points. This proves all three
assertions.

\paragraph{Rational choices and running time.}

We give the size bounds and the avoidance algorithm used in the
two stages. In the first stage, we choose the coordinates of the selector cores
and the distinct port positions, the three heights $h_O,h_X,h_Y$
of each cell, the origin height of each relay and the two shear
coefficients of each selector. By Lemma~\ref{patch-lem:box}, there
is a common radius $\rho>0$ such that each of these quantities may
vary independently by less than $\rho$ from its value in the base
assembly. The input coordinates at this stage are affine functions of these
choices. For a carrier, the images of
two distinct fixed points on its local projected line determine
its global projected line. Point--line incidence is expressed by
the vanishing of the planar collinearity determinant. Two lines
coincide exactly when both defining points of one lie on the
other. For several simultaneous equalities we use the sum of the
squares of their left-hand sides, which vanishes exactly when all
the equalities hold. Coplanarity of four points is expressed by
the determinant with their rows $(X,Y,Z,1)$. Thus all the tests
used above have bounded degree. There are polynomially many
tests, since each involves at most four inputs or two carriers.

For the second stage, the proof of Lemma~\ref{patch-lem:box}
gives a separating plane for each required pair of hulls.
With the normalization used there, the affine functional defining
each plane has absolute value at least $3/4$ throughout each hull
and opposite signs on the two hulls. The absolute value of each
component of its normal is at most $T_0$. Thus moving an anchor
by at most $1/(12T_0)$ in each global coordinate changes any
such functional by at most $1/4$. Every guard within that distance
of its anchor stays strictly on the same side of each relevant
plane as its anchor. By convexity, the whole enlarged hull stays
on that side.

For example, take one carrier basis vector in the vertical
direction of unit length and the other to be the horizontal image
$(G_\alpha d,0)$ of a fixed rational direction $d$ along the local
carrier line. These vectors are independent and polynomially
bounded. Restrict the boxes about the $b_t$ to radius at most $1$,
so both coordinates of $y_t$ have absolute value at most $2$.
If $B$ is the maximum of $1$ and the infinity norms of all basis
vectors, the choice $\delta=1/(48BT_0)$ satisfies the required
distance bound at every anchor.

The guard boxes can also be computed using rational arithmetic.
In the two basis coordinates, the initial points $\pm b_t$ have
denominators at most $1+(2K+2)^2$. The nonzero determinants
expressing noncollinearity of triples and distinct directions of
pairs therefore have absolute value at least the reciprocal of a
polynomial in $K$: each determinant uses only a constant number
of coordinates. The same holds for squared distances testing
distinctness. Expand each of these polynomials about the initial
points and use the coefficient bound from the proof of
Lemma~\ref{patch-lem:box} to choose one box radius preserving all
their signs. This gives rational boxes of inverse-polynomial
radius. After the selector placements have been fixed, every guard
is affine in the two variables of its own pair. The tests in this
stage again have bounded degree and rational coefficients of
polynomial bit length.

It remains to explain how we choose a rational point avoiding all
zeros in either stage. Let $f_1,\ldots,f_N$ be its nonzero test
polynomials and put $d_*=\sum_{i=1}^N\deg f_i$. In each allowed
coordinate interval take $d_*+1$ equally spaced rational points
strictly between its endpoints. Fix the coordinates one at a time,
always keeping every $f_i$ nonzero as a polynomial in the
coordinates still to be chosen.

To see why one of the grid points always works, call the next
coordinate $x$. Expand each remaining $f_i$ in monomials of the
later coordinates. At least one coefficient is a nonzero
univariate polynomial in $x$ of degree at most $\deg f_i$. A
choice of $x$ can make $f_i$ identically zero only if it is a
root of that coefficient. Hence at most $\deg f_i$ choices are
forbidden by $f_i$ and at most $d_*$ choices are forbidden in
total. Exact substitution and coefficient comparison identify
a valid grid point. After the last coordinate is fixed, every
$f_i$ has a nonzero rational value.

Both the number of variables and the number of tests are
polynomial in the input size. Bounded total degree gives a
polynomial number of monomials per test. The grid points have
polynomial bit length, and substituting them into these
bounded-degree polynomials requires only polynomial bit length
and polynomial time. Applying this procedure first to the
placement variables and then to the guard variables completes
the construction.
\end{proof}

\paragraph{Within-selector input incidences.}

For a control in a given selector, the carrier planes of that
selector that contain it can be read directly from the local
equations in Table~\ref{tab:selector-anchors}. Substituting
$(y,z)=(1,0)$ gives exactly $A,\bar A$ for $c_i$, and substituting
$(0,1)$ gives exactly $B,\bar B$ for $d_i$. Similarly, $(3,3)$
gives $T,\bar T$ for $r_i$ and $(2,2)$ gives $U,\bar U$ for $v_i$.
The selector placement is an invertible affine map and therefore
preserves each of these incidences. By
Lemma~\ref{patch-lem:generic}(i), every carrier of another
selector misses the control.

\subsection{\texorpdfstring{\patchrevision{What the budget forces in an arbitrary cover}}{What the budget forces in an arbitrary cover}}

\patchrevision{%
Say a patch \emph{meets} an atom if it covers at least one input
point belonging to that atom. The four principal atoms of a
cell are its singleton $\{O\}$ and the atoms of its $X$, $Y$
and $W$ selectors. Relays have atoms of their own.

Let $q=\kappa^2$ be the number of cells and let $S$ be the number
of selectors, including relays. By Lemma~\ref{patch-lem:generic},
their $F=8S$ prescribed carrier planes are distinct. Denote
this family by $\mathcal H$. We call these the \emph{forced
carriers} because the guards require a two-dimensional patch
on each of them. The budget $K=F+q$ leaves at most $q$ extra
patches after selecting one per forced carrier.

A selector is \emph{clean} if each of its eight prescribed
carriers contains exactly one selected patch, each patch contains
its prescribed anchors and each control is covered by one of
its two designated patches. The next theorem uses the budget
to force cleanliness and one relation patch per cell.
\par}

\begin{theorem}\label{patch-thm:budget}

Suppose the construction satisfies the following conditions.

\begin{enumerate}[label=(\roman*)]
\item Each plane in $\mathcal H$ contains input points
only from its own selector atom. In every cover by at most $K$
patches, its guards force a two-dimensional patch on that plane.
\item Each selector has the local geometry of
Lemma~\ref{patch-lem:selector}, with the port distances allowed by
Lemma~\ref{patch-lem:unequal}. Within a selector, each control
point lies only on its designated carriers. If a prescribed
carrier contains a unique selected patch, its anchor guards force
that patch to contain all its prescribed anchors.
\item Let $\mathcal R$ denote the finite family of intended
relation planes. Each plane in $\mathcal R$ contains exactly four
input points. They are $O,X_a,Y_b,W_{a+nb}$ from one cell $(i,j)$,
where $(a,b)\in S_{ij}$, and their convex hull is a parallelogram
of dimension two.
\item Every plane outside $\mathcal R$ contains input
points from at most three distinct atoms.
\end{enumerate}

In any cover by at most $K$ pairwise disjoint convex planar patches,
replace each patch by the convex hull of the input points it covers
and discard patches covering no input point. The resulting cover
consists of exactly one patch on each plane in $\mathcal H$ and one cell-relation parallelogram per cell. Every selector, including
every relay, is clean.

\end{theorem}

\begin{figure}[ht]
\centering
\begin{tikzpicture}[font=\small,>=Latex,
 demand/.style={circle,draw=heavyblue,fill=heavyblue!8,minimum size=8mm},
 box/.style={draw,rounded corners,align=center,inner sep=7pt}]
 \node[demand] (o) at (0,1.3) {$O$};
 \node[demand] (x) at (1.2,1.3) {$X$};
 \node[demand] (y) at (2.4,1.3) {$Y$};
 \node[demand] (w) at (3.6,1.3) {$W$};
 \node[box,draw=cellgreen] (r) at (1.8,-.1)
 {one relation parallelogram\\covers four demand points};
 \foreach \p in {o,x,y,w} \draw[->,cellgreen] (r.north)--(\p.south);
 \node[box,draw=resred,text width=4.4cm] at (7.4,.6)
 {rogue patch $j$ meets at most three atoms\\[3pt]
  $d_j+h_j\le 3$\\[3pt]
  $d_j$ demand points and\\
  $h_j$ bad selectors assigned to it};
\end{tikzpicture}
\caption{The two bounds used in the proof of
Theorem~\ref{patch-thm:budget}. A relation parallelogram can cover
one demand point in each of the four principal atoms of a cell.
Each bad selector assigned to a rogue patch accounts for a distinct
atom in which that patch meets no chosen demand point.}
\label{fig:budget-accounting}
\end{figure}
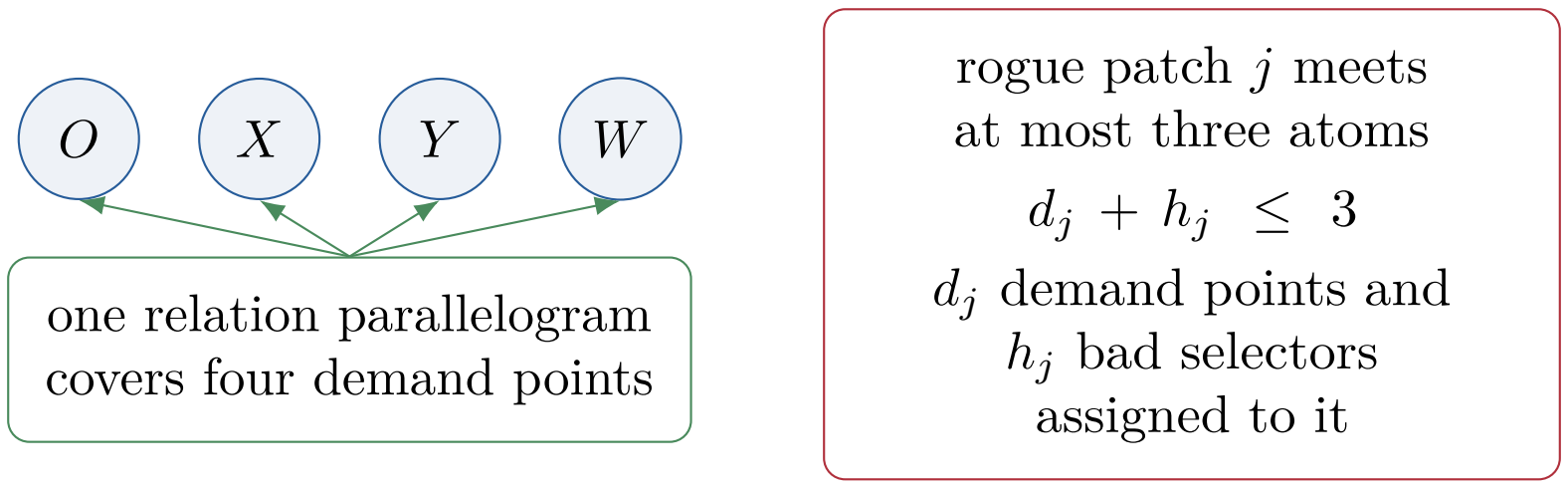

\begin{proof}
Let $P$ be a patch that covers at least one input point and let
$S_P$ be the set of input points it covers. Since $P$ is convex,
$\operatorname{conv}(S_P)\subseteq P$. Replacing $P$ by
$\operatorname{conv}(S_P)$ therefore preserves every point of
$S_P$. Since each new patch is contained in its original patch,
the new patches are still pairwise disjoint. Together they cover
all the input points. By (i), we may choose one two-dimensional patch
on each forced carrier and call it the \emph{primary patch} of that
carrier. A two-dimensional patch determines its carrier uniquely,
so all $F$ primary patches are distinct. Call the remaining patches
\emph{extra patches}. There are at most $K-F=q$ of them.

Among the extra patches, call a two-dimensional patch whose carrier
belongs to $\mathcal R$ a \emph{relation patch}. Call every other
extra patch a \emph{rogue patch} and let $b$ be the number of rogue
patches. A relation patch can cover only the four input points of
its cell specified in (iii). A rogue patch meets at most three
atoms. Indeed, if it has dimension two, its carrier lies outside
$\mathcal R$ and (iv) applies. If it is a segment or a point,
infinitely many planes contain it. Since $\mathcal R$ is finite,
one of those planes lies outside $\mathcal R$, and (iv) applies
to that plane.

Call a principal selector \emph{bad} if an extra patch covers one
of its control points or is contained in one of its forced
carriers. For each bad selector choose one extra patch witnessing
this condition. In the first case the patch meets the selector
atom at the control point. In the second case the patch covers at least
one input point, since we discarded patches covering no input point, and (i) puts
that input point in the selector atom. In either case the chosen
patch is rogue. Indeed, none of the four input points in (iii) is
a control point. Moreover, a two-dimensional relation patch
could lie on a forced carrier only if its relation plane equalled
that carrier. This would put input points from four atoms on a
plane that contains input points from only one atom.

Let $h$ be the number of bad principal selectors. Consider any of
the other $3q-h$ principal selectors. Each of its carriers contains
its primary patch.
Every other primary patch is two-dimensional and lies on a
different forced carrier, so it cannot be contained in this plane.
An extra patch contained in this carrier would make the selector bad. Thus the primary patch is unique on each carrier and (ii)
forces all its prescribed anchors. Every control point is
covered. No extra patch covers it, and (i) excludes every primary
patch of another selector. By (ii), among the primary patches of
its own selector only a designated patch can cover it. The selector
is therefore clean.

By Lemmas~\ref{patch-lem:selector} and~\ref{patch-lem:unequal}, each clean principal selector
has an ordinary candidate that none of its eight primary patches
covers.
Condition (i) excludes the primary patches of every other selector
as well. Choose one such candidate from each of the $3q-h$ selectors.
Also choose the point $O$ of every cell. Each $O$ belongs to a one-point atom, so (i) excludes it from every forced carrier. We have chosen
one point in each of
\[
 (3q-h)+q=4q-h
\]
distinct atoms. Call these the \emph{demand points}. All of them
must be covered by extra patches.

There are at most $q-b$ relation patches, and each covers at most
four demand points by (iii). For the rogue patches we also account
for the bad selectors. Number these patches from $1$ to $b$. Let
$d_j$ be the number of demand points covered by rogue patch $j$
and let $h_j$ be the number of bad selectors assigned to it. Its $d_j$ points come from distinct atoms, one for each
chosen demand. It also meets each of the $h_j$ bad selector atoms.
None of these contributed a demand point. Thus patch $j$ meets
at least $d_j+h_j$ distinct atoms, and its three-atom bound gives
\[
 d_j+h_j\le 3.
\]
Figure~\ref{fig:budget-accounting} illustrates this count.
We assigned each bad selector to exactly one witness, so $\sum_{j=1}^b h_j=h$.
Summing these bounds shows that the rogue patches cover at most
$\sum_{j=1}^b d_j\le 3b-h$ demand points in total. Since every
demand point must be covered, we obtain
\[
 4q-h\ \le\ 4(q-b)+(3b-h)\ =\ 4q-h-b.
\]
It follows that $b=0$. Every bad selector would have a rogue
witness, so $h=0$ as well.

There are now $4q$ demand points to cover with at most $q$ extra
patches. Each extra patch is a relation patch and covers at most
four of these points. Hence there are exactly $q$ relation patches
and each covers four demand points.
By (iii), for each such patch there is a cell $(i,j)$ and a pair
$(a,b)\in S_{ij}$ such that the patch is the convex hull of the
four points $O,X_a,Y_b,W_{a+nb}$ of that cell.
Each such patch covers only its own cell's $O$.
Since all $q$ points $O$ must be covered, there is exactly one
relation parallelogram in each cell.

Finally, the only extra patches are these relation parallelograms.
They cover no control point and none is contained in a forced
carrier. Thus each relay also has a unique primary patch on each
carrier. Its anchors are forced by (ii) and its control points are covered
by the designated primary patches by (i) and (ii). This proves
cleanliness for relays without requiring a relay to contribute an
ordinary candidate to the count.
\end{proof}

We apply Theorem~\ref{patch-thm:budget} to the rational placement given by
Lemma~\ref{patch-lem:generic}. That lemma gives distinct forced
carriers, excludes input points of other atoms from each of them
and proves (iii) and (iv), with the parallelogram description from
Lemma~\ref{patch-lem:cell-coplanarity}. For the guard assertion
in (i), recall that no line contains three guards of a single
cluster. In the absence of a two-dimensional patch on its carrier,
each selected patch would meet the carrier in at most a line segment
or would itself have dimension at most one. Its covered guards
would therefore lie on a single line, giving at most two per patch.
Even $K$ such patches could cover only $2K$ of its $4K+4$ guards.
The anchor conclusion of (ii) follows from
Lemma~\ref{patch-lem:guard} and the antipodal guard construction
of Section~\ref{patch-sec:generic}. The incidences of the control
points with their designated carriers follow from the local
carrier equations in Table~\ref{tab:selector-anchors} and are
preserved by the invertible placement of each selector.

\paragraph{Explicit input-size bound.}

Table~\ref{tab:selector-anchors} lists three anchors for each of
$T,\bar T$ and two for each of the other six patches. Thus each
selector has $2\cdot3+6\cdot2=18$ guard clusters. With $4K+4$
guards per cluster and $S$ selectors, this contributes at most
$18S(4K+4)=72S(K+1)$ input points.

For a selector of length $m$, the two families $c_i,d_i$
contribute $2m$ control points and the two families $r_i,v_i$
contribute $2(m+1)$. A principal selector has $m$ ordinary
candidates as well, giving $5m+2$ input points before guards.
In each cell the three principal selectors have lengths $n,n,n^2$.
Together with the point $O$, they contribute
\[
 2(5n+2)+(5n^2+2)+1=5n^2+10n+7
\]
input points before guards. A relay has length $n$ and contributes
only its $4n+2$ control points before guards. There are $699$ relays on
each of the $2\kappa(\kappa-1)$ grid adjacencies by
Section~\ref{patch-sec:assembly}.

Adding the three contributions bounds the number of input points by
\[
 72S(K+1)
 +\kappa^2(5n^2+10n+7)
 +1398\kappa(\kappa-1)(4n+2).
\]
Coincident points counted more than once can only decrease the size
of the input set. Since $S=3\kappa^2+1398\kappa(\kappa-1)$ and
$K=8S+\kappa^2$, the bound is
$\mathcal O(\kappa^4+\kappa^2n^2)$.
Lemma~\ref{patch-lem:generic} gives a deterministic polynomial-time
construction of the rational coordinates, each of polynomial bit
length.

\needspace{12\baselineskip}

\subsection{\texorpdfstring{\patchrevision{Completeness, soundness and the lower bound}}{Completeness, soundness and the lower bound}}

\patchrevision{%
A tiling specifies the selector states and the relation
parallelogram of each cell. Conversely, the budget theorem
makes these choices recoverable from an arbitrary cover.
We use these two directions to prove Theorem~\ref{patch-thm:main}.
\par}

\begin{proof}
Start with an instance of \textsc{Grid Tiling with Inequality} on a
$\kappa\times\kappa$ grid. In cell $(i,j)$ the input specifies a set
$S_{ij}\subseteq\{0,\ldots,n-1\}^2$. Construct the selectors and
wires of Section~\ref{patch-sec:assembly} and use
Lemma~\ref{patch-lem:generic} to choose their placement and the
guard points. Let $I$ be the resulting covering instance. If $S$
denotes the total number of principal and relay selectors, its patch
budget is
\[
 K=8S+\kappa^2=11209\kappa^2-11184\kappa.
\]
The input-size bound following Theorem~\ref{patch-thm:budget}
and the coordinate bound in Lemma~\ref{patch-lem:generic}
show that the construction takes time polynomial in $n$
and $\kappa$ and that $|I|$ is polynomial in these quantities.
By the coordinate compression described at the beginning
of the reduction, $n$ is polynomially bounded in the
encoding length of the source instance. Consequently,
the reduction takes polynomial time in the encoding
length of the source instance.

\emph{From a tiling to a cover.}
Suppose the tiling chooses $(a_{ij},b_{ij})\in S_{ij}$ in each
cell $(i,j)$. In that cell, write $a=a_{ij}$, $b=b_{ij}$ and
$c=a+nb$. Put the $X$, $Y$ and $W$ selectors in states $a$, $b$
and $c$, respectively. Their canonical patches cover every ordinary
candidate except $X_a$, $Y_b$ and $W_c$, respectively, by
Lemmas~\ref{patch-lem:selector} and~\ref{patch-lem:unequal}.
Since $(a,b)\in S_{ij}$ and $c=a+nb$, the four points
$O,X_a,Y_b,W_c$ form the cell-relation parallelogram of
Lemma~\ref{patch-lem:cell-coplanarity}. The placement in
Section~\ref{patch-sec:open} preserves this relation. Include
the parallelogram as the patch covering these four points.

Consider the chain between two neighboring principal selectors.
If their states in the direction of the chain are $r$ and $s$,
the corresponding tiling inequality gives $r\le s$. Give every
intermediate relay state $r$. Consecutive states are then equal
up to the final link, which compares $r$ with $s$.

Take the eight canonical patches of each selector and enlarge each
by taking its convex hull with the guards of its prescribed anchors.
The selector patches cover all control points and guards. Relays
have no ordinary candidates to cover. Lemma~\ref{patch-lem:separation}
gives pairwise disjointness in the base assembly,
Lemma~\ref{patch-lem:box} preserves it under the allowed changes
of placement and Lemma~\ref{patch-lem:generic} preserves it when the
guards are added. We have therefore covered the input with eight
patches per selector and one parallelogram per cell, using exactly
$K$ patches. Each selector patch contains three noncollinear guards
on its carrier and each cell-relation parallelogram has noncollinear
vertices. Thus every patch in this cover has affine dimension two.

\emph{From a cover to a tiling.}
Suppose $I$ has a cover by at most $K$ pairwise disjoint patches,
allowing degenerate patches. By Theorem~\ref{patch-thm:budget}, after
replacing each patch by the convex hull of the input points it covers
and discarding patches that cover no input point, every selector is
clean and each cell has exactly one cell-relation parallelogram.

Fix a cell $(i,j)$ and let $a,b,c$ be the states of its $X,Y,W$
selectors, respectively. By Lemmas~\ref{patch-lem:selector}
and~\ref{patch-lem:unequal}, the eight primary patches of each
selector leave its state candidate uncovered. Thus $X_a$, $Y_b$
and $W_c$ must all be covered elsewhere. A primary patch of another
selector cannot cover any of these candidates because its carrier
contains input points only from its own selector atom. Likewise,
a relation plane of another cell contains only the four intended
points of that other cell, by Lemma~\ref{patch-lem:generic}.
Hence the relation patch of $(i,j)$ covers $X_a,Y_b,W_c$ together
with $O$. Lemma~\ref{patch-lem:cell-coplanarity} and the cell
placement formulas of Section~\ref{patch-sec:open} now give
$c=a+nb$ and $(a,b)\in S_{ij}$. Choose this pair as
$(a_{ij},b_{ij})$.

It remains to check the choices in neighboring cells. Every
principal selector and every relay satisfies the anchor and control
requirements because it is clean. On each directed link, disjointness
therefore forces the state of the first selector to be at most the
state of the second by Corollary~\ref{patch-cor:comparison-necessity}
and the exact comparison in Lemma~\ref{patch-lem:box}. Applying this
inequality along the $700$ links between neighboring principal
selectors gives
\[
\begin{aligned}
 a_{ij}&\le a_{i+1,j}
 &&(0\le i<\kappa-1,\ 0\le j<\kappa),\\
 b_{ij}&\le b_{i,j+1}
 &&(0\le i<\kappa,\ 0\le j<\kappa-1).
\end{aligned}
\]
The first inequality follows along the $X$ wire of column $j$ and
the second along the $Y$ wire of row $i$. These inequalities and the
cell memberships $(a_{ij},b_{ij})\in S_{ij}$ give a tiling.

\emph{Hardness and running time.}
The two directions prove equivalence for both versions of the
covering problem. Since $K$ depends only on $\kappa$, this is a
parameterized reduction from \textsc{Grid Tiling with Inequality},
which is W[1]-hard parameterized by $\kappa$. \patchrevision{
Under ETH, the source problem admits
no $g(\kappa)n^{o(\kappa)}$-time algorithm for any computable
function $g$~\cite[Section~2, p.~19:5]{FeldmannMarx2018}.

To transfer the running-time lower bound, suppose the covering
problem could be solved in time $f(K)|I|^{e(K)}$, where
$e(K)=o(\sqrt K)$. The budget formula gives $\sqrt K=\Theta(\kappa)$,
so $e(K)=o(\kappa)$ on the constructed instances. Since $|I|$ is
polynomial in $n$ and $\kappa$, its contribution to the exponent of
$n$ is at most a constant times $e(K)$. All factors depending only
on $\kappa$ can be absorbed into $g(\kappa)$. The polynomial time
needed for the construction contributes only a constant to the
exponent of $n$. We would thus obtain a
$g(\kappa)n^{o(\kappa)}$-time algorithm for the source problem,
contradicting its ETH lower bound.}
\end{proof}

\section{\texorpdfstring{\patchrevision{Convex polygons with at most thirteen vertices}}{Convex polygons with at most thirteen vertices}}\label{sec:bounded-polygons}

\patchrevision{%
We use the instance of Theorem~\ref{patch-thm:main} and bound the number
of vertices of the patches in the cover constructed from a tiling.
The relation patches already have four vertices. For the selector
patches, the proof encloses each cluster of guards in a small triangle
and checks that the resulting polygons remain within the separation
margins of Lemma~\ref{patch-lem:box}.
\par}

\begin{corollary}\label{prop:thirteen-vertices}
\patchrevision{%
Given a finite set of rational points in $\R^3$, deciding whether
at most $K$ pairwise disjoint convex planar polygons of affine
dimension two and with at most thirteen vertices each cover the
points is $\mathrm{W[1]}$-hard parameterized by $K$. Each polygon's
vertices may be chosen freely in its plane.
Under ETH, this problem admits no algorithm with running time
$f(K)|I|^{o(\sqrt K)}$ for any computable function $f$, where $|I|$
is the binary encoding length of the input.
\par}
\end{corollary}

\begin{proof}
\patchrevision{%
Use the point set and budget $K$ from the proof of
Theorem~\ref{patch-thm:main}. Suppose first that the source instance
has a tiling. Choose the corresponding selector states and the
cell-relation parallelogram for each cell as in that proof.
Each relation parallelogram already has four vertices. It remains
to construct a polygon with at most thirteen vertices for each
selector patch.
\par}

\patchrevision{%
Fix one canonical selector patch before its guards are added.
By the explicit hulls in the proof of Lemma~\ref{patch-lem:selector}
and their extension in Lemma~\ref{patch-lem:unequal}, the patch is
the convex hull of at most three fixed anchors and points assigned
to it on at most two lines. On each such line, the segment joining
the two extreme assigned points contains all the assigned points
on that line. If there is just one assigned point, we keep that
point. Thus at most four points, together with the anchors,
suffice to generate the patch. The affine placement of the selector
preserves this convex-hull description.
\par}

\patchrevision{%
We now enclose the guards already placed around each anchor.
Recall the choices made in Lemma~\ref{patch-lem:generic}.
In each carrier plane we use two rational basis vectors.
Let $B\geq 1$ bound their infinity norms over all carriers and let
$T_0\geq 1$ bound the absolute value of each component of the
separating normals from Lemma~\ref{patch-lem:box}.
The guard construction uses $\delta=1/(48BT_0)$.
In the coordinates given by the two basis vectors, each guard
differs from its anchor by at most $2\delta$ in each coordinate.
Thus, taking the anchor as the local origin and setting
$\varepsilon=2\delta$, all its guards lie in the square
$[-\varepsilon,\varepsilon]^2$.
\par}

\patchrevision{%
At this anchor take the triangle with local vertices
\[
    (-2\varepsilon,-\varepsilon),\qquad
    (2\varepsilon,-\varepsilon),\qquad
    (0,3\varepsilon).
\]
Its base contains the bottom edge of the square and its two
sloping sides pass through the top corners of the square.
Hence the triangle contains the whole square, including the
anchor and all its guards. For the selector patch, take the convex
hull of the vertices of its anchor triangles together with the
at most four points retained on its assigned lines. This hull
contains the original patch and all its prescribed guards.
It has at most $3\cdot 3+4=13$ vertices. It has affine dimension
two because it lies in its carrier plane and contains an anchor
triangle of positive area.
\par}

\patchrevision{%
We verify that these polygons are pairwise disjoint and that they
are disjoint from the chosen relation parallelograms. For each
pair of original hulls that must be disjoint,
Lemma~\ref{patch-lem:box} supplies a separating plane. At the
placement chosen in Lemma~\ref{patch-lem:generic}, the affine
function defining this plane is at most $-3/4$ on one hull and
at least $3/4$ on the other. Consider an anchor of either hull.
At each vertex of its triangle, the sum of the absolute values
of the two local coordinates is at most $3\varepsilon$.
Since each basis vector has infinity norm at most $B$, each global
coordinate of the vertex differs from that of the anchor by at most
$3B\varepsilon=6B\delta$. The value of the separating function
therefore changes by at most
\[
    3T_0\cdot 6B\delta=\frac{3}{8}.
\]
Thus every triangle vertex lies strictly on the same side of the
separating plane as its anchor. The retained points on the
assigned lines already lie on that side. By convexity, the entire
polygon lies strictly on that side as well. This holds for every
required pair, so the resulting polygons form a pairwise disjoint
cover. Their vertices have rational coordinates of polynomial bit
length by the choices of the carrier bases and $\delta$.
\par}

\patchrevision{%
Conversely, suppose that the constructed point set has a cover by
at most $K$ polygons of the stated kind. Each polygon is a compact
convex planar patch, so this cover satisfies the hypotheses of
the soundness direction of Theorem~\ref{patch-thm:main}. That
theorem recovers a tiling of the source instance. We have therefore
proved equivalence using the same input points and the same budget
$K=11209\kappa^2-11184\kappa$. The $\mathrm{W}[1]$-hardness follows from the same
parameterized reduction.
The conditional running-time lower bound
under ETH also follows from this reduction.
\par}
\end{proof}

\section{Open problems}\label{sec:open-problems}
\paragraph{\patchrevision{A single-exponential segment algorithm.}}
\patchrevision{%
Can Disjoint Segment Point Cover be solved in
$2^{\Oh(k)}|I|^{\Oh(1)}$ time? In Section~\ref{sec:segments},
the search over carrier lines and the enumeration of subfamilies
at a node each contribute a factor of $k^{\Oh(k)}$.
\par}

\paragraph{\patchrevision{Triangles and restrictions on carrier planes.}}
\patchrevision{%
What is the parameterized complexity of covering points in $\R^3$
with freely chosen pairwise disjoint triangles?
Corollary~\ref{prop:thirteen-vertices} gives hardness for convex
polygons with at most thirteen vertices. Another question is how
the complexity changes when the permitted carrier planes have
direction spaces from a small prescribed set.
\par}

\paragraph{\patchrevision{Local repair for other covering objects.}}
\patchrevision{%
For segments, intersections of the known carrier lines divide each
line into open intervals in which coverage can be repaired after
segments on unknown carriers have been removed. For which other
classes of covering objects can one identify regions with this
property and use them to bound the search for new carriers?
\par}


\clearpage
\appendix
\section{\texorpdfstring{\patchrevision{Canonical ranges can destroy disjointness}}{Canonical ranges can destroy disjointness}}
\label{sec:framework}

\patchrevision{%
Let $U$ be a universe and let
$\cR_{-1}=\{\varnothing\},\cR_0,\ldots,\cR_D=\{U\}$ be families of
subsets of $U$, called ranges. For $A\subseteq U$, let $\dimof(A)$
be the smallest index of a family containing a range that contains
$A$. Write $\operatorname{cover}(A)$ for the ranges at that index
that contain $A$. We use the following intersection property from
the dimension-based framework of Langerman and Morin~\cite{LM2005}.
\par}

\begin{definition}\label{def:intersection-dimension}
\patchrevision{%
If $r_1\in\cR_i$ and $r_2\in\cR_j$ and neither range contains the
other, then
\[
    \dimof(r_1\cap r_2)<\min\{i,j\}.
\]
\par}
\end{definition}

\patchrevision{%
For a fixed input set $S\subseteq U$, the \emph{trace} of a range
$r$ on $S$ is $r\cap S$. In the canonical approach, a representative
$\setof(A)\in\operatorname{cover}(A)$ satisfies
\[
    r\cap S\subseteq \setof(A)\cap S
    \qquad\text{for every }r\in\operatorname{cover}(A).
\]
A selectable range is \emph{accessible} if it equals $\setof(A)$
for some $A\subseteq S$. A basis for an accessible range is a set
$A$ that generates it in this way.
\par}

\subsection{\texorpdfstring{\patchrevision{A five-element example}}{A five-element example}}\label{sec:canonical-failure}

\patchrevision{%
An exact cover of $S$ covers each element of $S$ exactly once.
A pairwise-disjoint cover requires empty intersections throughout
$U$. Here we take $U=S=\{a,b,c,d,e\}$, so a shared input element
suffices to invalidate a disjoint cover.
\par}

\patchrevision{%
Let $\cR_0$ contain all singletons and let $\cR_1$ consist of
\[
    r=\{a,b\},\qquad r^+=\{a,b,c\},\qquad s=\{c,d,e\}.
\]
The family $\cR_2=\{U\}$ supplies the formal top range $U$, which is
excluded from the selectable family. The ranges $r$ and $r^+$ are
nested. The other two pairs of distinct ranges in $\cR_1$ intersect
in $\varnothing$ or $\{c\}$. Any nonnested intersection involving
a singleton is empty. Thus the hierarchy satisfies
Definition~\ref{def:intersection-dimension}.
\par}

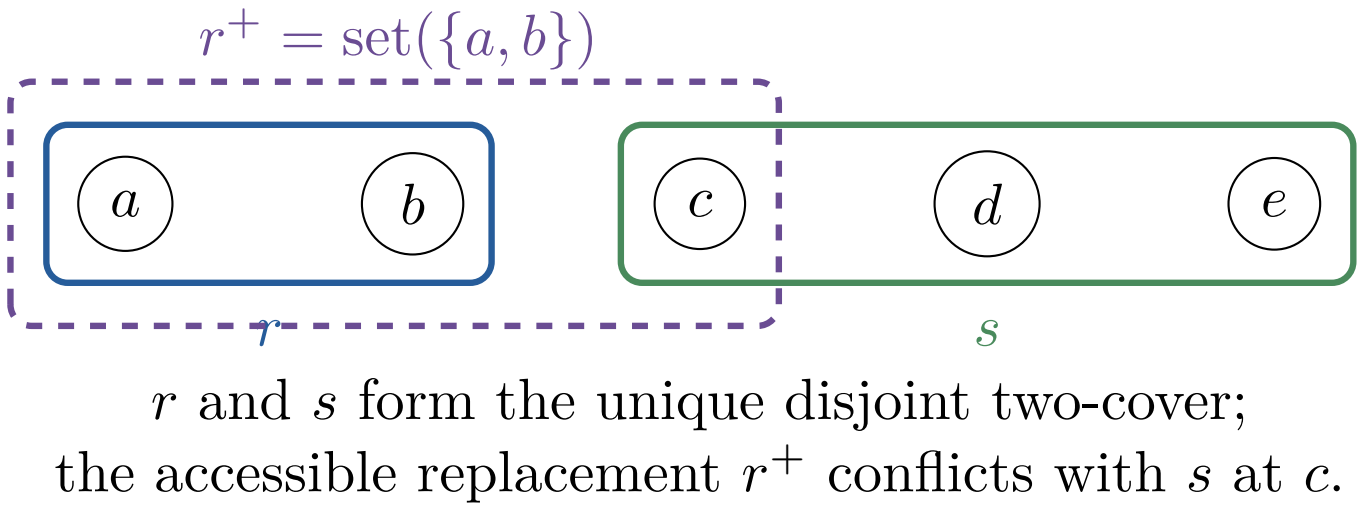
\begin{figure}[ht]
\centering
\begin{adjustbox}{max width=\linewidth}\begin{tikzpicture}[scale=0.95]
  \foreach \x/\lab in {-4/a,-2/b,0/c,2/d,4/e}
      \node[circle,draw,fill=white] at (\x,0) {$\lab$};
  \draw[heavyblue,very thick,rounded corners] (-4.55,-0.55) rectangle (-1.45,0.55);
  \node[heavyblue] at (-3,-0.9) {$r$};
  \draw[purple,very thick,rounded corners,dashed] (-4.8,-0.85) rectangle (0.55,0.85);
  \node[purple] at (-2.1,1.15) {$r^+=\setof(\{a,b\})$};
  \draw[cellgreen,very thick,rounded corners] (-0.55,-0.55) rectangle (4.55,0.55);
  \node[cellgreen] at (2,-0.9) {$s$};
  \node[align=center] at (0,-1.65) {$r$ and $s$ form the unique disjoint two-cover;\\the accessible replacement $r^+$ conflicts with $s$ at $c$.};
\end{tikzpicture}\end{adjustbox}
\caption{\patchrevision{The ranges $r$ and $s$ give a disjoint cover of $S$.
The accessible representative $r^+$ meets $s$ at $c$.}}
\label{fig:canonical-conflict}
\end{figure}

\patchrevision{%
For $A=\{a,b\}$ the minimum-index containing ranges are $r$ and
$r^+$. Since $r\cap S\subsetneq r^+\cap S$, the trace condition
forces $\setof(A)=r^+$. No other set can generate $r$. Such a set
would have to be a subset of $r$, and sets of size zero or one
already have representatives of smaller index. The accessible
dimension-$1$ ranges $r^+$ and $s$ have bases $\{a,b\}$ and
$\{d,e\}$, respectively. The singleton ranges have singleton
bases. Figure~\ref{fig:canonical-conflict} shows the conflict
created when $r$ is replaced by $r^+$.
\par}

\begin{proposition}\label{prop:property-insufficient}
The intersection-reduces-dimension property and bounded accessible bases do not imply that an unrestricted pairwise-disjoint cover can be normalized to canonical accessible ranges.  More strongly, restricting selection to accessible ranges can change the answer to the decision problem.  Consequently, neither the accessibility restriction nor the original canonical-set bounded search tree transfers automatically to pairwise-disjoint covering.
\end{proposition}

\begin{proof}
The hierarchy above satisfies Definition~\ref{def:intersection-dimension}.  Its unique unrestricted pairwise-disjoint two-cover is $\{r,s\}$, and $r$ is not accessible.  The only accessible dimension-$1$ alternative covering $a$ and $b$ is $r^+$, which conflicts with $s$ at $c$.  No dimension-$1$ range together with one singleton covers all five requirements, and two singletons cover only two elements.  Hence the accessible-restricted instance is a no-instance although the unrestricted instance is a yes-instance.
\end{proof}

\patchrevision{%
In Section~\ref{sec:segments}, enlargements are confined to open
cells where the known carrier lines cannot meet the added portions
of the segments. This geometric condition is what the canonical
range restriction above lacks.
\par}

\section*{Acknowledgements}
We thank Prof. Saket Saurabh for valuable discussions throughout
the gestation of this work, and unending support and encouragement.

\end{document}